\documentclass[final,onefignum,onetabnum]{siamonline171218}

\usepackage{lipsum}
\usepackage{amsfonts}
\usepackage{graphicx}
\usepackage{epstopdf}
\usepackage{algorithmic}
\usepackage{placeins}

\ifpdf
  \DeclareGraphicsExtensions{.eps,.pdf,.png,.jpg}
\else
  \DeclareGraphicsExtensions{.eps}
\fi

\usepackage{enumitem}
\setlist[enumerate]{leftmargin=.5in}
\setlist[itemize]{leftmargin=.5in}

\newsiamremark{remark}{Remark}
\newsiamremark{hypothesis}{Hypothesis}
\crefname{hypothesis}{Hypothesis}{Hypotheses}
\newsiamthm{claim}{Claim}

\headers{Computational Validation of a Kinetic Equation}%
{E. Bou Dagher}

\title{Computational Validation of a Kinetic PDE for Reinforcement Learning
in Market-Entry Games}

\author{
Esther Bou Dagher
\thanks{CEREMADE (CNRS UMR 7534), PSL University,
Universit\'e Paris-Dauphine, Place du Mar\'echal de Lattre de Tassigny,
75775 Paris Cedex 16, France
(\email{esther.bou-dagher@dauphine.psl.eu}).
}
}
\usepackage{amsopn}

\makeatletter
\newcommand*{\addFileDependency}[1]{
  \typeout{(#1)}%
  \@addtofilelist{#1}%
  \IfFileExists{#1}{}{\typeout{No file #1.}}%
}
\makeatother

\ifpdf
\hypersetup{
  pdftitle={Computational Validation of a Kinetic PDE for Reinforcement Learning
in Market-Entry Games},
  pdfauthor={}
}
\fi

\usepackage{booktabs}

\begin{document}

\maketitle

\begin{abstract}
  One-particle kinetic equations provide efficient descriptions of large
adaptive populations, but their reliability for finite, globally coupled
learning systems is not automatic. We computationally assess the nonlinear
transport--diffusion equation derived in
\cite{BouDagherPerepelitsaZatorska2026} from a stochastic
reinforcement-learning model of repeated market entry through a second-order
Kramers--Moyal approximation and a 
molecular chaos-type closure. Rather than
only quantifying particle--continuum discrepancies, we ask which observables
are preserved, how far the reduced model remains informative beyond the
assumptions of the analytical theory, and where finite-player information is
lost. To probe the role of a positive probability floor, we compare a floored
response map with a smooth vanishing-tail map outside that setting.
Independently audited particle and finite-volume computations show that the
PDE reproduces aggregate entry, within-agent Bernoulli uncertainty, and
return towards market capacity more reliably than the complete distribution
of individual entry probabilities. These aggregate conclusions persist for
both maps, although the vanishing-tail case retains a detectable law-level
discrepancy. Mechanism-resolving diagnostics show that finite-player
dependence weakens as the population grows. Within an exact one-step
generator audit, replacing focal finite-player information by global moments
produces the largest local discrepancy among the tested approximation steps,
whereas the second-order truncation remainder is much smaller. For the
floored map, long-time computations further reveal a pronounced separation
between rapid aggregate learning and slow, fluctuation-driven sorting.
Taken together, the study provides a computational map of when the
kinetic PDE can serve as an efficient surrogate for repeated particle
simulations, which observables it preserves, and where targeted corrections
could broaden its use in finite-player parameter studies and otherwise costly
long-time calculations.
\end{abstract}



\section{Introduction}
\label{sec:introduction}

Some opportunities lose their value precisely because too many people pursue them. Consider a crowded opportunity: a trading strategy whose edge disappears
when it becomes popular, a product market with only a limited pool of
profitable demand, or a venue with finite room. Entry can be rewarding while
only a few others make the same choice. If too many enter, competition or
congestion can erase the reward and turn entry into a loss; staying out avoids
that loss, but also gives up the possible gain. Market-entry games isolate
this feedback in a deliberately simple form. Each participant chooses
privately between entering and staying out; entry is rewarded below a known
capacity and discouraged when realised attendance exceeds it
\cite{RapoportSealeErevSundali1998}.

The El Farol Bar problem made this coordination problem a canonical example
of inductive decision making under limited information: agents choose before
current attendance is known, even though that attendance, and therefore the
reward from entry, is created by their simultaneous decisions
\cite{Arthur1994}. The central question is therefore dynamic: how can
decentralised agents, learning only from noisy outcomes, produce a reliable
collective response? Laboratory market-entry experiments reveal a striking
divide between collective and individual behaviour: aggregate entry
approaches the equilibrium capacity benchmark, while persistent differences
remain across participants \cite{RapoportSealeErevSundali1998}. The population
can therefore learn how many should enter without yet settling who will do so.

Reinforcement learning supplies a natural mechanism for this adaptation.
Rather than solve the game afresh in every round, agents update their action
propensities from realised payoffs, becoming more likely to repeat rewarded
actions and less likely to repeat disappointing ones. This idea has roots in
adaptive-behaviour models and underlies influential models and experiments on
learning in games
\cite{HARLEY1981,ROTH1995164,erev1998b,fudenberg1998}. Studies of repeated
market-entry games distinguish two outcomes:
\emph{aggregate learning}, in which the average number of entrants moves
towards capacity, and \emph{sorting}, in which individuals gradually
specialise into near-certain entrants and non-entrants in proportions
compatible with capacity \cite{erev1998,duffy2005}. Aggregate learning can occur well before sorting
is complete; matching total attendance therefore does not
ensure that a model reproduces the distribution of individual behaviour \cite{duffy2005}.

Two mathematical viewpoints illuminate these dynamics. Stochastic
approximation retains the finite population but relates its noisy updates to
a deterministic dynamical system, whose limiting ODEs reveal the stability of
candidate equilibria \cite{benaim1999}. This framework has been used to study
convergence and sorting in market-entry and El Farol games
\cite{duffy2005,whitehead2008}. The complementary kinetic viewpoint follows
the distribution of propensities rather than every agent's trajectory. Such
equations have been developed for adaptive learning and strategic
interactions in large populations
\cite{Perepelitsa2019,Perepelitsa2021}, alongside mean-field models driven by
local game-theoretic equilibria \cite{Degond2014}.

The kinetic reduction is attractive analytically and computationally: it
replaces $M$ evolving propensities, and their $M$-dimensional joint law, by a
single density on the one-dimensional propensity space. This one-dimensional reduction permits broad
parameter studies and long-time calculations at much lower cost than
repeated particle simulations. In classical mean-field theory, such a
reduction can sometimes be justified by \emph{propagation of chaos}: as $M$
grows, any fixed set of tagged particles becomes asymptotically independent,
with each governed by the same one-particle law
\cite{McKean,Sznitman,ChaintronDiez}.

Against this background, Bou Dagher, Perepelitsa, and Zatorska derived a
one-particle kinetic PDE for stochastic reinforcement learning in a
market-entry game \cite{BouDagherPerepelitsaZatorska2026}. Their derivation
contains \emph{two distinct approximation steps}. First, the
\emph{second-order Kramers--Moyal approximation} replaces exact finite
propensity shifts by the drift and diffusion determined by their first two
conditional moments. Second, a factorisation \emph{analogous to molecular
chaos} replaces the two- and three-particle marginal laws by products of the
one-particle density. Under the stated hypotheses, the resulting nonlinear
transport--diffusion equation admits a unique strong solution and exhibits
long-time sorting; under additional positive-floor and transport-dominance
conditions, the theory also bounds the long-time capacity error. It further
predicts that aggregate learning occurs much earlier than sorting.

That theory creates a computational question with practical consequences.
The aim is not simply to label the reduced PDE as reliable or unreliable, but
to determine what it reproduces at finite population sizes and jump scales,
what information it loses, and why. If it preserves the observables relevant
to a given task, the one-dimensional PDE can screen broad parameter families
and reach sorting horizons that are costly to explore by repeatedly
simulating every agent. If a remaining discrepancy can be traced to a
particular step of the reduction, that step becomes a focused target for
sharper analysis or correction. The goal is therefore a map of the PDE's
accuracy that can turn it into a computational backbone for finite-player
problems.

The two approximation steps in \cite{BouDagherPerepelitsaZatorska2026}  remove different information from the finite
game. The \emph{Kramers--Moyal approximation} replaces an agent's actual
one-round shift by its first two conditional moments; its accuracy must
therefore be tested against the realised size of those finite shifts. The
\emph{one-particle factorisation} removes dependence between agents. Its
algebra resembles molecular chaos, but the interaction here is not the usual
kinetic picture of locally colliding particles:  every entrant responds to the
same aggregate attendance. In our case, however, even though the entry decisions are
conditionally independent, a crowded or sparse round can move many
propensities in the same direction and create dependence in later states. For
this learning process, the one-particle factorisation is therefore a modelling
closure, not the consequence of an established propagation-of-chaos limit.
Whether its loss of information becomes negligible as $M$ grows is a question
to be investigated in this paper.

A second axis of this study is the probability map that converts propensity
into entry probability. This map determines how
strongly a discouraged agent can withdraw from the market and enters directly
into the assumptions of the long-time theory. We therefore study two
branches. Branch~A is a floored logistic map, so an agent's entry probability
never falls below $p_{\min}=0.05$; at the probability-map level, it is aligned
with the hypotheses of the analytical paper \cite{BouDagherPerepelitsaZatorska2026}. Branch~B is smooth and
increasing but tends to zero in its lower tail, allowing sufficiently
discouraged agents to become arbitrarily unlikely to enter. It lies outside
the positive-floor hypothesis in \cite{BouDagherPerepelitsaZatorska2026} used to control aggregate learning. Such a
vanishing-tail response is natural in settings where repeated losses can make
future participation negligible. Comparing the branches therefore asks
whether particle--PDE agreement and the learning mechanisms depend
essentially on the analytical floor, or remain informative for a broader
class of behavioural response rules. The results show that several key
aggregate conclusions survive without the floor, broadening the computational
scope of the PDE and identifying a concrete direction for extending the
theory. We organise the results around four
questions:

\begin{enumerate}
\item \emph{When is the PDE an accurate finite-time surrogate, and what does
it preserve?} A discrepancy is scientifically meaningful only after errors
in the deterministic solver and stochastic simulator have been separated
from errors in the model reduction. We therefore certify conservation,
positivity, refinement, calibration, Bernoulli randomisation, update
identities, and fixed-seed reproducibility before making matched comparisons.
We then move from the least to the most demanding targets: mean entry,
within-agent Bernoulli uncertainty, probability-interior mass, and the full
law measured in probability-space Wasserstein distance. Across
$30\leq M\leq30000$, the aggregate quantities are consistently easier to
reproduce than the complete law. Branch~A remains within every declared
finite-time behavioural and law-level threshold. Branch~B retains a small
but resolvable law discrepancy even where its aggregate moments are accurate.
The design and certification are given in Section~\ref{sec:methods}, and the
matched results in Section~\ref{sec:finite-time-validity}.

\item \emph{Which approximation matters when law-level agreement is
imperfect?} The two steps leave different empirical signatures. The
one-particle factorisation discards finite-player dependence, so any
associated signal should weaken as $M$ grows. After removing the multinomial
sampling baseline, excess dependence decays approximately as $M^{-1}$:
doubling the population roughly halves it. This is consistent with, but does
not prove, increasing finite-population independence. The Kramers--Moyal
approximation instead neglects effects beyond the first two conditional
moments of each finite shift. Realised one-round probability shifts scale
almost one-for-one with the prescribed jump parameter $\rho$ and show
negligible residual dependence on $M$.

Two further tests sharpen the diagnosis. Supplying the PDE with aggregate
coefficient paths measured from the particles does not systematically improve
law-level agreement, so aggregate feedback alone does not explain the
discrepancy. An exact one-step weak-generator hierarchy then isolates
attendance heterogeneity, focal leave-one-out information, and finite-shift
truncation in sequence. For the tested states and smooth observables, the
largest local change occurs when a focal agent's environment is replaced by a
single global mean; the remainder beyond the second-order Kramers--Moyal
approximation is much smaller. This identifies the loss of focal
finite-player information as the leading local target for refinement in the
audited regime. Section~\ref{sec:mechanism} develops this diagnosis.

\item \emph{Does the restoring mechanism work away from the target, rather
than only beside it?} The baseline comparisons begin with the mean entry
probability calibrated to capacity. That is useful for detecting
distributional error, but by itself it could make a model with weak attraction
appear successful. We therefore displace the initial mean both above and
below capacity, vary the magnitude of the displacement, and rearrange the
initial density while holding its mean fixed. Every one of the $46$ tested
deterministic PDE cases removes more than $99\%$ of its initial capacity error
over the prescribed finite horizon. Replicated particle experiments show the
same restoring direction. Because an individual finite population continues
to fluctuate after its systematic error has contracted, independent
zero-offset controls define the noise level at which ``return'' can honestly
be resolved. These off-capacity tests and the finite-$M$ bridge are reported
in Section~\ref{sec:return-to-capacity}.

\item \emph{How much slower is sorting than aggregate learning, and what
keeps it moving?} Once expected attendance is correct, the game can look
settled even though most agents remain far from pure behaviour. We therefore
follow the mass left in fixed propensity windows rather than inferring sorting
from the mean. This creates a numerical difficulty of its own: the analytical
PDE lives on the whole real line, whereas a computation has artificial walls.
The long-time study uses a greatly enlarged domain, monitors mass near its
edges, and accepts a sorting milestone only before a predeclared boundary
warning. For Branch~A, aggregate return is visible on a scaled-time horizon
of order $10$, while direct evacuation of the central window requires times
of order $10^{5}$--$10^{6}$, a separation of at least four orders of
magnitude. At those milestones, diffusion generated by the residual capacity
error is negligible relative to the Bernoulli-fluctuation term: the mean has
settled, but randomness in individual entry decisions continues to rearrange
the population. The near-collapse of scaled crossing times across population
sizes is robust, although the absolute times retain visible spatial-resolution
sensitivity. A comparable boundary-safe milestone for Branch~B is unresolved
on the available horizon and is not interpreted as failed sorting. The
boundary-safe long-time analysis is given in Section~\ref{sec:long-time}.
\end{enumerate}

The remainder of the paper is organised as follows:
Section~\ref{sec:model} introduces the finite-player process, the two
probability maps, the closed kinetic PDE, and the analytical targets, while
Section~\ref{sec:methods} sets out the frozen computational design,
independent numerical implementations, comparison metrics, and
mechanism-resolving diagnostics. Section~\ref{sec:finite-time-validity}
reports the numerical audits and establishes observable-dependent finite-time
agreement, Section~\ref{sec:mechanism} investigates the origins of the
remaining law discrepancy, Section~\ref{sec:return-to-capacity} tests
deterministic and finite-player recovery from off-capacity states, and
Section~\ref{sec:long-time} quantifies the separation between aggregate
learning and sorting; the supplement provides the complete audits,
diagnostic atlases, robustness analyses, and supporting long-time
calculations.

\section{Microscopic model, kinetic PDE, and analytical targets}
\label{sec:model}

We use the stochastic market-entry model and kinetic PDE of Bou Dagher,
Perepelitsa, and Zatorska \cite{BouDagherPerepelitsaZatorska2026}, introducing
only the notation and analytical targets needed for the computational study.

\subsection{Finite-player process and capacity target}
\label{subsec:microscopic-model}

There are $M$ agents and an integer market capacity $M_c$. At round $n$,
agent $i$ has propensity $X_n^i\in\mathbb R$, which is mapped to an entry
probability by an increasing function
$p:\mathbb R\to(0,1]$. Conditional on the current propensities,
\begin{equation}
\delta_n^i
\sim
\operatorname{Bernoulli}\!\left(p(X_n^i)\right),
\qquad
m_n=\sum_{j=1}^{M}\delta_n^j,
\label{eq:microscopic-actions}
\end{equation}
where $\delta_n^i$ is the entry indicator and $m_n$ the realised attendance.
The propensity evolves according to
\begin{equation}
X_{n+1}^i
=
X_n^i+h\bigl(M_c-m_n\bigr)\delta_n^i,
\label{eq:microscopic-update}
\end{equation}
so only entrants update, being reinforced below capacity and discouraged
above it; this is model (M1) of
\cite{BouDagherPerepelitsaZatorska2026}. The symmetric mixed-equilibrium
entry probability is
\begin{equation}
\kappa(M)
=
\frac{M_c-1}{M-1},
\label{eq:kappa-definition}
\end{equation}
while Nash-equilibrium expected attendance lies between $M_c-1$ and $M_c$,
corresponding to the mean-entry interval
\begin{equation}
\mathcal I_M
=
\left[
\frac{M_c-1}{M},
\frac{M_c}{M}
\right],
\qquad
\kappa(M)\in\mathcal I_M.
\label{eq:nash-interval}
\end{equation}
Aggregate learning means that the expected entry rate approaches this
capacity interval, whereas sorting means that individual propensities
eventually leave every fixed bounded interval
\cite{BouDagherPerepelitsaZatorska2026}; these behaviours are examined in
Sections~\ref{sec:return-to-capacity} and~\ref{sec:long-time}, respectively.
For the particle system, the corresponding mean entry probability is
\begin{equation}
\alpha_n^M
=
\frac{1}{M}\sum_{i=1}^{M}p(X_n^i).
\label{eq:empirical-alpha}
\end{equation}
Computationally, $M_c$ is chosen so that $\kappa(M)$ remains close to the
nominal target $\kappa_\star=0.30$, and the baseline initial law is calibrated
to satisfy
\begin{equation}
\int_{\mathbb R}p(x)f_0(x)\,dx
=
\kappa(M)
\label{eq:initial-moment-match}
\end{equation}
up to numerical tolerance. The initial-law construction and calibration are
given in Section~\ref{subsec:frozen-design}, while attraction from deliberately
off-capacity states is tested in Section~\ref{sec:return-to-capacity}. 

\subsection{Two probability maps}
\label{subsec:probability-maps}

The computations use two increasing maps
$p:\mathbb R\to(0,1]$ with deliberately different lower-tail behaviour.
Branch~A is the floored logistic
\begin{equation}
p_A(x)
=
p_{\min}+(1-p_{\min})
\sigma\!\left(\lambda(x-s)\right),
\qquad
\sigma(z)=\frac{1}{1+e^{-z}},
\label{eq:branch-a-map}
\end{equation}
with $p_{\min}=0.05$, $\lambda=0.9$, and $s=0$.  This is the
theorem-facing branch: its positive whole-line floor and derivative
structure are compatible with the probability-map assumptions used in the
analytical existence, uniqueness, and long-time results of
\cite{BouDagherPerepelitsaZatorska2026}. Branch~B is the softplus ratio
\begin{equation}
q_\ell(x)
=
\ell\log\!\left(1+e^{(x-s)/\ell}\right),
\qquad
p_B(x)
=
\frac{q_\ell(x)}{q_\ell(x)+x_0},
\label{eq:branch-b-map}
\end{equation}
with $\ell=0.6$, $x_0=1$, and $s=0$.  It retains the ratio structure used
to motivate entry probabilities in the analytical model while extending it
smoothly to all $x\in\mathbb R$.  Unlike Branch~A,
$\inf_{\mathbb R}p_B=0$, so it lies outside the positive-floor assumption
used for the aggregate-learning part of the long-time theorem. The two branches therefore serve distinct purposes.  Branch~A tests the
PDE in probability-map geometry aligned with the analytical theory \cite{BouDagherPerepelitsaZatorska2026}, whereas
Branch~B tests how robust the finite-player/PDE agreement and the learning
and sorting mechanisms are when the positive lower tail is removed.  We
compare the two branches throughout the numerical study.  The derivative
checks, precise theorem assumptions, and probability-map geometry are given
in Supplementary Section~\ref{subsec:supp-probability-maps}.

\subsection{From the stochastic process to the closed PDE}
\label{subsec:closed-pde}

The analytical paper passes from the finite-player learning rule to a
one-particle kinetic PDE through two approximations.  First, the Kolmogorov
increment of the full $M$-particle law is expanded to second order in the
update size $h$.  Keeping the $h/\tau$ and $h^2/\tau$ terms, and discarding
the $O(h^3)/\tau$ remainder under the small-step regime
$h,\tau\ll1$ with $h^2/\tau\sim1$, gives a Kramers--Moyal,
or Fokker--Planck, approximation; see Section~3 of
\cite{BouDagherPerepelitsaZatorska2026}.  Second, the resulting two- and
three-particle marginals are factorised into products of the one-particle
density, as in the molecular-chaos closure introduced in Section~3 of
\cite{BouDagherPerepelitsaZatorska2026}.  This closure is a modelling
assumption rather than a proved propagation-of-chaos theorem for the
learning process.  A central aim of the present numerical study is therefore
to test the closed PDE at finite $M$ and to separate, where possible, the
effects of finite jumps and finite-population dependence; see
Sections~\ref{sec:finite-time-validity} and~\ref{sec:mechanism}.

Let $f(x,t)$ denote the one-particle propensity density.  We use the
aggregate observables
\begin{equation}
\alpha(t)=\int_{\mathbb R}p(x)f(x,t)\,dx,
\qquad
a(t)=\kappa(M)-\alpha(t),
\qquad
b(t)=\alpha(t)\bigl(1-\alpha(t)\bigr),
\label{eq:aggregate-observables}
\end{equation}
where $\alpha(t)$ is the mean entry probability, $a(t)$ is its deviation
from the symmetric capacity target, and $b(t)$ is the Bernoulli variance of
the population mean.  We also track
\begin{equation}
\beta(t)
=
\int_{\mathbb R}p(x)\bigl(1-p(x)\bigr)f(x,t)\,dx,
\label{eq:beta-definition}
\end{equation}
the within-agent uncertainty quantity introduced in the analytical
estimates of \cite{BouDagherPerepelitsaZatorska2026}. Since
\begin{equation}
b(t)-\beta(t)
=
\operatorname{Var}_{f(t)}\!\bigl(p(X)\bigr)\geq0,
\label{eq:b-beta-identity}
\end{equation}
$\beta(t)$ measures average within-agent Bernoulli uncertainty, while
$b(t)-\beta(t)$ measures heterogeneity of entry probabilities across agents. After the second-order truncation and one-particle closure, the density
satisfies
\begin{equation}
\partial_t f
+
\frac{M-1}{\sqrt{\tau}}\,a(t)\,
\partial_x\!\bigl(p(x)f\bigr)
-
\frac{(M-1)^2}{2}
\left(
a(t)^2+\frac{b(t)}{M-1}
\right)
\partial_{xx}\!\bigl(p(x)f\bigr)
=
0,
\qquad
f(\cdot,0)=f_0.
\label{eq:closed-pde}
\end{equation}
This is the closed one-particle equation derived in Section~3 of
\cite{BouDagherPerepelitsaZatorska2026}.  The drift is controlled by the
capacity error $a(t)$, whereas the diffusion contains both the squared
capacity error and the population uncertainty $b(t)$.  This structure is
important computationally: aggregate learning is tied to the decay of
$a(t)$, while sorting may continue through the remaining diffusive dynamics.
 
\subsection{Analytical targets for the computations}
\label{subsec:analytical-targets}

The analytical theory motivates two long-time numerical targets: aggregate
learning and sorting \cite{BouDagherPerepelitsaZatorska2026}. Aggregate
learning asks whether the mean entry probability approaches the finite-game
equilibrium interval $\mathcal I_M$ in \eqref{eq:nash-interval}. Sorting is
stronger: the density should leave every fixed bounded propensity window. We
measure this directly by
\begin{equation}
S_R(t)
=
\int_{-R}^{R}f(x,t)\,dx,
\label{eq:sorting-definition}
\end{equation}
with sorting corresponding to $S_R(t)\to0$ for every fixed $R>0$. Aggregate
return is tested in Section~\ref{sec:return-to-capacity}, and direct
long-time sorting diagnostics are reported in Section~\ref{sec:long-time}. The main long-time theorem separates these questions. Theorem~5.1(i) proves
sorting under the stated regularity and curvature assumptions, while
Theorem~5.1(ii) adds a positive probability floor and the sufficient
transport-dominance condition
\begin{equation}
\widehat c_p\sqrt{\tau}(M-1)<p_{\min}^4.
\label{eq:transport-dominance}
\end{equation}
This condition is used to control the long-time capacity error. Branch~A is
therefore theorem-oriented at the probability-map level, whereas Branch~B is
a robustness branch outside the positive-floor hypothesis. Finally, the analytical time-scale discussion predicts faster aggregate
adjustment than sorting \cite{BouDagherPerepelitsaZatorska2026}. The
computational companion tests this separation at finite $M$: finite-time PDE
accuracy is assessed in Section~\ref{sec:finite-time-validity}, approximation
mechanisms in Section~\ref{sec:mechanism}, and aggregate return versus
long-time redistribution in
Sections~\ref{sec:return-to-capacity}--\ref{sec:long-time}.

\section{Computational and statistical methodology}
\label{sec:methods}

The computations follow a frozen staged workflow. The grids, initial laws,
scaling, seeds, report times, discrepancy metrics, and operational thresholds
were fixed before particle--PDE discrepancies were inspected. The PDE solver
and microscopic simulator were audited independently before matched
comparisons, mechanism diagnostics, and long-time runs were analysed.

\subsection{Frozen design and calibrated initial laws}
\label{subsec:frozen-design}

The population registry contains $100$ distinct values of $M$, obtained by
rounding a logarithmic grid from $30$ to $30000$, removing duplicates, and
retaining both endpoints. With nominal capacity fraction
$\kappa_\star=0.30$, each game uses
\begin{equation}
M_c(M)=\operatorname{round}\!\left(1+\kappa_\star(M-1)\right),
\qquad
\kappa(M)=\frac{M_c(M)-1}{M-1}.
\label{eq:methods-capacity-rule}
\end{equation}
Thus the exact finite-player target $\kappa(M)$, rather than the nominal
value $\kappa_\star$, is used in both the particle system and the PDE. This
keeps the integer-capacity rounding error separate from the numerical
particle--PDE discrepancy. For the baseline comparisons, the initial density is a fixed smooth
three-bump law,
\begin{equation}
\begin{aligned}
\widetilde f_0(x;c)
={}&0.80\exp\!\left[-\frac{(x-c)^2}{2(0.85)^2}\right]
+0.10\exp\!\left[-\frac{(x-c+1.20)^2}{2(0.45)^2}\right]
\\
&+0.10\exp\!\left[-\frac{(x-c-1.20)^2}{2(0.45)^2}\right],
\end{aligned}
\label{eq:methods-three-bump}
\end{equation}
followed by numerical normalisation. The three-bump shape is used to make the
law-level comparison nontrivial: the PDE must track internal structure, not
only a single unimodal aggregate. See the supplement~\ref{sec:supp-design-calibration} for the
baseline-law details. For each branch and each population size, only the centre $c$ is adjusted.
A bracketed root solve selects $c=c_\star$ so that
\begin{equation}
\int_{\mathbb R}p(x)f_0(x;c_\star)\,dx=\kappa(M).
\label{eq:methods-moment-calibration}
\end{equation}
Equivalently, the baseline laws lie, up to numerical tolerance, in the
capacity-matched set
\begin{equation}
\mathcal M_{\kappa(M)}
=
\left\{
f\geq0:
\int_{\mathbb R}f=1,
\quad
\int_{\mathbb R}p(x)f(x)\,dx=\kappa(M)
\right\}.
\label{eq:methods-capacity-matched-set}
\end{equation}
These matched initial laws test preservation near the capacity manifold and
local law evolution. Off-capacity perturbations are introduced in
Section~\ref{subsec:off-capacity-methods} and studied in
Section~\ref{sec:return-to-capacity}. The calibration audit records mass, $|a(0)|$, $\beta(0)$, and the
probability-space pushforward $\nu_0=p_\#f_0$.\footnote{For measurable
$A\subset[0,1]$, $(p_\#f_0)(A)=\int_{p^{-1}(A)}f_0(x)\,dx$; equivalently,
$p_\#f_0$ is the distribution of $P=p(X)$ when $X\sim f_0$.}
The largest residual in \eqref{eq:methods-moment-calibration} over the
$2\times100$ baseline cases was $8.31\times10^{-14}$, showing that later
aggregate discrepancies are not caused by imperfect initial calibration.
Details of the component interpretation, calibration plots, and full
case registry are in the
supplement \ref{sec:supp-design-calibration}.

\subsection{Independent deterministic and microscopic implementations}
\label{subsec:independent-solvers}

\paragraph{Finite-volume PDE solver}
The closed equation \eqref{eq:closed-pde} is solved on a uniform
cell-centred grid over $\Omega=[-14,14]$. This box is wide enough for the
calibrated initial laws to start well inside the computational domain, but
small enough for repeated refinement and enlarged-domain checks. Boundary
influence is monitored by the mass in the outer $10\%$ of the box. Writing $g_i=p(x_i)f_i$, the spatial discretisation is conservative:
\begin{equation}
\frac{df_i}{dt}
=
-\frac{F_{i+1/2}-F_{i-1/2}}{\Delta x},
\qquad
F=c(t)g-d(t)\partial_x g,
\label{eq:methods-fv-balance}
\end{equation}
where $c(t)$ and $d(t)$ are the drift and diffusion coefficients in
\eqref{eq:closed-pde}. The same interface flux is shared by neighbouring
cells, and zero flux is imposed at the endpoints. Advection is treated by
MUSCL reconstruction with minmod limiting \cite{vanLeer1979,Sweby1984},
diffusion is centred, and no positivity projection is applied; any negative
density is retained as a numerical diagnostic. The flux details are given in
Supplementary Section~\ref{subsec:supp-independent-implementation}. After this spatial discretisation, the cell values satisfy a finite system
of ODEs in time. This system is advanced with SciPy's variable-order BDF
solver \cite{Virtanen2020}. The independent PDE audit uses
$N_x\in\{101,201,401,801\}$ over the common scaled-time horizon $\theta=2$,
with tighter tolerances and smaller maximum steps as the grid is refined.
The $801$-cell solution is the finest certified solution and is used as the
production reference. The refinement audit records moment errors, common-grid $L^1$ law errors,
native-grid window masses, conservation, negative mass, boundary mass, and
the empirical order \(q=\log(E_h/E_{h/2})/\log 2\), where $E_h$ and
$E_{h/2}$ are successive-grid differences for the diagnostic being tested. Thus $q\simeq2$ means that halving the mesh width reduces the observed error
by about a factor of four. The finest-grid differences set the solver scale
used later in the operational thresholds: about $3.5\times10^{-4}$ for
common-grid law diagnostics and at most a few $10^{-6}$ for smooth moments.
Because probability-space $W_1$ was not a direct column in this deterministic
refinement audit, the later $5\times10^{-4}$ $W_1$ allowance is used only as
a conservative numerical allowance, not as a measured $W_1$ refinement floor.

\paragraph{Microscopic simulator}
The stochastic simulator implements the finite-player update
\eqref{eq:microscopic-update} directly. Initial particles are chosen as
shuffled stratified quantiles of the calibrated density:
\begin{equation}
u_i=\frac{i+1/2}{M},
\qquad
X_0^{\pi(i)}=F_0^{-1}(u_i),
\qquad i=0,\ldots,M-1,
\label{eq:methods-stratified}
\end{equation}
where $F_0$ is the CDF of $f_0$ and $\pi$ is a random permutation. This gives
an even initial empirical law without tying quantile order to agent labels. The simulator audit uses both probability branches, all $100$ population
sizes, four seeds, $100$ microscopic rounds, and
$\rho\in\{0.00125,0.00175,0.0025,0.0035,0.005,
0.0075,0.01,0.015,0.02\}$, with reports at rounds
$0,25,$ $50,75,100$. This gives $1800$ parameter cases and $7200$ seeded
trajectories. Since the number of rounds is fixed, the physical horizon is
$100\rho^2/M$; the audit checks implementation and jump scaling before the
matched particle--PDE study, rather than serving as a common-time convergence
test. At each round the code verifies the attendance and update identities from
\eqref{eq:microscopic-actions}--\eqref{eq:microscopic-update},
$
m_n=\sum_i\delta_n^i
,$ and  $
X_{n+1}^i-X_n^i=h(M_c-m_n)\delta_n^i,
$ together with state, action, probability, and attendance bounds. These
checks catch errors in attendance counting, update sign, update scale, or
the entrant mask before any scientific comparison is made. The Bernoulli randomisation is checked conditionally on the current
propensities through
\begin{equation}
\begin{aligned}
z_n
&=
\frac{m_n-\sum_iP_n^i}
{\sqrt{\sum_iP_n^i(1-P_n^i)}},
\qquad P_n^i=p(X_n^i),
\\
Z_{\mathrm{global}}
&=
\frac{\sum_n m_n-\sum_{n,i}P_n^i}
{\sqrt{\sum_{n,i}P_n^i(1-P_n^i)}}.
\end{aligned}
\label{eq:methods-bernoulli-residuals}
\end{equation}
The predeclared screens
$|\overline z|\leq0.20$, $|s_z-1|\leq0.25$, and
$|Z_{\mathrm{global}}|\leq4$ are broad quality-control checks for systematic
bias or variance distortion, not formal hypothesis tests. Fixed-seed
sentinel cases must also reproduce identical final-state fingerprints and
scalar summaries. The numerical outcomes of these checks are reported in
Section~\ref{subsec:finite-time-certification}.

\subsection{Matched clocks, observables, and discrepancies}
\label{subsec:comparison-metrics}

For particle--PDE comparisons, the
microscopic update size, PDE time scale, and reported clock are fixed by
\begin{equation}
h=\frac{\rho}{\sqrt M},
\qquad
\tau=h^2=\frac{\rho^2}{M},
\qquad
\theta=(M-1)t.
\label{eq:frozen-scaling}
\end{equation}
$\rho$ sets the microscopic jump scale and $\theta$ is the scaled
time used in the figures and tables. Let 
\begin{equation}
\theta_{\max}(\rho)
=
0.40\left(\frac{\rho}{0.02}\right)^2
=
1000\rho^2.
\label{eq:methods-atlas-horizon}
\end{equation}
Here $\theta=0.40$ is the observation horizon used at the largest tested jump
scale, $\rho=0.02$. Since $\tau=\rho^2/M$, this choice corresponds to
approximately $1000M/(M-1)$ microscopic rounds per case. Let $S$ be the number of microscopic seeds. The seed-mean empirical
probability law is
\begin{equation}
\widehat\nu_M(\theta)
=
\frac{1}{S}\sum_{s=1}^{S}
\left[
\frac{1}{M}\sum_{i=1}^{M}
\delta_{p(X_s^i(\theta))}
\right],
\label{eq:methods-empirical-probability-law}
\end{equation}
where $\delta_y$ is a unit point mass at $y$. The empirical moments
$\widehat\alpha_M$ and $\widehat\beta_M$ are averaged over seeds in the same
way, and the PDE probability law is
$\nu_{\mathrm{PDE}}=p_\# f_{\mathrm{PDE}}$. Over a fixed comparison window
$\mathcal W$, the main discrepancies are
\begin{align}
D_\alpha
&=
\sup_{\theta\in\mathcal W}
|\widehat\alpha_M(\theta)-\alpha_{\mathrm{PDE}}(\theta)|,
\label{eq:methods-Dalpha}
\\
D_\beta
&=
\sup_{\theta\in\mathcal W}
|\widehat\beta_M(\theta)-\beta_{\mathrm{PDE}}(\theta)|,
\label{eq:methods-Dbeta}
\\
D_{W_1,p}
&=
\sup_{\theta\in\mathcal W}
W_1\!\left(\widehat\nu_M(\theta),\nu_{\mathrm{PDE}}(\theta)\right).
\label{eq:methods-DW1}
\end{align}
The Wasserstein metric is the principal full-law discrepancy because it
compares probability laws without choosing histogram bins.\footnote{For
one-dimensional laws, we compute
\(W_1(\mu,\nu)=\int_0^1 |F_\mu^{-1}(u)-F_\nu^{-1}(u)|\,du\).} 

For the finite-time sorting-related comparison, define the
probability-interior mass
\begin{equation}
S_\varepsilon^p(\theta)
=
\int_{\mathbb R}
\mathbf 1_{\{\varepsilon\leq p(x)\leq1-\varepsilon\}}
f(x,\theta)\,dx .
\label{eq:methods-probability-interior-mass}
\end{equation}
Its microscopic analogue is the seed-mean fraction of particles whose entry
probabilities lie in the same interval. The corresponding discrepancy is
\begin{equation}
D_{S_\varepsilon^p}
=
\sup_{\theta\in\mathcal W}
\left|
\widehat S_{\varepsilon,M}^p(\theta)
-
S_{\varepsilon,\mathrm{PDE}}^p(\theta)
\right|.
\label{eq:methods-probability-interior-error}
\end{equation}
We record $\varepsilon\in\{0.05,0.10,0.20\}$ and use
$\varepsilon=0.10$ in the primary behavioural screen. Since $p$ is
increasing, this diagnostic measures mass whose entry probabilities remain
away from their endpoint behaviour and is therefore sorting-related. It is
not identical to the whole-line sorting diagnostic $S_R$ in
\eqref{eq:sorting-definition}, which remains the direct long-time measure
used in Section~\ref{sec:long-time}. As an
auxiliary fixed-bin shape diagnostic, for a partition
$B_1,\ldots,B_K$ of $[0,1]$ we also record
$
H_K=\frac12\sum_{k=1}^{K}|\widehat m_k-m_k|,
$
where $\widehat m_k$ and $m_k$ are the microscopic and PDE masses in $B_k$.
This is a histogram half-$L^1$ diagnostic, so it is representation-dependent. All comparison windows are fixed before inspecting the discrepancies. The
finite-time atlas uses
$\theta_{\mathrm{burn}}=\min(0.05,\theta_{\max}/2)$, and the mechanism study
uses the final $95\%$ of each realised horizon. These burn-in rules remove a
short startup transient without choosing windows after seeing the results.

\subsection{Operational adequacy, uncertainty, and censoring}
\label{subsec:statistical-methods}

Raw discrepancies are reported before any pass--fail label. For a diagnostic
\(Q\), the operational threshold is
\begin{equation}
T_Q^{\mathrm{op}}(M)
=
\max\!\left\{
T_{Q,0.95}^{\mathrm{sampling}}(M)+T_Q^{\mathrm{PDE}},
\;T_Q^{\mathrm{practical}}
\right\}.
\label{eq:methods-operational-threshold}
\end{equation}
Here \(T_{Q,0.95}^{\mathrm{sampling}}\) is the \(95\)th percentile from
\(400\) matched samples of the reference law, \(T_Q^{\mathrm{PDE}}\) is the
numerical-resolution allowance, and \(T_Q^{\mathrm{practical}}\) is the
predeclared accuracy margin. The practical margins are design choices, not results:
\[
T_\alpha^{\mathrm{practical}}
=
T_\beta^{\mathrm{practical}}
=
0.01,
\, \, \, 
T_{W_1,p}^{\mathrm{practical}}=0.02,
\, \, \, 
\]
\[
T_{H_{40}}^{\mathrm{practical}}=0.10,
\, \, \, 
T_{H_{100}}^{\mathrm{practical}}=0.15,
\, \, \, 
T_{S_{0.10}^p}^{\mathrm{practical}}=0.05.
\]

The corresponding
PDE allowances are \(10^{-4},10^{-4},5\times10^{-4},5\times10^{-4},
5\times10^{-4}\), and \(10^{-3}\). We display \(R_Q=D_Q/T_Q^{\mathrm{op}}(M)\) with the raw discrepancy
\(D_Q\). The ratio \(R_Q>1\) means that the observed discrepancy exceeds the declared operational resolution at that
population size. Since the sampling part of the threshold decreases with
\(M\), \(R_Q\) can increase even when \(D_Q\) decreases; reporting both keeps
detectability separate from absolute error. Uncertainty is handled at the seed and case levels. Two-seed atlas ranges are
descriptive only. Cross-case
regressions treat each parameter case as one observation and use HC3
heteroskedasticity-robust standard errors \cite{MacKinnonWhite1985}; fits
based on only three population sizes are labelled exploratory. Off-capacity experiments start with \(a(0)\neq0\). Persistent entry into a
tolerance \(\varepsilon\) is defined by
\begin{equation}
T_\varepsilon
=
\inf\left\{
\theta:
|a(s)|\leq\varepsilon
\text{ for every stored }s\in[\theta,\theta_{\max}]
\right\}.
\label{eq:methods-persistent-entry}
\end{equation}
A trajectory must enter the tube and remain there. If entry is not
observed by \(\theta_{\max}\), the event time is right-censored rather than
set to the terminal horizon. We use 
\(\varepsilon=10^{-3}\) and a case-matched noise-aware tolerance estimated
from independent zero-offset microscopic controls.

\subsection{Mechanism-resolving diagnostics}
\label{subsec:mechanism-methods}

The  study separates sources of finite-time law discrepancy:
aggregate feedback through \(a(t)\) and \(b(t)\), finite-player dependence
beyond independent sampling, realised one-round changes in \(p(X)\), and weak-generator approximations.

\paragraph{Oracle intervention and corrected dependence}
The oracle calculation keeps the finite volume operator fixed but replaces
the PDE-generated paths \(a(t)\) and \(b(t)\) by piecewise-linear
interpolants of the microscopic seed means. For discrepancy \(D_Q\), define
\begin{equation}
I_Q^{\mathrm{abs}}
=
D_Q^{\mathrm{closed}}-D_Q^{\mathrm{oracle}},
\qquad
I_Q^{\mathrm{rel}}
=
\frac{I_Q^{\mathrm{abs}}}{D_Q^{\mathrm{closed}}},
\quad
D_Q^{\mathrm{closed}}\neq0.
\label{eq:methods-oracle-improvement}
\end{equation}
Positive \(I_Q^{\mathrm{rel}}\) means that supplying the microscopic
aggregate paths improves the comparison. To measure dependence, probability space is partitioned into bins
\(B_1,\ldots,B_K\). At a fixed report time in seed \(s\), define
\begin{equation}
N_{sk}
=
\sum_{i=1}^{M}
\mathbf 1_{\{p(X_s^i)\in B_k\}},
\qquad
\widehat\nu_s
=
\left(\frac{N_{s1}}{M},\ldots,\frac{N_{sK}}{M}\right).
\label{eq:methods-seed-histogram}
\end{equation}
The independent multinomial baseline and
corrected excess covariance are
\begin{equation}
B_M(\overline\nu)
=
\frac{\operatorname{diag}(\overline\nu)
-\overline\nu\overline\nu^{\mathsf T}}{M},
\qquad
C_{\mathrm{ex}}
=
\widehat C_{\mathrm{seed}}-B_M(\overline\nu),
\qquad
\chi_K^+
=
\sum_{j,k}\max\{(C_{\mathrm{ex}})_{jk},0\}, 
\label{eq:methods-closure-matrix}
\end{equation}
with seed mean \(\overline\nu\) and covariance
\(\widehat C_{\mathrm{seed}}\). \(\chi_K^+\) records positive bin co-fluctuation beyond what an
independent finite sample would already produce. The primary resolution is
\(K=20\), with \(K=10,40\) used for resolution checks; the reliability
screen is at least 6 seeds and \(M\geq5K\).

\paragraph{Direct jumps and weak generators}
The realised probability jump is
$
\Delta p_n^i=p(X_{n+1}^i)-p(X_n^i),
$
with \(J_{90}=Q_{0.90}(|\Delta p_n^i|)\) as the primary upper-tail
coordinate. Since non-entrants do not update, move frequencies and
conditional-nonzero summaries are also reported. Large jump streams are
stored by uniform one-pass reservoir sampling \cite{Vitter1985}, with
sentinel cases accumulated exactly. The weak-generator audit is a local one-step diagnostic. For a test
function \(\psi\), it compares successive approximations to
$
G\psi
=
\tau^{-1}
\mathbb E\!\left[\psi(X_{n+1})-\psi(X_n)\mid X_n\right].
$
The hierarchy is
\begin{equation}
G_{\mathrm{micro}}
\longrightarrow G_{\mathrm{LOO}}
\longrightarrow G_{\mathrm{nonlocal}}
\longrightarrow G_{\mathrm{KM2}}
\longrightarrow G_{\mathrm{PDE}} .
\label{eq:methods-generator-hierarchy}
\end{equation}
Here \(G_{\mathrm{micro}}\) is the exact finite-player one-step generator;
\(G_{\mathrm{LOO}}\) replaces heterogeneous leave-one-out attendance by a
binomial law with the same leave-one-out mean;
\(G_{\mathrm{nonlocal}}\) replaces focal leave-one-out information by global
closed-model moments while retaining the finite shift;
\(G_{\mathrm{KM2}}\) applies the second-order Kramers--Moyal expansion; and
\(G_{\mathrm{PDE}}\) evaluates the coded PDE weak form. The corresponding telescoping identity is
\begin{equation}
\begin{aligned}
G_{\mathrm{micro}}-G_{\mathrm{PDE}}
={}&
\underbrace{G_{\mathrm{micro}}-G_{\mathrm{LOO}}}
_{\text{attendance heterogeneity}}
+
\underbrace{G_{\mathrm{LOO}}-G_{\mathrm{nonlocal}}}
_{\text{leave-one-out/global replacement}}
\\
&+
\underbrace{G_{\mathrm{nonlocal}}-G_{\mathrm{KM2}}}
_{\text{finite-jump truncation}}
+
\underbrace{G_{\mathrm{KM2}}-G_{\mathrm{PDE}}}
_{\text{implementation identity}} .
\end{aligned}
\label{eq:methods-generator-decomposition}
\end{equation}
This decomposition is local to one smooth observable and one stored state; it
is not an additive decomposition of a global metric such as \(W_1\). Exact
Poisson--binomial quadrature is used for \(M\leq300\), with independent
Monte Carlo one-step estimates as implementation checks. Further details of
the generator construction are given in Supplementary
Section~\ref{subsec:supp-weak-generator-methods}.

\subsection{Off-capacity attraction and finite-population noise}
\label{subsec:off-capacity-methods}

The capacity-matched laws in \eqref{eq:methods-capacity-matched-set} have
\(a(0)\approx0\), so they test preservation near the capacity manifold. To
test attraction, separate frozen experiments start from prescribed aggregate
displacements,
$
\alpha_0^{\mathrm{target}}
=
\kappa(M)+\delta_\alpha^{\mathrm{req}},
$ where $
\delta_\alpha^{\mathrm{real}}
=
\int_{\mathbb R}p(x)f_0(x)\,dx-\kappa(M)
=
-a(0).
$
The realised displacement is recorded because finite-grid and finite-particle
initialisation can slightly change the requested value. Return to capacity is measured by
$
C_a
=
\frac{|a(\theta_{\max})|}{|a(0)|},$ $a(0)\neq0.$
Thus \(C_a<1\) indicates contraction toward capacity, and \(C_a\ll1\)
indicates strong return. We also record sign-correct return and persistent
entry into a tolerance tube around \(a=0\), using
\eqref{eq:methods-persistent-entry}. Zero-offset controls are handled
separately because \(C_a\) is undefined when \(a(0)\approx0\). The finite-population bridge uses replicated microscopic cases at
\(M\in\{30,100,300\}\), with case-matched PDE trajectories. These runs compare
aggregate paths, \(W_1\), and \(S_R\), while independent zero-offset controls
estimate the finite-population noise floor. Persistent entry is reported both
for \(\varepsilon=10^{-3}\) and for a case-matched noise-aware tolerance. The
results are analysed in Section~\ref{sec:return-to-capacity}.

\subsection{Long-time diagnostics and theorem connection}
\label{subsec:long-time-methods}

Long-time runs store the observables needed for the aggregate--sorting
separation discussed in Section~\ref{subsec:analytical-targets}:  \(|a(\theta)|\),  \(\beta(\theta)\), and  \(S_R(\theta)\). We also store the proof-facing quantity
\(\phi(\theta)=\beta(\theta)g_2(\theta)^3\), where
\(g_2(\theta)=\int_{\mathbb R}(p(x)f(x,\theta))^2\,dx\), for comparison with
the analytical sorting argument \cite{BouDagherPerepelitsaZatorska2026}. Domain safety is monitored by the edge mass in the outer \(10\%\) of the
computational box, with headline trajectories repeated on enlarged domains. The long-time
results are reported in Section~\ref{sec:long-time}.

\subsection{Sensitivity and reproducibility}
\label{subsec:reproducibility}
Sensitivity checks vary grid/domain, report times, bins, seeds, reservoir
size, derivative step, Monte Carlo repetitions, and analysis window. Failed,
skipped, censored, and excluded cases remain in audit tables; invalid
regressions are omitted. Run provenance records configurations, seeds,
outputs, checksums, and scripts, and fixed-seed repeats must reproduce
identical results.

\section{Certified finite-time validity is observable dependent}
\label{sec:finite-time-validity}

Finite-time agreement depends on the observable: the PDE may reproduce mean
entry and within-agent uncertainty without matching bounded-window mass or
the complete probability law. We therefore audit the PDE solver and
microscopic simulator independently before their matched comparison.

\subsection{Independent numerical verification}
\label{subsec:finite-time-certification}

Throughout this section, a numerical result is described as ``certified'' when
the corresponding implementation passed the predeclared convergence,
conservation, boundedness, reproducibility, and calibration checks in
Section~\ref{subsec:independent-solvers}. These preliminary audits ensure that
a later particle--PDE discrepancy is not simply an artefact of a nonconverged
PDE solver or an incorrectly implemented particle update. The four-grid refinement procedure and empirical order $q$ are defined in
Section~\ref{subsec:independent-solvers}. Across the primary moment and law
diagnostics in fourteen branch--population cases,
$
1.9785\leq q\leq2.0132.
$
Thus halving the mesh width reduced successive-grid differences by
approximately a factor of four. This near-second-order self-convergence shows
that the deterministic numerical error contracts predictably under the
production space--time refinement protocol and supports using the $801$-cell
solution as the finite-time reference. It is an empirical result for the
coupled refinement protocol. The remaining PDE checks concern the computed density $f$. The mass defect
$
\left|\int_{\Omega}f(x,t)\,dx-1\right|
$
was at most $2.00\times10^{-15}$, while the integrated negative part
$
\int_{\Omega}\max\{-f(x,t),0\}\,dx
$
remained zero and therefore below tolerance. The mass in the monitored outer
part of the finest computational domain was at most
$5.68\times10^{-26}$. These checks show that the numerical
density remains normalised, does not develop resolved negative values, and is
not being distorted by the artificial boundary; see Supplementary
Table~\ref{tab:supp-pde-verification}. The microscopic simulator was audited independently over $1800$ parameter
cases and $7200$ seeded trajectories. For the update identity, the residual
$
r_{\mathrm{upd}}
=
\max_{n,i}
\left|
(X_{n+1}^{i}-X_n^{i})
-h(M_c-m_n)\delta_n^i
\right|
$
should vanish algebraically. Its observed maximum,
$4.44\times10^{-16}$, is consistent with floating-point roundoff. This is a
code-integrity check: an error in indexing, broadcasting, update order, or the
entrant mask would make the residual appreciably nonzero. The attendance
identity was satisfied exactly. The Bernoulli residuals defined in
\eqref{eq:methods-bernoulli-residuals} also satisfied
$
\max |Z_{\mathrm{global}}|=3.06<4,
$
where $4$ is the predeclared calibration screen. Because the states evolve
adaptively, this is a quality-control diagnostic for systematic simulation
bias rather than an independent-sample hypothesis test. The complete
microscopic audit is reported in Supplementary
Table~\ref{tab:supp-micro-verification}. The dependence of realised one-round probability changes on $M$ and $\rho$ is
a mechanism question rather than a code-integrity check and is 
analysed in Section~\ref{subsec:mechanism-jumps}.

\begin{figure}[t]
\centering
\IfFileExists{figures/fig03_finite_time_validity.pdf}{%
\includegraphics[width=\textwidth]
{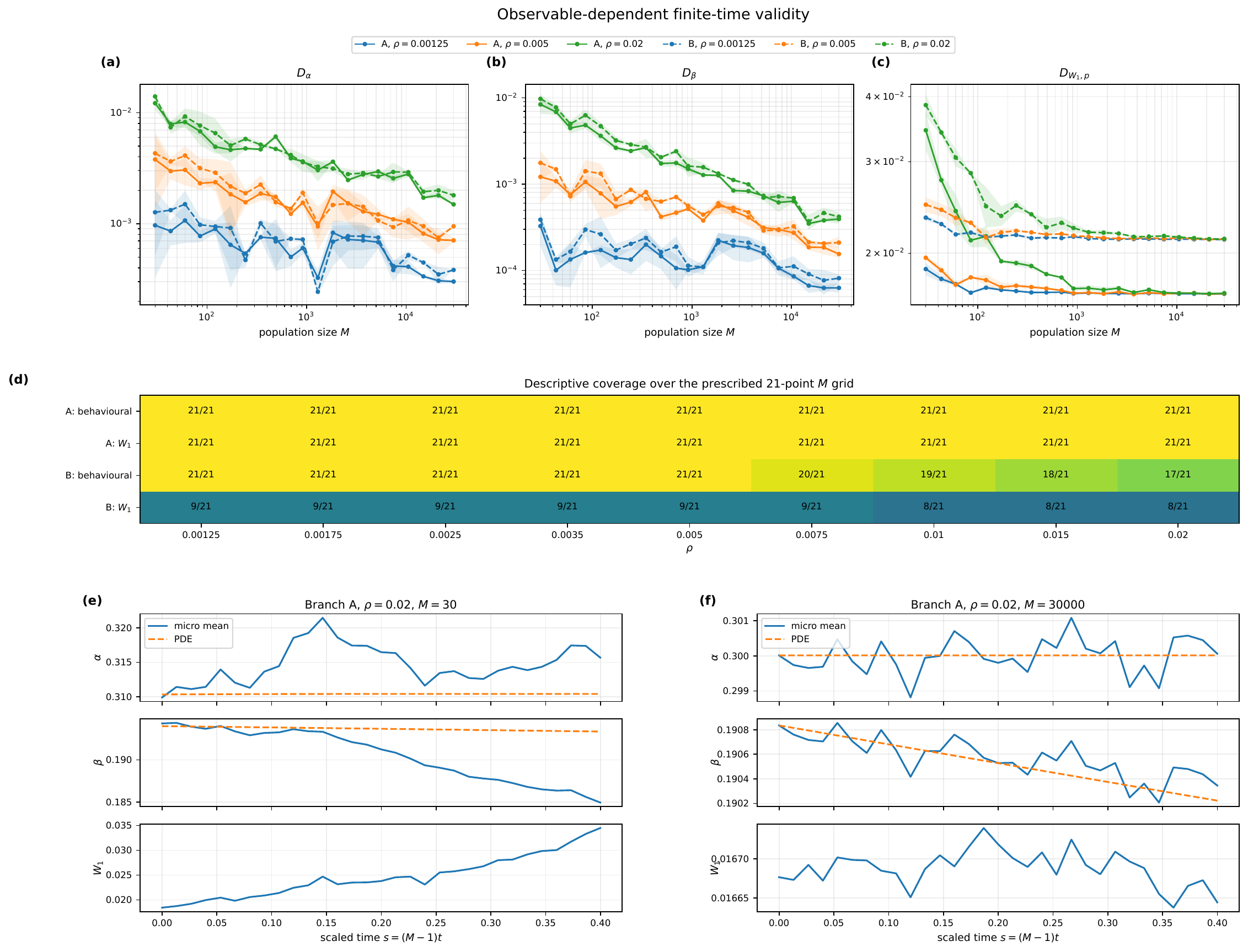}%
}{%
\fbox{\parbox[c][0.48\textheight][c]{0.94\textwidth}{%
\centering
Placeholder for
\texttt{fig03_finite_time_validity.pdf}.}}%
}
\caption{Observable-dependent finite-time validity.
Panels~(a)--(c) show $D_\alpha$, $D_\beta$, and $D_{W_1,p}$ against
population size for representative $\rho$ values. Colours encode
$\rho$, line style distinguishes Branches A and B, and the light bands
are two-seed minimum--maximum ranges. Panel~(d) reports coverage over
the prescribed $M$ grid: each row is one branch--criterion pair, each
column fixes $\rho$, and each cell gives the number of passing
populations out of $21$. Panels~(e)--(f) compare Branch~A at
$\rho=0.02$ for $M=30$ and $M=30000$. }
\label{fig:finite-time-validity}
\end{figure}

\subsection{Aggregate and sorting-related accuracy}
\label{subsec:finite-time-aggregate}

The matched finite-time atlas contains
$
2\ \text{branches}\times9\ \rho\text{-values}\times21\ M\text{-values}
=378
$
particle--PDE cases, with $30\leq M\leq30000$. Because
$\theta_{\max}=1000\rho^2$ in \eqref{eq:methods-atlas-horizon}, larger
$\rho$ means both stronger jumps and a longer scaled observation window.
Comparisons across $\rho$ therefore measure their combined effect, not jump
size alone. The observables $\alpha$ and $\beta$ are defined in
\eqref{eq:aggregate-observables}--\eqref{eq:beta-definition}, and their
discrepancies in
\eqref{eq:methods-Dalpha}--\eqref{eq:methods-Dbeta}.
Figure~\ref{fig:finite-time-validity}(a)--(b) shows both errors against $M$
for representative $\rho$ values. They broadly decrease with population
size and are largest under the high-$\rho$ protocol. The light bands are
two-seed minimum--maximum ranges, not confidence intervals. Supplementary
Figure~\ref{fig:supp-rho-sensitivity-selected-M} gives the complementary
view against $\rho$: its influence is strongest at small $M$, whereas at
large $M$ the aggregate errors are smaller and $D_{W_1,p}$ is nearly flat
in $\rho$. For each branch and $\rho$, Table~\ref{tab:finite-time-summary} first takes
the median over the $21$ population sizes and then reports the range over
the nine $\rho$ rows. Even the upper endpoints of the median $D_\alpha$ and
$D_\beta$ ranges remain below the predeclared practical margins
$
T_\alpha^{\mathrm{practical}}
=
T_\beta^{\mathrm{practical}}
=
0.01
$
from Section~\ref{subsec:statistical-methods}. Supplementary
Figure~\ref{fig:supp-compact-finite-time-diagnostics}(a) confirms the
small-$M$/large-$\rho$ concentration over the complete atlas. A case is behaviourally adequate when $D_\alpha$, $D_\beta$, and
$D_{S_{0.10}^p}$ from
\eqref{eq:methods-probability-interior-error} all satisfy their operational
thresholds \eqref{eq:methods-operational-threshold}. This tests finite-time
particle--PDE agreement, not attainment of the long-time sorting limit.
Branch~A passes all $189$ cases, whereas Branch~B passes $179$ of $189$.
The $\alpha$ and $\beta$ errors pass throughout
[Supplementary Figure~
\ref{fig:supp-compact-finite-time-diagnostics}(b)], so the only failing
component of the Branch~B behavioural screen is the probability-interior
mass \eqref{eq:methods-probability-interior-error}. In those ten cases, the microscopic and PDE fractions with
$0.10\leq p(X)\leq0.90$ differ beyond the threshold.
Figure~\ref{fig:finite-time-validity}(d) reports the number of passing
populations out of $21$ at each $\rho$.

\begin{table}[t]
\centering
\caption{Finite-time summary over the 9 $\rho$ rows. Each discrepancy
range is the minimum and maximum, over $\rho$, of the median across the
$21$ population sizes. Coverage gives the total number of passing cases,
followed in parentheses by the least favourable $\rho$-row coverage. The $W_1$ criterion additionally requires behavioural adequacy.}
\label{tab:finite-time-summary}
\small
\renewcommand{\arraystretch}{0.96}
\resizebox{\textwidth}{!}{%
\begin{tabular}{lccccc}
\toprule
Branch
& median $D_\alpha$ range
& median $D_\beta$ range
& median $D_{W_1,p}$ range
& behavioural coverage
& $W_1$ coverage\\
\midrule
A
& $6.82\times10^{-4}$--$3.641\times10^{-3}$
& $1.34\times10^{-4}$--$1.504\times10^{-3}$
& $0.016751$--$0.017186$
& $189/189$ $(21/21)$
& $189/189$ $(21/21)$\\
B
& $7.31\times10^{-4}$--$3.581\times10^{-3}$
& $1.72\times10^{-4}$--$1.624\times10^{-3}$
& $0.021375$--$0.022356$
& $179/189$ $(17/21)$
& $78/189$ $(8/21)$\\
\bottomrule
\end{tabular}%
}
\end{table}

\subsection{Finite-population excess and residual law discrepancy}
\label{subsec:finite-time-law}

Section~\ref{subsec:finite-time-aggregate} established close agreement for
the aggregate observables. We now ask the stronger question of whether the
PDE reproduces the complete distribution of entry probabilities. The
microscopic empirical law, PDE pushforward, and their worst-over-window
Wasserstein discrepancy $D_{W_1,p}$ are defined in
\eqref{eq:methods-empirical-probability-law}--\eqref{eq:methods-DW1}.
Panels~\ref{fig:finite-time-validity}(e)--(f) illustrate the distinction. At
$M=30$, discrepancies are visible in both the aggregate trajectories and
$W_{1,p}$. At $M=30000$, $\alpha$ and $\beta$ follow the PDE much more
closely, while $W_{1,p}$ remains nonzero. This is possible because
$\alpha$ and $\beta$ are only two functionals of the probability law and do
not determine it uniquely:
$
\alpha_{\mathrm{micro}}\approx\alpha_{\mathrm{PDE}},
\,\,\,
\beta_{\mathrm{micro}}\approx\beta_{\mathrm{PDE}},
\,\,\,
W_1\left(\nu^{\mathrm{micro}},\nu^{\mathrm{PDE}}\right)>0.
\label{eq:finite-time-observable-hierarchy}
$
Since both systems use the same $\kappa(M)$, agreement in $\alpha$ also
implies agreement in the capacity error $a=\kappa-\alpha$. Thus accurate
capacity-restoring dynamics do not require exact agreement of the complete
probability laws. Figure~\ref{fig:finite-time-validity}(c) shows how the law discrepancy
changes with population size. At small $M$, $D_{W_1,p}$ is elevated,
especially under the high-$\rho$ protocol. It then decreases towards an
approximately flat branch-dependent level. We call the small-$M$ elevation
above this level the \emph{finite-population excess}. The complete atlas in
Supplementary Figure~
\ref{fig:supp-compact-finite-time-diagnostics}(a) confirms this pattern, and
Table~\ref{tab:finite-time-summary} reports the branchwise median ranges.
Increasing $M$ therefore reduces the finite-population excess, but not the
entire measured law discrepancy. A nonzero raw $W_1$ value is not automatically an operational failure. The
threshold \eqref{eq:methods-operational-threshold} includes an allowance for
sampling variability in the finite microscopic law. This allowance is
largest at small $M$ and decreases as $M$ grows. Branch~A remains below the
nested $W_1$ threshold in all $189$ cases, so its nonzero law discrepancy is
operationally acceptable throughout the atlas. Branch~B satisfies the
criterion in only $78$ of $189$ cases. Its $\rho$-specific median
discrepancies, $0.021375$--$0.022356$, lie slightly above the practical
margin $0.02$ (Table~\ref{tab:finite-time-summary}); as the sampling
allowance contracts, this level becomes detectable. The coverage boundary
in Figure~\ref{fig:finite-time-validity}(d) therefore reflects increasing
resolution of the test, rather than a sudden growth of the raw discrepancy. For completeness, the fixed-bin diagnostic compares the masses assigned to
the same probability bins:
$
D_{\mathrm{hist}}
=
\frac12\sum_j
\left|H_j^{\mathrm{micro}}-H_j^{\mathrm{PDE}}\right|.
$
Because a small displacement across a bin edge can change this quantity
substantially, it depends strongly on the chosen binning. We therefore retain
it only as a representation-sensitive shape check; see Supplementary
Figure~\ref{fig:supp-compact-finite-time-diagnostics}(c). These results establish a law-level discrepancy but leave its origin
unresolved. Section~\ref{sec:mechanism} goes beyond pass--fail validation to
a mechanism-resolving diagnosis: by isolating aggregate-feedback closure,
finite-player dependence, and finite-jump and local-generator approximations,
it tests which approximation steps materially create or amplify the
discrepancy, and which do not.

\section{Mechanisms of the finite-time law discrepancy}
\label{sec:mechanism}

Section~\ref{subsec:finite-time-law} showed that close agreement in
\(\alpha\) and \(\beta\) does not imply equality of the microscopic and PDE
probability laws. Throughout this section,
\(D_{W_1,p}^{\mathrm{closed}}\) denotes the discrepancy
\eqref{eq:methods-DW1} for the unmodified closed PDE, evaluated over the
final \(95\%\) of each realised horizon as specified in
Section~\ref{subsec:comparison-metrics}. It measures the law-level
difference but does not explain its origin. As reviewed in Section~\ref{subsec:closed-pde}, two approximation steps are
central. First, the full \(M\)-particle Kolmogorov equation is expanded to
second order in \(h\): contributions of orders \(h/\tau\) and
\(h^2/\tau\) are retained, while \(O(h^3)/\tau\) is discarded under
\(h,\tau\ll1\) and \(h^2/\tau\sim1\); see Section~3 of
\cite{BouDagherPerepelitsaZatorska2026}. Second, the marginal equation is
closed through
$
g(x,y,t)=f(x,t)f(y,t),
\,\,\,
l(x,y,z,t)=f(x,t)f(y,t)f(z,t),
$
as in the molecular-chaos closure of Section~3 of
\cite{BouDagherPerepelitsaZatorska2026}. These are, respectively, the
second-order Kramers--Moyal truncation and the molecular-chaos closure. The measured \(W_1\) difference may also include finite empirical sampling,
probability-map geometry, and accumulation over many rounds. We therefore
test specific mechanisms by asking four questions. \emph{First, is there finite-player dependence beyond sampling noise?}
The molecular-chaos factorisation treats particles as independent, but
finite bin counts fluctuate even under independence. Section~
\ref{subsec:mechanism-closure} subtracts this multinomial sampling covariance
from the observed seed-to-seed covariance. Any excess that remains is
evidence, within this binned diagnostic, of dependence not represented by the
closure. \emph{Second, do inaccurate aggregate paths explain the law discrepancy?} 
The oracle in Section~\ref{subsec:mechanism-oracle} changes only the
PDE-generated coefficient paths \(a(t)\) and \(b(t)\), replacing them by
their microscopic seed means. A reduction in \(D_{W_1,p}\) would show that
aggregate-feedback error explains part of the law discrepancy; otherwise,
those paths are not sufficient to explain it. \emph{Third, how large are the finite microscopic jumps?}
The update
produces a propensity shift and a corresponding probability change,
$
\Delta x_n^i
=h(M_c-m_n)\delta_n^i;
\,\,\,
\Delta p_n^i
=p(X_n^i+\Delta x_n^i)-p(X_n^i);
\,\,\,
\psi(x+\Delta x)-\psi(x)
=\psi'(x)\Delta x
+\frac{1}{2}\psi''(x)(\Delta x)^2
+O\!\left(|\Delta x|^3\right).
$
The Kramers--Moyal approximation expands the finite shift \(\Delta x\),
whereas \(\Delta p\) records how that same shift appears in the probability
space where \(W_1\) is measured. Thus \(|\Delta p|\) indicates the realised
jump scale relevant to the law comparison. Section~\ref{subsec:mechanism-jumps} measures these jumps, and
Section~\ref{subsec:mechanism-plane} compares the jump and dependence
diagnostics with each other and with \(D_{W_1,p}^{\mathrm{closed}}\). \emph{Fourth, which approximation changes the local dynamics most?}
At a fixed microscopic state and for a fixed smooth observable, the
weak-generator audit in Section~\ref{subsec:mechanism-generator} changes one
step of the hierarchy \eqref{eq:methods-generator-hierarchy} at a time to
separate the effects of attendance heterogeneity, the closure-related replacement of focal
leave-one-out information by global moments, and the truncation of the exact
finite shift at second order.

\subsection{Corrected finite-player dependence}
\label{subsec:mechanism-closure}

\begin{figure}[!htbp]
    \centering
    \IfFileExists{figures/supplement/figS10_closure_resolution.pdf}{%
        \includegraphics[
          width=0.88\textwidth,
          height=0.70\textheight,
          keepaspectratio
        ]{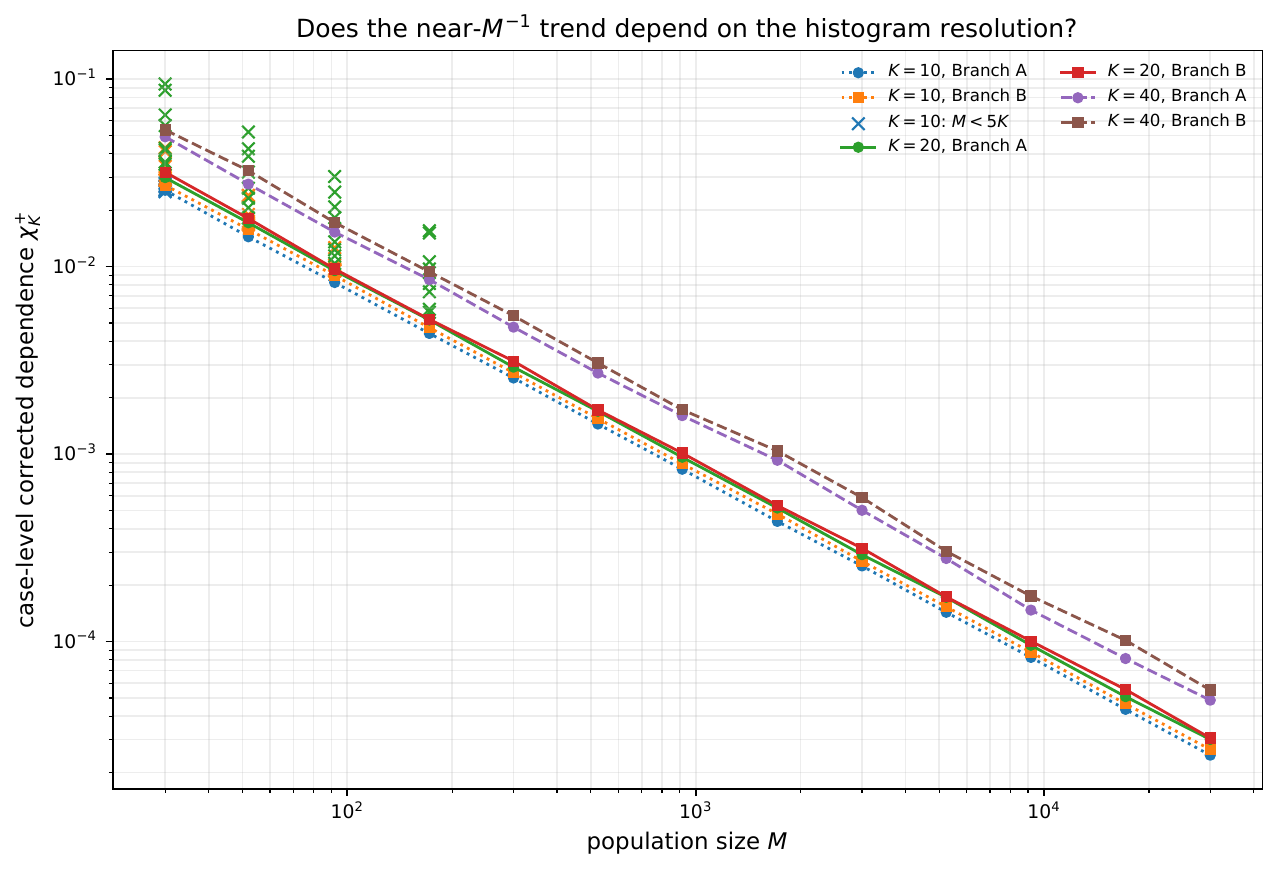}%
    }{%
        \fbox{Run the Section 5 generator notebook.}%
    }
    \caption{Resolution and reliability checks for corrected finite-player
    dependence. The score $\chi_{\mathrm{ex}}^+$ is computed at
    $K=10,20,40$, with each resolution using its own
    independent-multinomial baseline. Although its numerical level depends on
    $K$, the nearly parallel log--log trends preserve the approximate
    $M^{-1}$ decay. Marked points fail $M\geq5K$ and are omitted only from
    the reliability-restricted fit.}
    \label{fig:supp-closure-resolution}
\end{figure}

At a fixed report time, each microscopic seed produces the probability-bin
fractions \(\widehat\nu_s\) defined in
\eqref{eq:methods-seed-histogram}. Their covariance
\(\widehat C_{\mathrm{seed}}\) measures how the bin occupancies vary across
seeds. Even if the particles were perfectly independent, two finite samples
of \(M\) particles would not place exactly the same numbers of particles in
every bin. Thus \(\widehat C_{\mathrm{seed}}\) contains ordinary sampling
variability as well as any dependence between particles. The matrix \(B_M(\overline\nu)\) in
\eqref{eq:methods-closure-matrix} is the theoretical covariance predicted
for \(M\) independent draws from the common bin law \(\overline\nu\). It is
therefore the finite-bin independence benchmark corresponding to the
molecular-chaos factorisation in equation~(3.7) of
\cite{BouDagherPerepelitsaZatorska2026}. The correction
\(
C_{\mathrm{ex}}
=\widehat C_{\mathrm{seed}}-B_M(\overline\nu)
\),\eqref{eq:methods-closure-matrix}, removes this predicted
sampling covariance from the observed covariance. Under perfect independence,
\(C_{\mathrm{ex}}\) should be close to zero, apart from finite-seed estimation
noise. A systematic residual instead identifies binned dependence not
represented by the closure. The score \(\chi_K^+\) in \eqref{eq:methods-closure-matrix} sums the positive
entries of \(C_{\mathrm{ex}}\), preventing positive and negative residuals
from cancelling. A large value therefore means that some bin masses
co-fluctuate more strongly than independent sampling predicts.  For the primary resolution \(K=20\), each
\((\mathrm{branch},\rho,M)\) case is summarised over the post-startup window
by
\begin{equation}
\chi_{\mathrm{ex}}^+
=
Q_{0.90}\!\left(
\{\chi_{20}^+(\theta):\theta\in\mathcal W\}
\right).
\label{eq:mechanism-case-closure}
\end{equation}
The \(90\)th percentile represents a repeatedly reached upper-tail level
without allowing one isolated maximum to determine the case. The main question is whether this excess over the molecular-chaos benchmark
decreases as \(M\) grows. We estimate the trend with
\begin{equation}
\chi_{\mathrm{ex}}^+
\approx
C_\chi M^{\gamma_M}\rho^{\gamma_\rho}
\exp\!\left(\gamma_B\mathbf 1_{\{B\}}\right),
\label{eq:mechanism-closure-power-law}
\end{equation}
where \(C_\chi\) is a scale constant, \(\gamma_M\) measures the population
trend, \(\gamma_\rho\) measures the stress dependence, and
\(\exp(\gamma_B)\) is the Branch~B-to-A multiplier. A common \(\gamma_M\)
tests one population trend across both branches, while \(\gamma_B\) allows
their fitted levels to differ. This is a descriptive fit to the data: after
taking logarithms, we fit it by ordinary least squares and report HC3 robust
uncertainty \cite{MacKinnonWhite1985}. Across the \(104\) strictly positive cases,
\(\widehat\gamma_M=-1.001017\), with HC3 standard error \(0.003876\) and
\(95\%\) interval \([-1.008708,-0.993326]\)
(Table~\ref{tab:supp-closure-oracle}). The interval contains \(-1\) and
excludes zero, supporting inverse population scaling rather than a flat
trend. At fixed \(\rho\) and branch, doubling \(M\) multiplies the fitted
score by
$
2^{\widehat\gamma_M}
=2^{-1.001017}
=0.4996.
$
Thus doubling the population approximately halves the corrected dependence
excess. By comparison, doubling \(\rho\) multiplies the score by
\(2^{0.129224}\simeq1.094\), an increase of \(9.4\%\), while Branch~B is
\(\exp(0.049603)\simeq1.051\) times Branch~A at the same \(M\) and \(\rho\)
(Table~\ref{tab:supp-closure-oracle}). Population size therefore has the
largest fitted effect on these matched comparisons. The nearly linear
log--log decline in Figure~\ref{fig:closure-oracle}(a) has
\(R^2=0.998718\). Robustness checks using the occupancy restriction, alternative bin
resolutions \(K=10,40\), and leave-one-\(\rho\)-out fits all preserve the
near-\(M^{-1}\) trend; 
Figure~\ref{fig:supp-closure-resolution}. Hence the result is not driven by
sparse bins, one stress level, or the primary bin width. This is empirical evidence that the specific binned
finite-player dependence omitted by the molecular-chaos closure weakens over
the audited population range.

\subsection{Does supplying microscopic aggregate paths repair the law?}
\label{subsec:mechanism-oracle}

\begin{figure}[t]
    \centering
    \IfFileExists{figures/fig04_closure_oracle.pdf}{%
        \includegraphics[width=\textwidth]
        {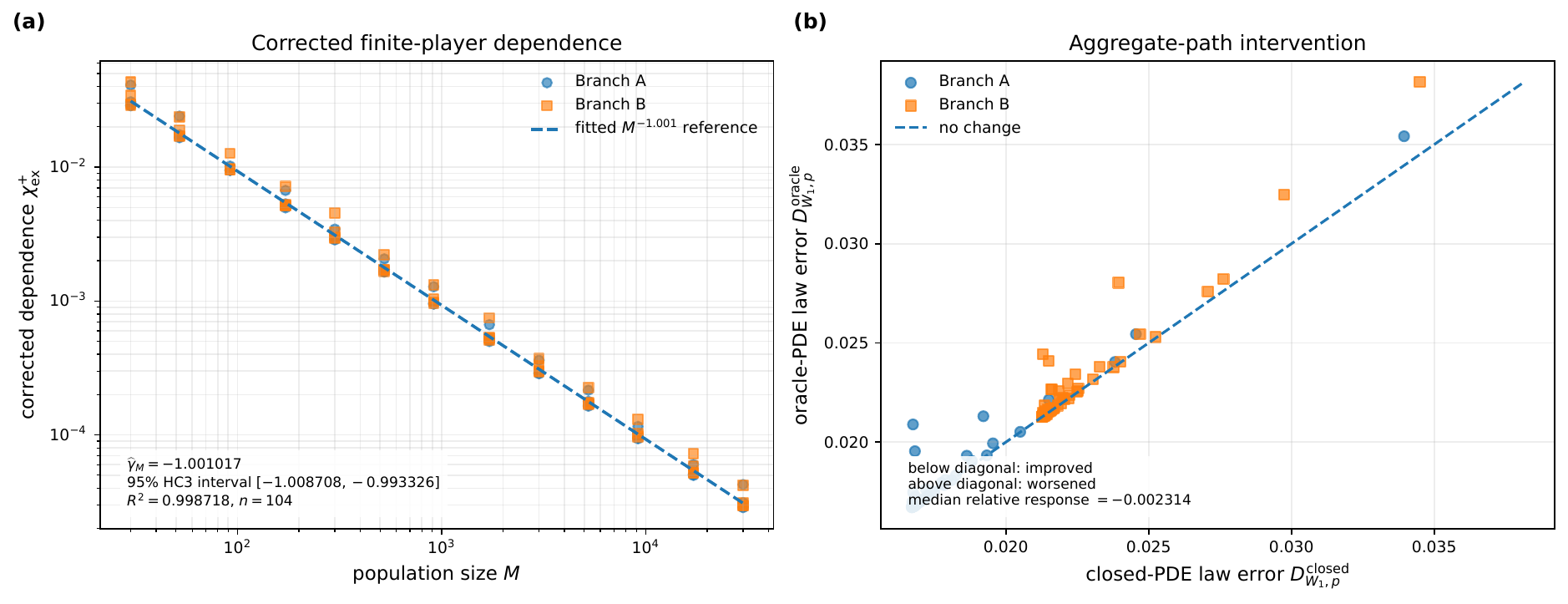}%
    }{%
        \fbox{\parbox[c][0.33\textheight][c]{0.94\textwidth}{\centering
        Run the Section 5 figure notebook to create\\
        \texttt{figures/fig04\_closure\_oracle.pdf}.}}
    }
    \caption{Corrected finite-player dependence and aggregate-path
    intervention.  \textbf{(a)} The corrected dependence score
    \(\chi_{\mathrm{ex}}^+\) versus population size \(M\), with one point per
    \((\mathrm{branch},\rho,M)\) case. \textbf{(b)} Closed-PDE law
    error versus oracle law error.  The dashed diagonal denotes no change;
    points below it improve.}
    \label{fig:closure-oracle}
\end{figure}

The closed PDE computes its coefficient paths from its own evolving law, \eqref{eq:aggregate-observables}.  The oracle intervention of
Section~\ref{subsec:mechanism-methods} reruns the same PDE from the same
calibrated initial law, on the same grid, with the same finite-volume
discretisation and time integrator, changing only the coefficient paths:
\begin{equation*}
\begin{aligned}
a_{\mathrm{PDE}}(t)
&=\kappa(M)-\alpha_{\mathrm{PDE}}(t)
&&\longrightarrow&&
a_{\mathrm{oracle}}(t)
=\kappa(M)-\overline{\alpha}_{\mathrm{micro}}(t),\\
b_{\mathrm{PDE}}(t)
&=\alpha_{\mathrm{PDE}}(t)
  \bigl(1-\alpha_{\mathrm{PDE}}(t)\bigr)
&&\longrightarrow&&
b_{\mathrm{oracle}}(t)
=\overline{b}_{\mathrm{micro}}(t).
\end{aligned}
\end{equation*}
Here the bars denote means over the same eight microscopic seeds; both paths
are interpolated linearly. These realised paths would be unavailable to a stand-alone PDE prediction,
hence the term \emph{oracle}.  The test deliberately favours the
aggregate-path explanation: if errors in \(a(t)\) and \(b(t)\) drive the law
discrepancy, supplying their observed microscopic paths should reduce it.
We measure this using \(I_{W_1}^{\mathrm{rel}}\),
\eqref{eq:methods-oracle-improvement}, for which positive values indicate
improvement.  Because the same eight seeds supply both the paths and the
microscopic comparison law, this is an in-sample mechanism test rather than
a predictive validation. Across the \(104\) paired cases, the median response is
\(-2.314\times10^{-3}\), a \(0.23\%\) deterioration.  The upper quartile is
\(-1.95\times10^{-4}\), so at least \(75\%\) of cases do not improve; even
the \(90\)th percentile is only \(2.52\times10^{-4}\), or \(0.025\%\)
improvement (Table~\ref{tab:supp-closure-oracle}).  Accordingly, the points
in Figure~\ref{fig:closure-oracle}(b) lie mostly on or above the equality
line. Supplying the observed aggregate
paths therefore does not systematically repair the probability law:
aggregate-path error alone is insufficient to explain the discrepancy.

\FloatBarrier

\subsection{Realised one-round probability changes}
\label{subsec:mechanism-jumps}

\begin{figure}[t]
    \centering
    \IfFileExists{figures/fig05_jump_mechanism.pdf}{%
        \includegraphics[width=\textwidth]
        {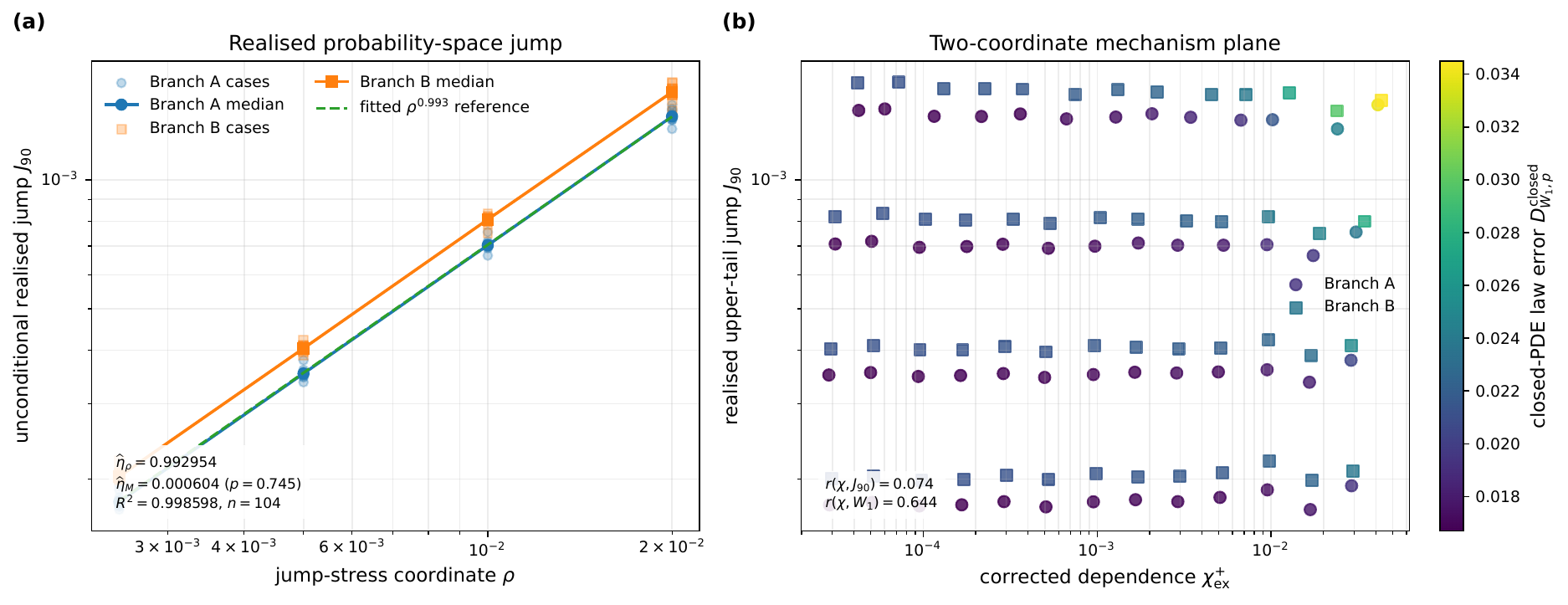}%
    }{%
        \fbox{\parbox[c][0.33\textheight][c]{0.94\textwidth}{\centering
        Run the Section 5 figure notebook to create\\
        \texttt{figures/fig05\_jump\_mechanism.pdf}.}}
    }
    \caption{\textbf{(a)} Primary unconditional \(J_{90}\) versus
    \(\rho\).  Faint points show all \(104\) cases and curves show branch
    medians.  Doubling \(\rho\) nearly doubles \(J_{90}\), while the fitted
    population effect is negligible
    (Table~\ref{tab:supp-jump-regressions}).  \textbf{(b)} \(J_{90}\) versus
    \(\chi_{\mathrm{ex}}^+\), coloured by
    \(D_{W_1,p}^{\mathrm{closed}}\); symbols distinguish the branches.
    Larger \(M\) tends to move cases left and larger \(\rho\) upward.  The
    two axes have correlation \(0.0737\), confirming that they order the
    cases differently; the colour overlay shows association rather than an
    additive error decomposition
    (Supplementary Figure~\ref{fig:supp-law-associations}).}
    \label{fig:jump-mechanism}
\end{figure}

\begin{figure}[!htbp]
    \centering
    \IfFileExists{figures/supplement/figS12_jump_structure.pdf}{%
        \includegraphics[
          width=\textwidth,
          height=0.72\textheight,
          keepaspectratio
        ]{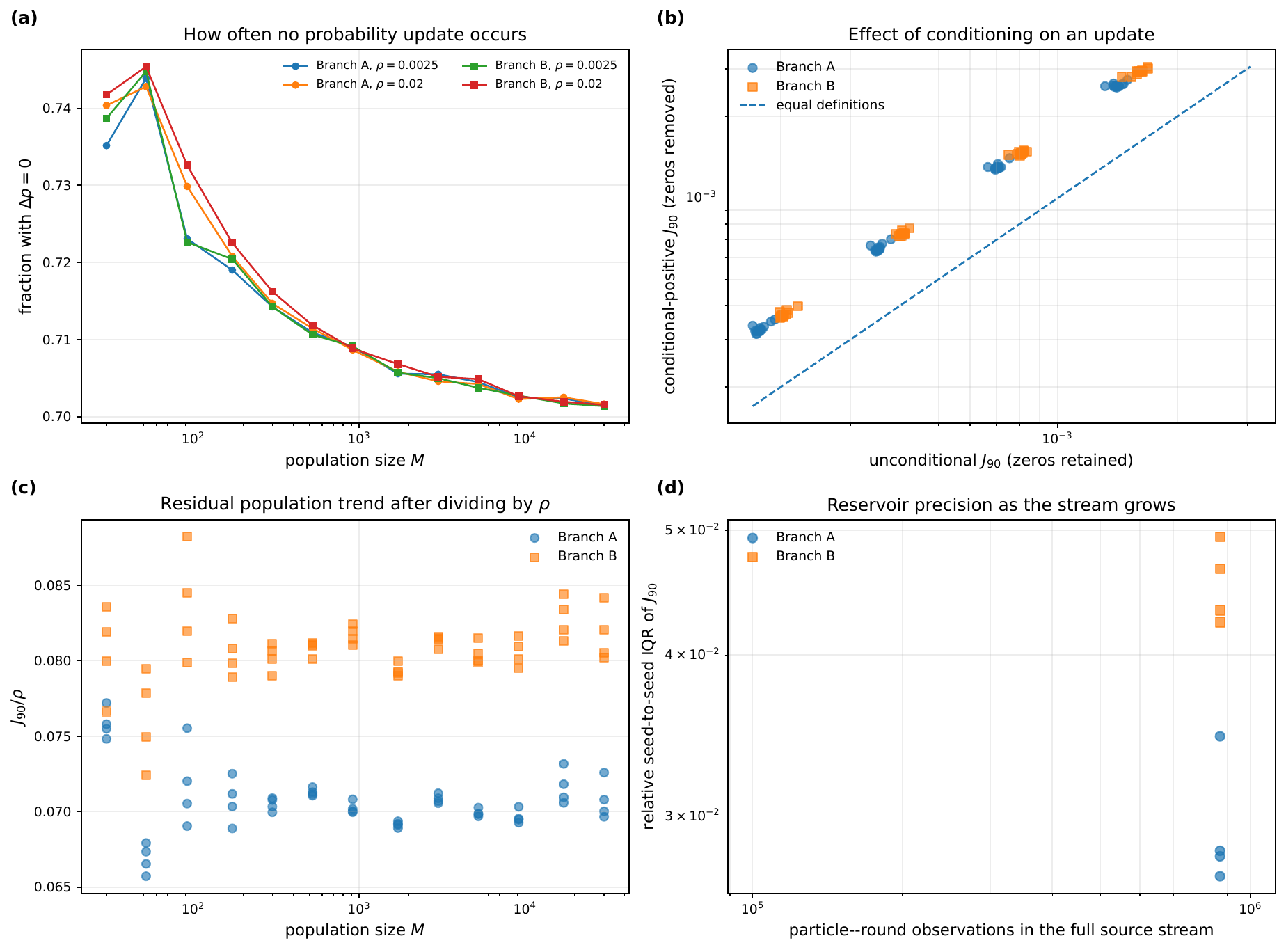}%
    }{\fbox{Run the Section 5 generator notebook.}}
    \caption{\textbf{(a)} Fraction of particle--round observations with
    $\Delta p=0$ at the smallest and largest tested $\rho$ values.
    \textbf{(b)} Unconditional versus conditional-positive case-level
    $90$th percentiles; points above the equality line show the larger move
    size after zero updates are removed. \textbf{(c)} $J_{90}/\rho$ against
    $M$; approximate flatness is the visual counterpart of the negligible
    residual $M$ exponent in the unconditional fit. \textbf{(d)} Relative
    seed-to-seed interquartile range versus source-stream size. The absence of
    systematic growth checks that the fixed reservoir remains adequate as the
    full stream becomes larger.}
    \label{fig:supp-jump-structure}
\end{figure}

For the realised probability jump
\(\Delta p_n^i=p(X_{n+1}^i)-p(X_n^i)\), the primary case statistic over the
post-startup window, defined as the final \(95\%\)
of each realised horizon in Section~\ref{subsec:comparison-metrics},
is the mean of the six seed-level 90th percentiles,
\begin{equation}
J_{90}
=
\frac{1}{6}\sum_{s=1}^{6}
Q_{0.90}^{(s)}\!\left(|\Delta p|\right).
\label{eq:mechanism-J90}
\end{equation}
For large streams, each seed is represented by a uniform one-pass reservoir
of at most \(10^5\) observations \cite{Vitter1985}.  Supplementary
Figure~\ref{fig:supp-jump-structure}(d) shows that the relative seed-to-seed
dispersion does not increase systematically with source-stream size. By the microscopic update \eqref{eq:microscopic-update}, non-entrants have
\(\Delta p_n^i=0\); an entrant also has zero change when \(m_n=M_c\).
Consequently, the unconditional jump law has a substantial atom at zero:
approximately \(70\%\)--\(75\%\) of the observations in the representative
cases of Supplementary Figure~\ref{fig:supp-jump-structure}(a) are zero.  The
primary statistic \(J_{90}\) retains them and therefore reflects both update
frequency and move size.  As a sensitivity analysis, \(J_{90}^{+}\) removes
the zeros before the seed-level 90th percentiles are computed, thereby
isolating the size of nonzero moves; the two definitions are compared in
Supplementary Figure~\ref{fig:supp-jump-structure}(b). The scaling \(h=\rho/\sqrt M\) in \eqref{eq:frozen-scaling} is designed to
offset attendance fluctuations of order \(\sqrt M\) near capacity.  In that
regime,
\(\Delta x=h(M_c-m_n)\delta_n^i\) is of order \(\rho\).  The question is
whether this cancellation survives the nonlinear map \(p\): if it does,
\(|\Delta p|\) should grow nearly proportionally to \(\rho\) while showing
little residual dependence on \(M\).  The first two conditional moments of
the same finite increment generate the drift and diffusion retained in the
Kramers--Moyal derivation \cite{BouDagherPerepelitsaZatorska2026}; measuring
\(|\Delta p|\) records its realised size in the probability space where
\(W_1\) is evaluated. For \(J\in\{J_{90},J_{90}^{+}\}\), we fit
$
J
\approx
C_J M^{\eta_M}\rho^{\eta_\rho}
\exp\!\left(\eta_B\mathbf 1_{\{B\}}\right),
$
where \(C_J\) is a scale constant, \(\eta_M\) and \(\eta_\rho\) are the
population and jump-stress exponents, and \(\exp(\eta_B)\) is the fitted
Branch~B-to-A multiplier.  The log--linear regressions use HC3 robust
uncertainty. For the primary unconditional statistic, Table~\ref{tab:supp-jump-regressions}
gives
\(\widehat\eta_\rho=0.992954\), with HC3 \(95\%\) confidence interval
\([0.984416,1.001493]\).  Thus doubling \(\rho\) multiplies the fitted
\(J_{90}\) by \(2^{0.992954}=1.990\), an approximately 99\% increase.  By
contrast, \(\widehat\eta_M=0.000604\), with interval
\([-0.003072,0.004280]\) and \(p=0.745\); doubling \(M\) changes the fitted
statistic by only \(2^{0.000604}=1.0004\), or 0.04\%.  This negligible
population effect is the intended consequence of the factor \(M^{-1/2}\) in
\(h\).  Finally, \(\exp(0.133054)=1.142\), so at fixed \(M\) and \(\rho\),
Branch~B has a 14.2\% larger fitted upper-tail jump than Branch~A.  These
relations are displayed in Figure~\ref{fig:jump-mechanism}(a). Removing the zeros gives the same leading picture.  The sensitivity fit has
\(\widehat\eta_\rho^{+}=0.994065\), with HC3 \(95\%\) confidence interval
\([0.987576,1.000554]\), so doubling \(\rho\) again nearly doubles the fitted
jump.  Its population exponent is
\(\widehat\eta_M^{+}=-0.004653\), with interval
\([-0.007420,-0.001887]\) and \(p=0.00119\): doubling \(M\) multiplies
\(J_{90}^{+}\) by \(0.9968\), a \(0.32\%\) reduction; although the confidence interval excludes zero,
the population effect is practically small. The Branch~B multiplier is
\(\exp(0.119307)=1.127\), corresponding to a 12.7\% increase
(Table~\ref{tab:supp-jump-regressions}).  Hence the treatment of zero updates
does not change the conclusion: \(\rho\) controls the realised
upper-tail jump almost one-for-one, Branch~B produces moderately larger
jumps, and the frozen scaling removes nearly all direct population dependence. This result identifies the scale of the finite shift that the PDE must
represent, but not the truncation error itself.  \(J_{90}\) measures the total
realised probability change, including the first- and second-order effects
retained by the drift--diffusion approximation.  The generator component
\(G_{\mathrm{nonlocal}}-G_{\mathrm{KM2}}\) in
Section~\ref{subsec:mechanism-generator} instead measures the omitted
third- and higher-order contribution for smooth observables.  The direct-jump
result therefore establishes that \(\rho\) sets the realised probability-space
shift; the generator audit determines whether approximating that shift to
second order is an important local error.

\FloatBarrier

\subsection{Dependence, jump size, and law error}
\label{subsec:mechanism-plane}

\begin{figure}[!htbp]
    \centering
    \IfFileExists{figures/supplement/figS13_law_associations.pdf}{%
        \includegraphics[
          width=\textwidth,
          height=0.72\textheight,
          keepaspectratio
        ]{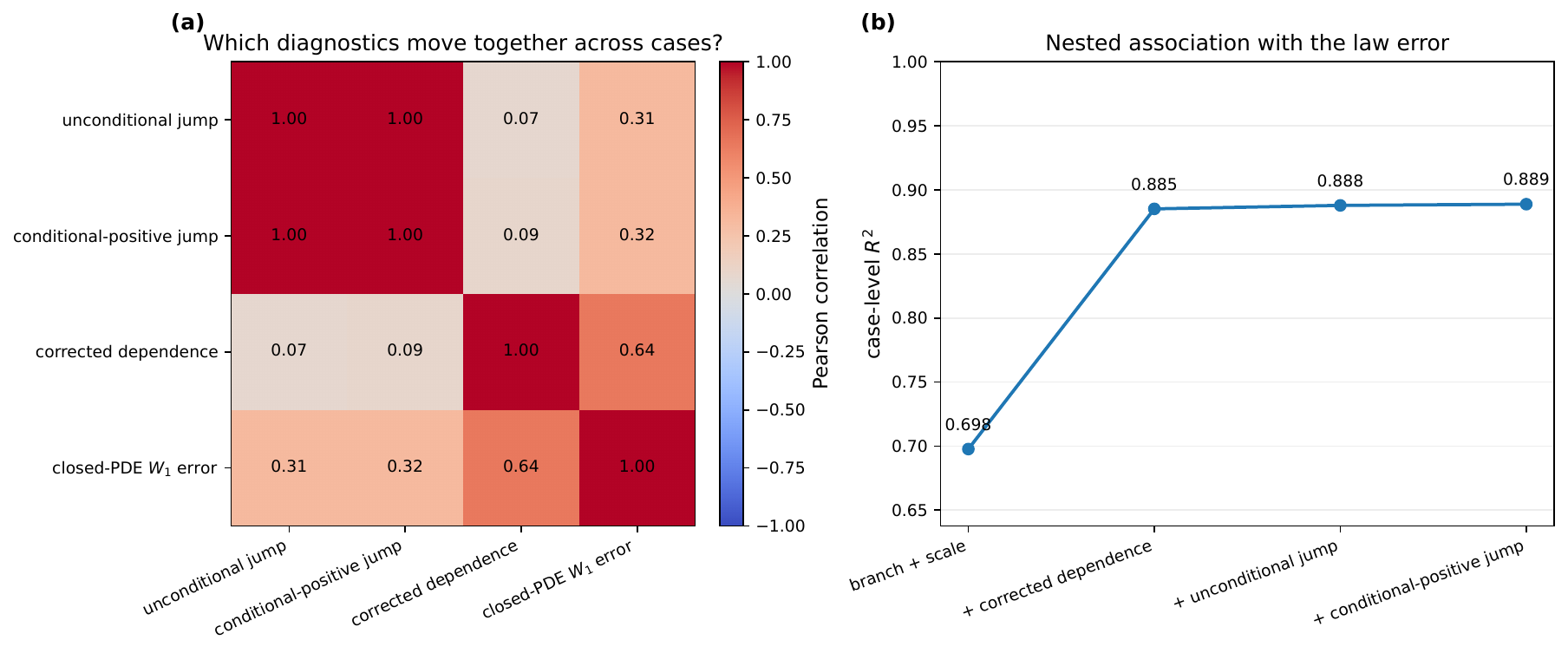}%
    }{\fbox{Run the Section 5 generator notebook.}}
    \caption{\textbf{(a)} Pearson correlations among unconditional jump size,
    conditional-positive jump size, corrected dependence, and the closed-PDE
    $W_1$ error. \textbf{(b)} Nested-model $R^2$. Adding corrected dependence
    to branch and scale variables produces the principal increase; adding a
    jump statistic produces only a small additional increase because $\rho$
    already records most of its variation.}
    \label{fig:supp-law-associations}
\end{figure}

Figure~\ref{fig:jump-mechanism}(b) plots the corrected dependence score
\(\chi_{\mathrm{ex}}^+\) against the unconditional jump statistic \(J_{90}\),
with colour recording \(D_{W_1,p}^{\mathrm{closed}}\).  The fitted scalings
organise the plane: because \(\chi_{\mathrm{ex}}^+\sim M^{-1}\), larger
populations tend to move cases left, whereas \(J_{90}\sim\rho\) moves
higher-stress cases upward. Across the \(104\) cases,
$
\operatorname{Corr}(\chi_{\mathrm{ex}}^+,J_{90})=0.0737
$ and 
$\operatorname{Corr}(\chi_{\mathrm{ex}}^+,J_{90}^{+})=0.0872.
$
These low correlations, Supplementary
Figure~\ref{fig:supp-law-associations}(a), show that the dependence and jump
diagnostics order the cases differently.  This is consistent with what they
measure: \(\chi_{\mathrm{ex}}^+\) probes finite-player dependence omitted by
the molecular-chaos closure, whereas \(J_{90}\) records the finite shift
approximated by the Kramers--Moyal expansion
\cite{BouDagherPerepelitsaZatorska2026}.  Their weak co-movement therefore
suggests distinct empirical signatures rather than duplicate measurements;
it does not establish independence or causal shares of the law error. Both diagnostics are nevertheless positively associated with the law error:
$
\operatorname{Corr}(\chi_{\mathrm{ex}}^+,D_{W_1,p}^{\mathrm{closed}})=0.6444,
$
$
\operatorname{Corr}(J_{90},D_{W_1,p}^{\mathrm{closed}})=0.3137,
$ and
$
\operatorname{Corr}(J_{90}^{+},D_{W_1,p}^{\mathrm{closed}})=0.3183.
$
Thus stronger corrected dependence and larger jumps both tend to accompany a
larger discrepancy, 
Supplementary Figure~\ref{fig:supp-law-associations}(a). To test what each diagnostic adds beyond the design variables, we fit
\begin{equation}
\begin{aligned}
D_{W_1,p}^{\mathrm{closed}}
={}&
\beta_0+\beta_M\log M+\beta_\rho\log\rho
+\beta_B\mathbf 1_{\{B\}}
\\
&+\beta_\chi\chi_{\mathrm{ex}}^+
+\beta_JJ_{90}+\varepsilon .
\end{aligned}
\label{eq:mechanism-law-error-model}
\end{equation}
with one observation per case and Branch~A as the reference.  Here
\(\beta_0\) is the intercept, \(\beta_M\) and \(\beta_\rho\) control for
population and stress, \(\beta_B\) is the Branch~B-to-A shift, and
\(\beta_\chi\) and \(\beta_J\) are the adjusted associations with corrected
dependence and jump size.  The residual \(\varepsilon\) is the unexplained
case variation. The design-only baseline
\((\log M,\log\rho,\mathbf 1_{\{B\}})\) has \(R^2=0.697708\).
Adding \(\chi_{\mathrm{ex}}^+\) raises \(R^2\) to \(0.885224\), an increase
of \(18.75\) percentage points; adding \(J_{90}\) raises it only to
\(0.887941\), a further \(0.27\) percentage points
(Supplementary Figure~\ref{fig:supp-law-associations}(b) and
Supplementary Table~\ref{tab:supp-law-error-diagnostics}).  Corrected dependence therefore
adds substantial case-to-case information beyond branch, \(M\), and
\(\rho\).  The small final increase does not make jumps dynamically
irrelevant: because \(J_{90}\) is nearly proportional to \(\rho\), it adds
little new case ordering once \(\log\rho\) is present.  The full coefficients
and HC3 intervals are reported in Supplementary
Table~\ref{tab:supp-law-error-diagnostics}. The branch term answers a different question.  At the same \(M\), \(\rho\),
\(\chi_{\mathrm{ex}}^+\), and \(J_{90}\), the fitted Branch~B law error exceeds
the Branch~A error by
\(\widehat\beta_B=0.004413\), with HC3 \(95\%\) confidence interval
\([0.003800,0.005027]\)
(Supplementary Table~\ref{tab:supp-law-error-diagnostics}).  Thus an otherwise
matched Branch~B case is predicted to have approximately \(0.0044\) more
absolute probability-space \(W_1\) error.  For scale, \(0.0044\) is about
\(26\%\) of the representative unadjusted Branch~A level near \(0.017\) in
Section~\ref{subsec:finite-time-law}.  This shows that the
remaining branch gap is substantial.  Corrected dependence and jump size
therefore do not exhaust why Branch~B is harder for the closed PDE to match.
The design cannot isolate one cause because changing branch simultaneously
changes the probability floor, derivatives and curvature of \(p\), visited
states, and pushforward geometry; doing so would require probability maps that
vary these features separately.

\begin{figure}[t]
    \centering
    \IfFileExists{figures/fig06_generator_hierarchy.pdf}{%
        \includegraphics[width=0.96\textwidth]
        {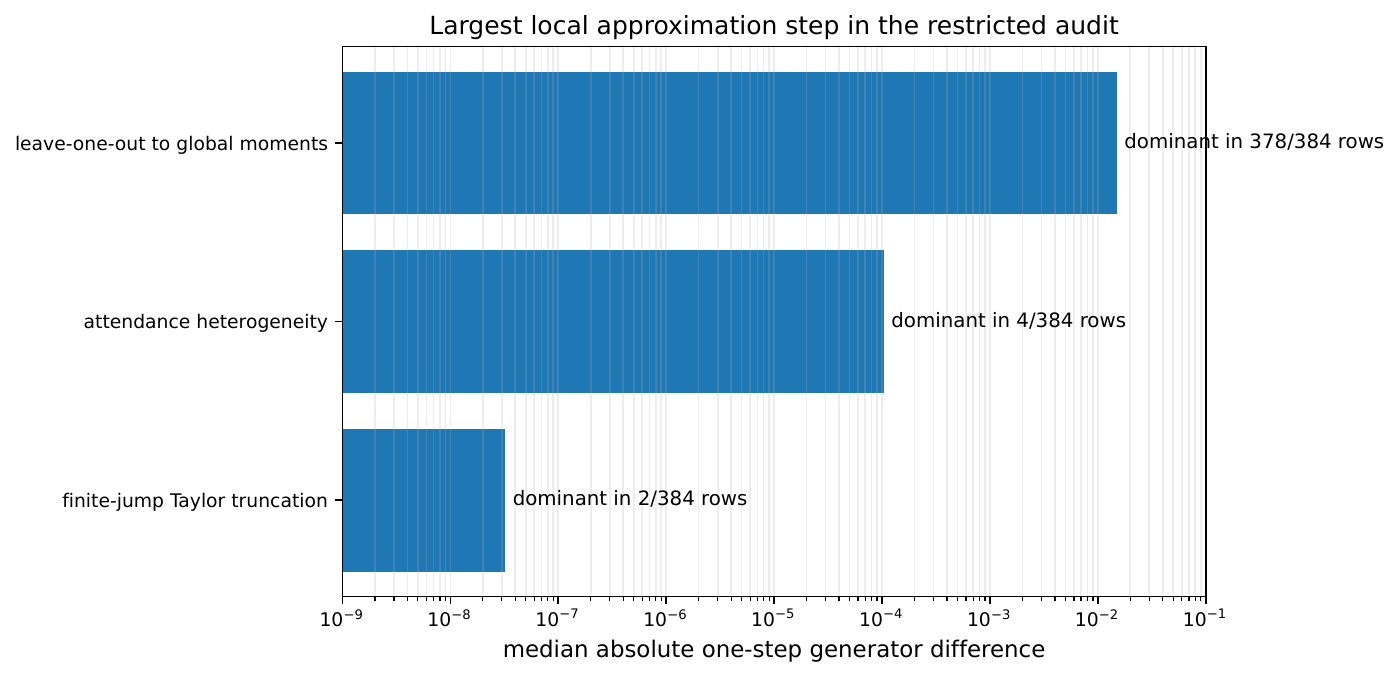}%
    }{%
        \fbox{\parbox[c][0.29\textheight][c]{0.90\textwidth}{\centering
        Run the Section 5 figure notebook to create\\
        \texttt{figures/fig06\_generator\_hierarchy.pdf}.}}
    }
    \caption{Exact local weak-generator hierarchy.  The audit contains
    \(384=16\times4\times6\) case--snapshot--observable rows from \(16\)
    selected cases, four snapshots, and six smooth observables across both
    branches and \(M\in\{30,100,300\}\).  Bars show the median absolute
    differences for Steps~1--3 of
    \eqref{eq:methods-generator-decomposition}; annotations give the number
    of rows in which each is largest.  The focal-to-global replacement
    \(G_{\mathrm{LOO}}-G_{\mathrm{nonlocal}}\) dominates \(378/384\) rows,
    compared with four for attendance heterogeneity and two for finite-jump
    truncation.  }
    \label{fig:generator-hierarchy}
\end{figure}
\FloatBarrier

\subsection{Exact one-step weak-generator audit}
\label{subsec:mechanism-generator}

The dependence score  \(\chi_{\mathrm{ex}}^+\)  and \(J_{90}\) identify two case-level signatures, but
neither measures the local error produced by its associated approximation.
The weak-generator audit supplies that missing comparison.  It freezes one
microscopic state and one smooth observable, then changes one ingredient of
the expected next-round evolution at a time.  Closure-related and
Kramers--Moyal effects are therefore compared before subsequent trajectory
dynamics mix them.  The operator hierarchy
\eqref{eq:methods-generator-hierarchy} and its exact decomposition
\eqref{eq:methods-generator-decomposition} are defined in
Section~\ref{subsec:mechanism-methods}; further construction details are
given in Supplementary Section~\ref{subsec:supp-weak-generator-methods}. At a stored state
\(\mathbf X_n=(X_n^1,\ldots,X_n^M)\), the conditional weak generator for
focal agent \(i\) and smooth test function \(\psi\) is
\begin{equation}
G\psi(\mathbf X_n,i)
=
\frac{1}{\tau}
\mathbb E\!\left[
\psi(X_{n+1}^i)-\psi(X_n^i)
\;\middle|\;
\mathbf X_n
\right],
\qquad
\overline G\psi(\mathbf X_n)
=
\frac{1}{M}\sum_{i=1}^M G\psi(\mathbf X_n,i).
\label{eq:mechanism-weak-generator}
\end{equation}
This is the expected one-round change of \(\psi\),
averaged uniformly over the focal agents.  Conditional on
\(\mathbf X_n\), only the next Bernoulli actions are random.  For 
agent \(i\), write
\begin{equation*}
K_{-i}
=
\sum_{j\ne i}\delta_n^j,
\qquad
\overline p_{-i}
=
\frac{1}{M-1}\sum_{j\ne i}p(X_n^j).
\end{equation*}
The exact law of \(K_{-i}\) is Poisson--binomial.  Dynamic programming
evaluates its complete probability mass function, after which
\eqref{eq:mechanism-weak-generator} is averaged over \(i\).  The primary
generator values therefore contain no Monte-Carlo sampling noise.

\paragraph{Step 1: attendance heterogeneity}
\label{par:mechanism-generator-step1}
\(G_{\mathrm{micro}}\) retains the unequal probabilities \(p(X_n^j)\) of
the other agents.  \(G_{\mathrm{LOO}}\) replaces them by
\(\operatorname{Binomial}(M-1,\overline p_{-i})\), which preserves their
mean attendance.  Hence \(G_{\mathrm{micro}}-G_{\mathrm{LOO}}\) measures
the effect of unequal attendance probabilities beyond their leave-one-out
mean.

\paragraph{Step 2: focal environment versus global mean field}
\label{par:mechanism-generator-step2}
The global mean at the frozen microscopic state is
\begin{equation}
\alpha_n^{\mathrm{micro}}
=
\frac{1}{M}\sum_{j=1}^M p(X_n^j).
\label{eq:mechanism-microscopic-alpha}
\end{equation}
\(G_{\mathrm{nonlocal}}\) replaces every focal-specific
\(\overline p_{-i}\) by \(\alpha_n^{\mathrm{micro}}\), while retaining the
complete finite increment \(\psi(x+\Delta x)-\psi(x)\).  Consequently,
\(G_{\mathrm{LOO}}-G_{\mathrm{nonlocal}}\) isolates the loss of focal
environmental information before Taylor expansion.  This is the
finite-player analogue of replacing conditional multi-particle information
by the one-particle mean under molecular-chaos closure
\cite{BouDagherPerepelitsaZatorska2026}.  

\paragraph{Step 3: exact finite shift versus second order}
\label{par:mechanism-generator-step3}
Using the same global moments and attendance model, \(G_{\mathrm{KM2}}\)
replaces
$
\psi(x+\Delta x)-\psi(x)
\quad\longrightarrow\quad
\psi'(x)\Delta x+\frac12\psi''(x)(\Delta x)^2.
$
Therefore \(G_{\mathrm{nonlocal}}-G_{\mathrm{KM2}}\) directly measures the
omitted third- and higher-order contribution for the selected state and
observable \cite{BouDagherPerepelitsaZatorska2026}.  This is the local
truncation error that the total jump-size statistic \(J_{90}\) in
Section~\ref{subsec:mechanism-jumps} cannot determine.

\paragraph{Step 4: coded PDE weak form}
\label{par:mechanism-generator-step4}
\(G_{\mathrm{PDE}}\) evaluates the same second-order expression as
\(G_{\mathrm{KM2}}\) in the coded PDE weak form.  Their difference is an
implementation check, not another modelling approximation.

\begin{figure}[!htbp]
    \centering
    \IfFileExists{figures/supplement/figS15_generator_mc_validation.pdf}{%
        \includegraphics[
          width=\textwidth,
          height=0.72\textheight,
          keepaspectratio
        ]{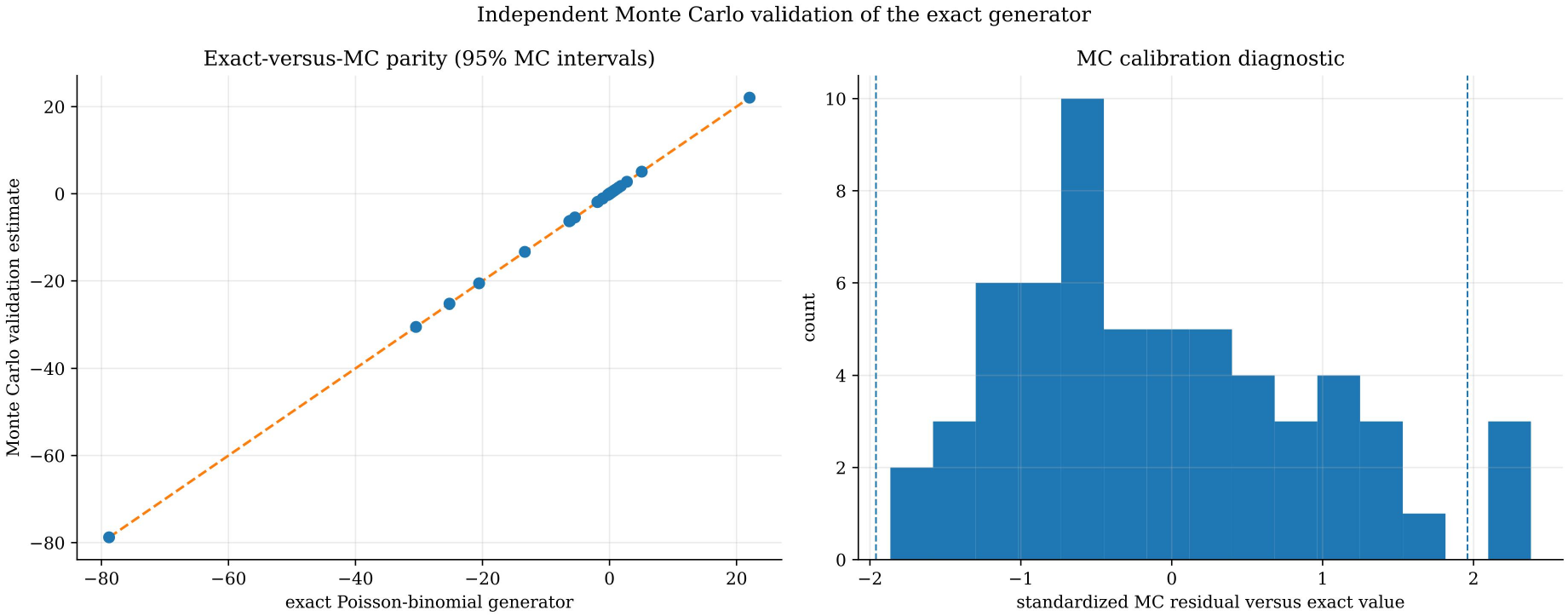}%
    }{\fbox{Run the Section 5 generator notebook.}}
    \caption{Independent validation of the exact microscopic generator.
    \textbf{(a)} Exact Poisson--binomial values against Monte Carlo estimates
    from $10^5$--$10^6$ one-step simulations; the diagonal is perfect
    agreement and the intervals are Monte Carlo uncertainty.
    \textbf{(b)} Distribution of the standardised differences
    $Z_{\mathrm{MC}}$; the dotted lines mark $\pm2$. The largest absolute
    value is approximately $2.38$ over $64$ checks, which is compatible with
    ordinary simulation variability.}
    \label{fig:supp-generator-MC}
\end{figure}

These are the adjacent terms in
\eqref{eq:methods-generator-decomposition}.  Every pair uses the same
state, observable, and uniform focal-agent average, so only the declared
ingredient changes.  The signed terms telescope exactly, but they are local
one-step differences, not additive or causal shares of
\(D_{W_1,p}^{\mathrm{closed}}\). The restricted audit contains \(16\) selected cases spanning both branches
and \(M\in\{30,100,300\}\).  Four snapshots and six smooth observables per
case give \(16\times4\times6=384\) case--snapshot--observable rows
(Figure~\ref{fig:generator-hierarchy} and Supplementary
Table~\ref{tab:supp-generator-audit}).  The observables include localised
bump functions, which detect regional mass movement that aggregate moments
can miss.  For each row, the dominant modelling component is the largest
absolute value among Steps~1--3; Step~4 is excluded because it is a code
check. Within this audit, the hierarchy is clear.  The focal-to-global replacement
\(G_{\mathrm{LOO}}-G_{\mathrm{nonlocal}}\) (Step~2) is dominant in
\(378/384=98.44\%\) of the rows, compared with \(4/384=1.04\%\) for
attendance heterogeneity (Step~1) and \(2/384=0.52\%\) for finite-jump
truncation (Step~3).  Across the 60 observable-by-observable grouped summaries derived from these
\(384\) generator rows, the corresponding median absolute generator
differences are \(1.494\times10^{-2}\),
\(1.039\times10^{-4}\), and \(3.209\times10^{-8}\)
(Figure~\ref{fig:generator-hierarchy} and Supplementary
Table~\ref{tab:supp-generator-audit}). The principal local change therefore occurs when the focal environment is
replaced by one global mean.  Because Step~2 preserves the global value
\(\alpha_n^{\mathrm{micro}}\) but removes which agent experiences which
leave-one-out environment, it can retain the population-wide restoring
signal while altering how updates are distributed across agents.  This
makes the aggregate--law split intuitive: agreement of the
scalar observables \(\alpha\) and \(\beta\) can coexist with a nonzero
whole-law \(W_1\) discrepancy, as recorded in
\eqref{eq:finite-time-observable-hierarchy}.  The generator result is a
local mechanism consistent with that pattern. By contrast, Step~3 is extremely small for the selected states, smooth
observables, and populations \(M\leq300\).  This is positive evidence that
the second-order Kramers--Moyal replacement is locally accurate in the
audited regime, without extrapolating the ordering to larger populations or
other observables.  Nor does it require \(J_{90}\) to be small:
\(J_{90}\) measures the complete realised shift, whereas Step~3 measures
only the remainder after its first- and second-order contributions have
been retained. The exact \(G_{\mathrm{micro}}\) calculation was independently checked on
\(64\) rows using \(10^5\)--\(10^6\) simulated next rounds.  With
$
Z_{\mathrm{MC}}
=
\frac{\widehat G_{\mathrm{MC}}-G_{\mathrm{exact}}}
{\operatorname{SE}(\widehat G_{\mathrm{MC}})},
$
the largest observed \(\lvert Z_{\mathrm{MC}}\rvert\) was approximately
\(2.38\), consistent with ordinary simulation variability
(Supplementary Figure~\ref{fig:supp-generator-MC} and
Table~\ref{tab:supp-generator-audit}).  Because the exact and Monte-Carlo
calculations estimate the same conditional expectation by different algorithms, this is an
independent validation of the exact generator computation. Taken together, the local audit identifies a clear hierarchy over the
selected states, observables, and populations \(M\leq300\). Replacing the
focal leave-one-out environment by one global mean produces the largest
tested local change, whereas replacing the exact finite shift by its
second-order Kramers--Moyal expansion is much smaller.

\makeatletter
\providecommand{\SectionSixSupplement}{%
  \@ifundefined{r@sec:supp-capacity-bridge}%
  {the Section~6 supplementary material}%
  {Supplementary Section~\ref{sec:supp-capacity-bridge}}%
}
\providecommand{\SectionSixSuppFigure}[2]{%
  \@ifundefined{r@#1}%
  {#2 in the Section~6 supplementary material}%
  {Supplementary Figure~\ref{#1}}%
}
\providecommand{\SectionSixSuppTable}[2]{%
  \@ifundefined{r@#1}%
  {#2 in the Section~6 supplementary material}%
  {Supplementary Table~\ref{#1}}%
}
\makeatother

\section{Return to capacity from off-capacity initial states}
\label{sec:return-to-capacity}
\label{sec:attraction}
\label{sec:capacity-bridge}

Sections~\ref{sec:finite-time-validity} and~\ref{sec:mechanism} begin from
initial laws whose population-average entry probability is calibrated to the
capacity target.  They therefore test \emph{preservation} and particle--PDE
agreement near capacity, not recovery from an incorrect aggregate state.
Here we ask: if the population initially enters too
often or too rarely, do the microscopic and PDE dynamics move its average
entry probability back towards capacity? With \(\alpha(\theta)\) defined in \eqref{eq:aggregate-observables} and \(\kappa(M)\) in \eqref{eq:kappa-definition}, we use the
signed capacity error
\begin{equation}
    a(\theta)=\kappa(M)-\alpha(\theta).
    \label{eq:section6-capacity-error}
\end{equation}
Thus \(a<0\) denotes over-entry, \(a>0\) under-entry, and \(a=0\) the
symmetric capacity target.  Aggregate learning in
\cite{BouDagherPerepelitsaZatorska2026} concerns approach to the finite-game
equilibrium interval \(\mathcal I_M\) in \eqref{eq:nash-interval}.  Our
numerical diagnostic measures displacement from the particular point
\(\kappa(M)\in\mathcal I_M\), consistently with the calibration in
\eqref{eq:initial-moment-match} and the capacity-matched set
\eqref{eq:methods-capacity-matched-set}.  Hence \(|a(\theta)|\) measures the
distance from the chosen target, while its sign records the direction of the
imbalance. This section examines the faster aggregate stage over the pre-specified
intermediate horizon \(\theta_{\max}=20\).  The horizon tests recovery from a
finite displacement rather than the limit \(\theta\to\infty\).  The slower
sorting problem is treated separately in Section~\ref{sec:long-time}, using a
broad screen at \(\theta=200\) and targeted trajectories on the
\(O(10^5)\)--\(O(10^6)\) scales required to resolve direct bounded-window
sorting.  This separation reflects the analytical prediction that aggregate
learning precedes the slower redistribution of the full propensity density
\cite{BouDagherPerepelitsaZatorska2026}.

\subsection{A controlled deterministic return-to-capacity test}
\label{subsec:return-definition}
\label{subsec:return-deterministic}

\begin{figure}[t]
    \centering
    \IfFileExists{figures/fig06_deterministic_return.pdf}{%
        \includegraphics[width=\textwidth]
        {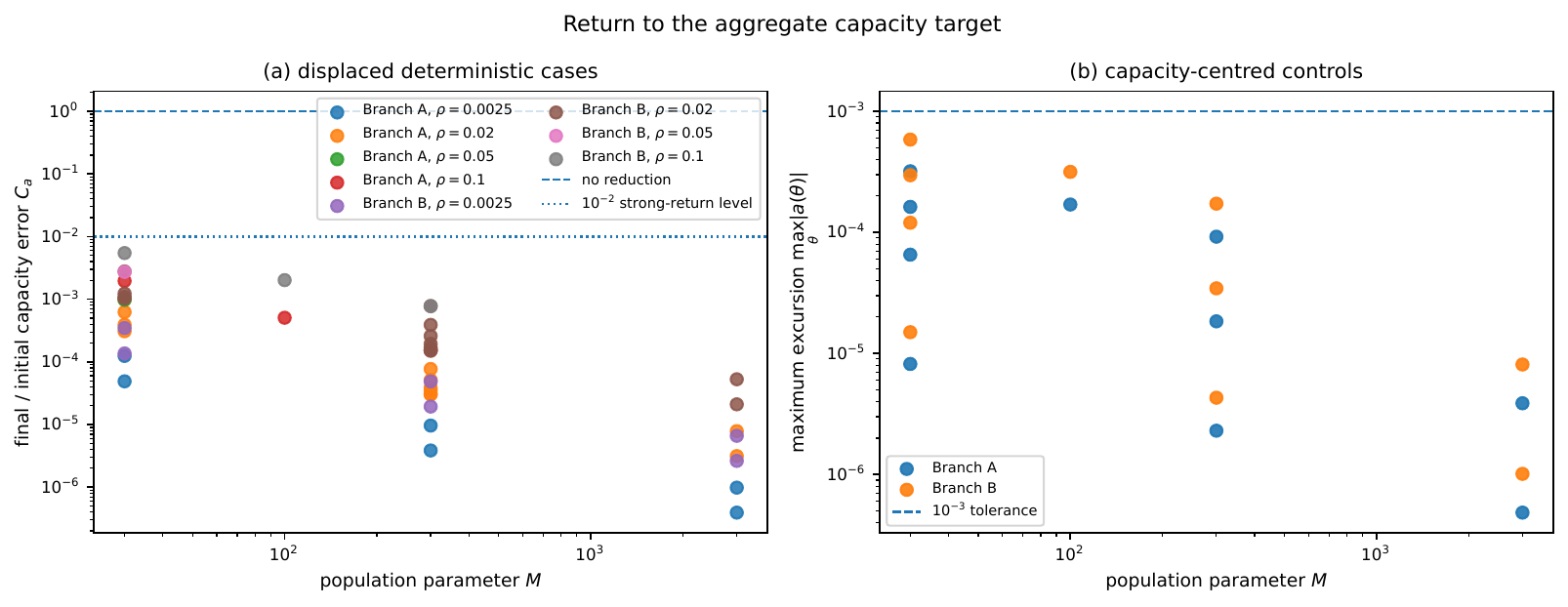}%
    }{%
        \fbox{\parbox[c][0.34\textheight][c]{0.94\textwidth}{\centering
        Place \texttt{fig06\_deterministic\_return.pdf} in
        \texttt{figures/}.}}%
    }
    \caption{  \textbf{(a)} Final-to-initial capacity-error ratio
    \(C_a\) for all \(46\) displaced PDE cases.  The lines at \(1\) and
    \(10^{-2}\) mark no contraction and the strong-return benchmark,
    respectively.  \textbf{(b)} Maximum excursion \(E_{\max}\) for the
    \(20\) capacity-matched controls.  The dashed line is the fixed
    \(10^{-3}\) preservation tolerance.}
    \label{fig:deterministic-return}
\end{figure}
\FloatBarrier

The capacity-matched three-bump law defined in
\eqref{eq:methods-three-bump} and calibrated by
\eqref{eq:methods-moment-calibration} has \(a(0)\simeq0\).  We use it to
test two complementary properties of the deterministic PDE: whether an
initially displaced aggregate mean returns towards capacity, and whether an
already matched mean remains there.  For a displaced case, \(a(0)\neq0\),
the remaining fraction of the initial capacity error is
\begin{equation}
C_a
=
\frac{\lvert a(\theta_{\max})\rvert}{\lvert a(0)\rvert}.
\label{eq:return-contraction-ratio}
\end{equation}
Thus \(C_a=1\) means no net contraction, whereas \(C_a=10^{-2}\) means
that only \(1\%\) of the initial error remains.  We use \(10^{-2}\) as the
strong-return benchmark.  When \(a(0)\simeq0\), this ratio is uninformative,
so preservation is measured instead by the maximum excursion
\begin{equation}
E_{\max}
=
\max_{0\leq\theta\leq\theta_{\max}}\lvert a(\theta)\rvert.
\label{eq:return-maximum-excursion}
\end{equation}

\begin{figure}[!htbp]
    \centering
    \IfFileExists{figures/supplement/figS16_deterministic_paths.pdf}{%
        \includegraphics[
          width=\textwidth,
          height=0.72\textheight,
          keepaspectratio
        ]{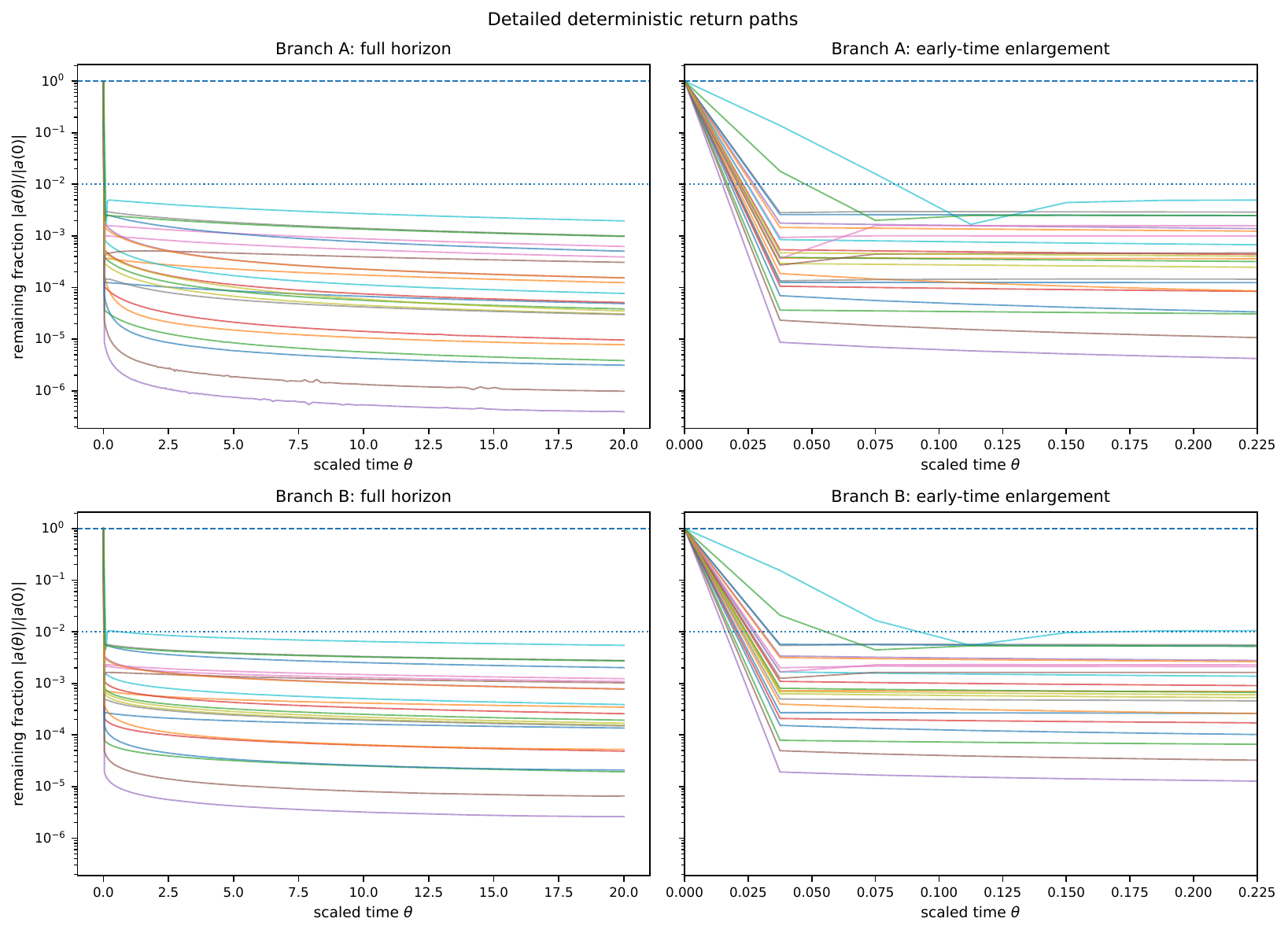}%
    }{%
        \fbox{\parbox[c][0.58\textheight][c]{0.94\textwidth}{\centering
        Run the Section 6 generation notebook and copy
        \texttt{figS16\_deterministic\_paths.pdf} into
        \texttt{figures/supplement/}.}}%
    }
    \caption{The left panels show the complete horizon and the right panels
    enlarge the initial transient. The vertical axis is the remaining
    fraction $|a(\theta)|/|a(0)|$ of the initial aggregate capacity error.
    The line at one marks the starting error and the line at $10^{-2}$ marks
    the strong-return level used in the endpoint screen. The near-vertical
    appearance on the full horizon reflects rapid adjustment relative to the
    plotting window, not an instantaneous jump.}
    \label{fig:supp-return-paths}
\end{figure}

The imposed displacement is
$
\delta_\alpha
=
\alpha(0)-\kappa(M)
=
-a(0).
$
Positive and negative values represent initial over-entry and under-entry,
respectively.  The pre-specified deterministic family contains both signs
and several magnitudes, with principal nonzero magnitudes
\(\lvert\delta_\alpha\rvert\in\{0.02,0.05\}\).  Because \(C_a\) uses
absolute values, Figure~\ref{fig:deterministic-return}(a) compares the amount
of contraction without encoding the initial sign. To impose a prescribed \(\delta_\alpha\) without changing the probability
map, we exponentially reweight a chosen base density \(b\):
\begin{equation}
f_\eta(x)
=
\frac{b(x)e^{\eta p(x)}}{Z(\eta)},
\qquad
Z(\eta)
=
\int_{\mathbb R}b(y)e^{\eta p(y)}\,{\rm d}y,
\qquad
\int_{\mathbb R}p(x)f_\eta(x)\,{\rm d}x
=
\kappa(M)+\delta_\alpha.
\label{eq:return-exponential-tilt}
\end{equation}
A one-dimensional root solve selects \(\eta\).  The construction preserves
positivity and unit mass, and the target moment is monotone because
\(
\frac{{\rm d}}{{\rm d}\eta}\int p(x)f_\eta(x)\,{\rm d}x
=\operatorname{Var}_{f_\eta}(p(X))\geq0
\). Moment calibration fixes the initial aggregate displacement but not the
arrangement of mass in propensity space.  We therefore apply
\eqref{eq:return-exponential-tilt} to three base shapes.  With
\(\mathcal T_s f(x)=f(x-s)\),
\begin{align}
b_{\rm tilt}(x)
&=
f_0^{\rm match}(x),
\nonumber\\
b_{\rm trans}(x)
&=
\mathcal T_{4}f_0^{\rm match}(x),
\nonumber\\
b_{\rm bi}(x)
&=
\tfrac12\mathcal T_{-7}f_0^{\rm match}(x)
+
\tfrac12\mathcal T_{+7}f_0^{\rm match}(x).
\label{eq:section6-shape-bases}
\end{align}
These are the baseline law, a translated copy, and a separated two-component
mixture.  Within each comparison, all three are reweighted to the same
chosen value \(\alpha(0)=\kappa(M)+\delta_\alpha\).  The shape therefore
changes while the magnitude and direction of the aggregate displacement are
held fixed. Figure~\ref{fig:deterministic-return} reports the complete deterministic
screen.  Panel~(a) contains all \(46\) displaced PDE cases, spanning both
probability maps, both displacement signs, the tested magnitudes, \(M\) and
\(\rho\) values, and the three initial-law shapes.  Every case satisfies
\(C_a<10^{-2}\), so more than \(99\%\) of the initial capacity error is
removed by the endpoint.  Panel~(b) contains the \(20\) zero-offset controls.
All satisfy \(E_{\max}<10^{-3}\), and the largest observed excursion is
\(5.84\times10^{-4}\).  The PDE therefore both restores a displaced
aggregate mean and preserves one that is already capacity matched. Across both
branches, \(\rho=0.02\), \(M\in\{30,300\}\), and all three shapes, the
twelve deterministic shape cases satisfy
$
C_a\leq1.233\times10^{-3}<10^{-2}.
$
Exact values are given in
\SectionSixSuppTable{tab:supp-return-shapes}{the initial-shape sensitivity
table}.  Because \(C_a\) is only an endpoint statistic,
\SectionSixSuppFigure{fig:supp-return-paths}{the detailed deterministic
return paths} shows the normalized trajectories over the full horizon and an
enlarged early-time interval.  Their curvature and return speed vary, so the
evidence supports robust endpoint contraction across the tested shapes, not
a universal shape-independent decay law. This finite-horizon result should be distinguished from the sufficient
asymptotic statement in Theorem~5.1(ii) of
\cite{BouDagherPerepelitsaZatorska2026}.  At the probability-map level,
Branch~A satisfies the regularity and positive-floor requirements, although
application of the theorem also requires the transport-dominance condition
\eqref{eq:transport-dominance}.  Branch~B has
\(\inf_{x\in\mathbb R}p_B(x)=0\) and therefore lies outside the theorem's
positive-floor assumption.  Strong return in both branches is thus direct
numerical evidence for the specified family, not a proof of global
attraction for arbitrary initial laws.

\begin{figure}[t]
    \centering
    \IfFileExists{figures/fig06_finiteM_resolution.pdf}{%
        \includegraphics[width=\textwidth]
        {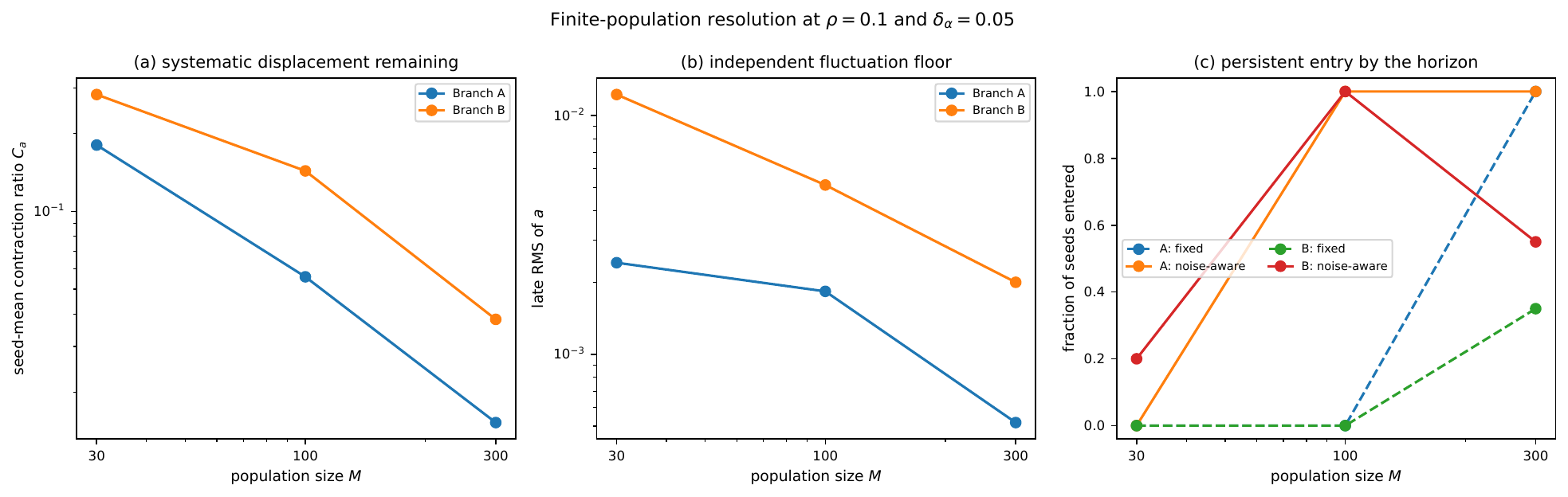}%
    }{%
        \fbox{\parbox[c][0.38\textheight][c]{0.94\textwidth}{\centering
        Place \texttt{fig06\_finiteM\_resolution.pdf} in
        \texttt{figures/}.}}%
    }
    \caption{
    \textbf{(a)} Final-to-initial capacity-error ratio \(C_a\) of the
    microscopic seed-mean path.  \textbf{(b)} Late RMS capacity error in
    independent zero-offset controls.  \textbf{(c)} Fraction of displaced
    realisations that persistently enter the fixed \(10^{-3}\) tube (dashed)
    or the case-specific noise-aware tube (solid) by the case horizon.  Exact
    values are reported in
    \SectionSixSuppTable{tab:supp-return-finiteM-summary}{the finite-population
    bridge summary} and
    \SectionSixSuppTable{tab:supp-return-noise-entry}{the fluctuation and
    persistent-entry table}.}
    \label{fig:finiteM-resolution}
\end{figure}
\FloatBarrier

\subsection{Finite-player return under stochastic resolution}
\label{subsec:return-finiteM}
\label{subsec:return-entry}

\begin{figure}[!htbp]
    \centering
    \IfFileExists{figures/supplement/figS17_finiteM_trajectories.pdf}{%
        \includegraphics[
          width=\textwidth,
          height=0.72\textheight,
          keepaspectratio
        ]{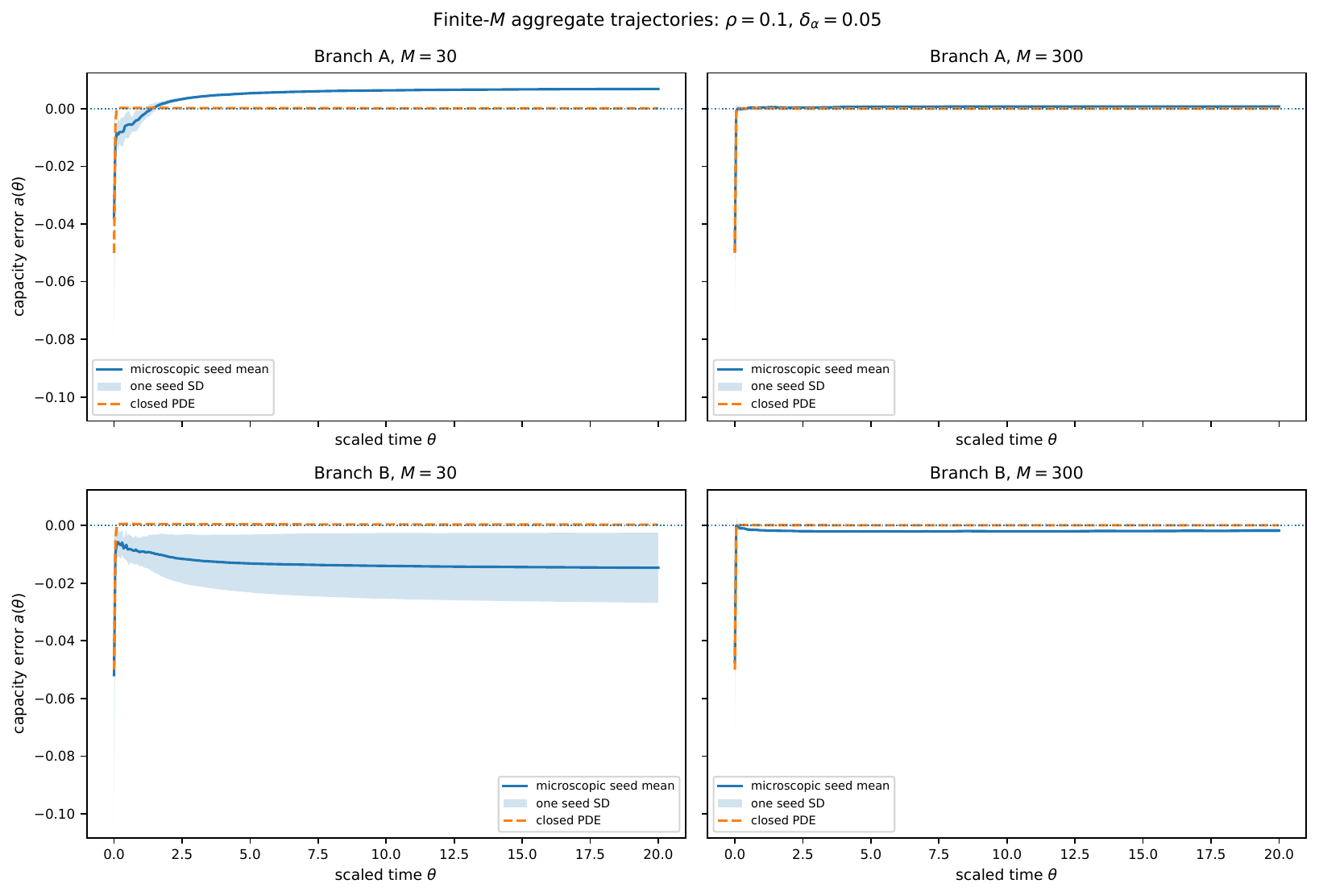}%
    }{%
        \fbox{\parbox[c][0.58\textheight][c]{0.94\textwidth}{\centering
        Run the Section 6 generation notebook and copy
        \texttt{figS17\_finiteM\_trajectories.pdf} into
        \texttt{figures/supplement/}.}}%
    }
    \caption{Representative finite-population aggregate trajectories for the
    principal displaced cases. Solid curves are microscopic seed means,
    shaded bands are one seed standard deviation, and dashed curves are the
    case-matched closed PDE. Increasing $M$ reduces the aggregate path error
    and stochastic spread, although Branch~B retains a larger late
    fluctuation level.}
    \label{fig:supp-return-micro-trajectories}
\end{figure}

\begin{figure}[!htbp]
    \centering
    \IfFileExists{figures/supplement/figS18_entry_survival.pdf}{%
        \includegraphics[
          width=\textwidth,
          height=0.72\textheight,
          keepaspectratio
        ]{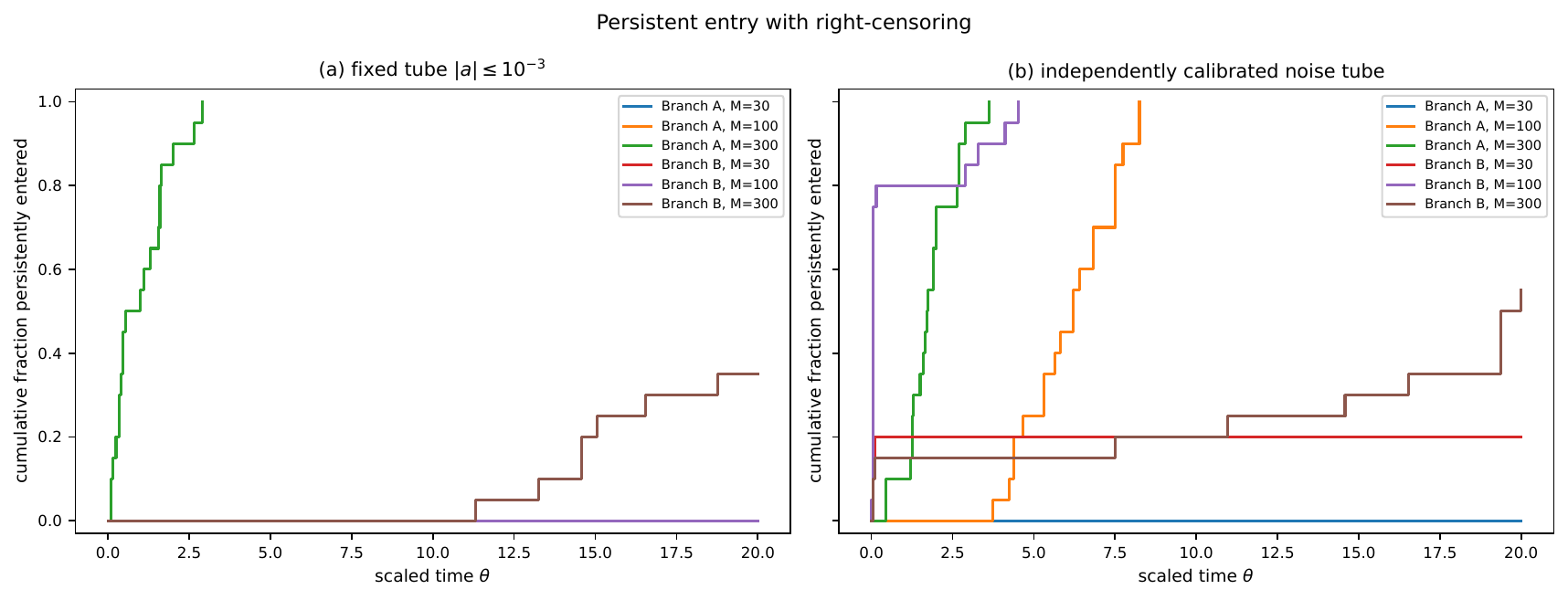}%
    }{%
        \fbox{\parbox[c][0.43\textheight][c]{0.94\textwidth}{\centering
        Run the Section 6 generation notebook and copy
        \texttt{figS18\_entry\_survival.pdf} into
        \texttt{figures/supplement/}.}}%
    }
    \caption{Censoring-aware persistent entry of displaced microscopic paths.
    \textbf{(a)} Entry into the fixed deterministic tube
    $|a|\leq10^{-3}$. \textbf{(b)} Entry into the independently calibrated
    finite-$M$ noise tube. Curves show the cumulative fraction of seeds that
    have entered and remained inside the relevant tube. Curves ending below
    one indicate right-censoring, not events assigned at the final horizon.}
    \label{fig:supp-return-entry-survival}
\end{figure}

The preceding deterministic test showed strong return towards capacity.  We
now ask whether the stochastic finite-player game has the same restoring
tendency and, because individual populations continue to fluctuate, when a
finite population can reasonably be said to have returned.  We use
\[
\rho=0.1,
\qquad
M\in\{30,100,300\},
\qquad
\delta_\alpha=0.05,
\]
with \(20\) independent realisations for each branch and population size.
For each realisation we track the empirical mean entry probability defined in
\eqref{eq:empirical-alpha}; averaging the \(20\) paths gives the
\emph{seed-mean path}.  Each ensemble is compared with its case-matched PDE
as specified in Section~\ref{subsec:off-capacity-methods}.  The design and
law-level comparisons are summarized in Figure~\ref{fig:finiteM-resolution}
and
\SectionSixSuppTable{tab:supp-return-finiteM-summary}{the finite-population
bridge summary}.  Additional initial-shape checks and representative
aggregate trajectories are given in
\SectionSixSuppTable{tab:supp-return-shapes}{the initial-shape sensitivity
table} and
\SectionSixSuppFigure{fig:supp-return-micro-trajectories}{the representative
finite-population trajectories}, respectively. Figure~\ref{fig:finiteM-resolution} separates three questions.  Panel~(a)
applies the contraction ratio \(C_a\) from
\eqref{eq:return-contraction-ratio} to the seed-mean path and therefore
measures the systematic displacement remaining on average.  Panel~(b)
measures the fluctuation present even without an imposed displacement.  For
an independent zero-offset control, let \({\cal W}_{\rm late}\) be the stored
times in the final half of the trajectory and define
\begin{equation}
{\rm RMS}_{\rm late}(a)
=
\left[
  \frac{1}{|{\cal W}_{\rm late}|}
  \sum_{\theta\in{\cal W}_{\rm late}}a(\theta)^2
\right]^{1/2}.
\label{eq:return-late-rms}
\end{equation}
This is the ordinary late fluctuation scale of a population that began at
capacity. Panel~(c) uses the persistent-entry rule in
\eqref{eq:methods-persistent-entry}: a trajectory must enter a tube around
\(a=0\) and remain there at every later stored time.  The fixed tube
\(\lvert a\rvert\leq10^{-3}\) asks whether every case reaches the same strict
absolute accuracy.  The noise-aware tube instead uses
\begin{equation}
\varepsilon_{\rm noise}
=
Q_{0.95}
\left(
  |a(\theta)|:
  \theta\in{\cal W}_{\rm late}
  \text{ of the matched zero-offset control}
\right),
\label{eq:return-noise-threshold}
\end{equation}
calibrated separately for each branch, \(M\), and \(\rho\).  It asks whether
the residual displacement is no larger than the fluctuations ordinarily
observed in an otherwise identical population that started at capacity. The seed mean returns towards capacity in both branches, with less systematic
error remaining as \(M\) increases.  From \(M=30\) to \(M=300\), \(C_a\)
falls from \(0.1806\) to \(0.0152\) in Branch~A and from \(0.2832\) to
\(0.0382\) in Branch~B
(Figure~\ref{fig:finiteM-resolution}(a) and
\SectionSixSuppTable{tab:supp-return-finiteM-summary}{the finite-population
bridge summary}).  Thus only about \(1.5\%\) and \(3.8\%\), respectively, of
the imposed seed-mean displacement remains at \(M=300\).  Branch~B retains
the larger aggregate residual, but both branches show the same strengthening
of return over the tested population ladder.  The same supplementary table
also shows that aggregate return does not imply complete law-level agreement:
bounded-window and probability-space discrepancies remain visible after the
mean has moved close to capacity. The background fluctuation floor narrows with population size but is larger
for Branch~B.  Between \(M=30\) and \(M=300\), the late RMS decreases from
\(2.419\times10^{-3}\) to \(5.17\times10^{-4}\) in Branch~A and from
\(1.2256\times10^{-2}\) to \(2.002\times10^{-3}\) in Branch~B
(Figure~\ref{fig:finiteM-resolution}(b) and
\SectionSixSuppTable{tab:supp-return-noise-entry}{the fluctuation and
persistent-entry table}).  This explains why a strict absolute tube and a
noise-aware tube can give different answers.  At \(M=100\), neither branch
enters the fixed \(10^{-3}\) tube persistently, whereas all \(20\)
realisations in each branch enter their noise-aware tubes.  The imposed
displacement has therefore fallen to the scale of ordinary finite-population
noise, even though that noise is still wider than \(10^{-3}\)
(Figure~\ref{fig:finiteM-resolution}(c) and the same supplementary table). Noise-aware entry need not vary monotonically with \(M\), because its tube
tightens as the control fluctuations decrease.  For Branch~B, for example,
the threshold narrows from \(0.006316\) at \(M=100\) to \(0.002270\) at
\(M=300\); the corresponding entry fraction changes from \(100\%\) to
\(55\%\), while the fixed-tube fraction at \(M=300\) is \(35\%\).  Branch~A
at \(M=300\) reaches \(100\%\) under both criteria
(Figure~\ref{fig:finiteM-resolution}(c) and
\SectionSixSuppTable{tab:supp-return-noise-entry}{the fluctuation and
persistent-entry table}).  The reported case horizons are not all identical:
most equal \(20\), whereas the Branch~A, \(M=300\) case has horizon \(2.9\).
The entry fractions are therefore finite-horizon resolution diagnostics, not
a scaling law in \(M\) (same supplementary table). If persistent entry is not observed by a case's final stored time, the event
is right-censored: \(T_\varepsilon>\theta_{\max}\), rather than assigned to
the endpoint or treated as impossible.  The full entry-time curves are shown
in
\SectionSixSuppFigure{fig:supp-return-entry-survival}{the censoring-aware
persistent-entry curves}.  Overall, the finite-player game reproduces the
aggregate restoring direction of the PDE, while finite-\(M\) fluctuations
set the resolution at which return can be recognized for an individual
population.  Section~\ref{sec:long-time} turns to the slower distributional
question: after the aggregate mean is near capacity, does the propensity
density continue to reorganise towards sorting?

\makeatletter
\providecommand{\SectionSevenSupplement}{%
  \@ifundefined{r@sec:supp-longtime-sorting}%
  {the Section~7 supplementary material}%
  {Supplementary Section~\ref{sec:supp-longtime-sorting}}%
}
\makeatother

\section{Long-time dynamics: fast aggregate learning, slow sorting}
\label{sec:long-time}

Section~\ref{sec:return-to-capacity} established the fast aggregate stage:
over \(\theta\leq20\), all \(46\) displaced deterministic PDE cases ended
with \(C_a<10^{-2}\), leaving less than \(1\%\) of their initial capacity
error (Figure~\ref{fig:deterministic-return}).  In the notation of
\eqref{eq:aggregate-observables}, small \(\lvert a(\theta)\rvert\) therefore
means that the population-average entry probability is close to
\(\kappa(M)\). Sorting is stronger: as reviewed in
Section~\ref{subsec:analytical-targets}, \(S_R\) from
\eqref{eq:sorting-definition} is the mass remaining in a fixed propensity
window \([-R,R]\), and sorting requires
\begin{equation}
S_R(\theta)\longrightarrow0
\qquad
\text{as }\theta\to\infty
\quad
\text{for every fixed }R>0.
\label{eq:longtime-sorting}
\end{equation}
Aggregate learning concerns the mean entry rate, whereas decreasing
\(S_R\) records the slower outward redistribution of the full density towards
increasingly extreme propensities.  This is the one-particle sorting criterion
proved in Theorem~5.1(i) of
\cite{BouDagherPerepelitsaZatorska2026}. Section~5 of \cite{BouDagherPerepelitsaZatorska2026} explains the expected
separation of scales.  In the original parameters, the transport coefficient
\(h(M-1)/\tau\) governs aggregate adjustment; once \(a\) is small, the
remaining \(b\)-driven diffusion scales as \(h^2(M-1)/(2\tau)\) and is
associated with slower sorting.  The long-time computations test
whether this ordering is visible at finite \(M\) and finite time.  Because the
analytical problem is posed on \(\mathbb R\) whereas the solver uses a finite
domain, boundary interaction is monitored explicitly below.

\makeatletter
\providecommand{\SectionSevenSuppTable}[2]{%
  \@ifundefined{r@#1}%
  {#2 in the Section~7 supplementary material}%
  {Supplementary Table~\ref{#1}}%
}
\providecommand{\SectionSevenSuppFigure}[2]{%
  \@ifundefined{r@#1}%
  {#2 in the Section~7 supplementary material}%
  {Supplementary Figure~\ref{#1}}%
}
\makeatother

\subsection{Boundary-safe sorting after aggregate learning}
\label{subsec:longtime-separation}
\label{subsec:longtime-direct-sorting}

The long-time calculations start from the capacity-matched baseline laws
satisfying \eqref{eq:initial-moment-match}.  Unlike the displaced tests in
Section~\ref{sec:return-to-capacity}, they ask whether the propensity density
continues to reorganise after the aggregate entry probability has settled near
capacity.  For the bounded-window mass $S_R(\theta)$ defined in
\eqref{eq:sorting-definition}, we monitor $R\in\{10,50,100\}$.  Because these
intervals are nested,
$
S_{10}(\theta)\leq S_{50}(\theta)\leq S_{100}(\theta).
$ Reaching the same low threshold for a larger $R$ therefore requires density to
propagate farther from the centre.  In particular, $S_{10}\leq0.10$ means
that at least $90\%$ of the density lies outside $[-10,10]$, while
$S_{10}\leq0.05$ raises this fraction to at least $95\%$.  These are
finite-time milestones for the sorting condition
\eqref{eq:longtime-sorting}. The whole-line PDE is approximated by the finite-volume solver of
Section~\ref{subsec:independent-solvers} on
$
x\in[-L,L],
\,\,\,
L=2000,
$
with zero numerical flux at $x=\pm L$.  To identify central-window evacuation
before the artificial walls materially influence the solution, we monitor the
mass in the outer $10\%$ of the box,
\begin{equation}
B_L(\theta)
=
\int_{\{x:\,0.9L\leq |x|\leq L\}}
f(x,\theta)\,{\rm d}x,
\label{eq:longtime-boundary-mass}
\end{equation}
and retain a sorting event only while
\begin{equation}
B_L(\theta)<5\times10^{-3}.
\label{eq:longtime-boundary-criterion}
\end{equation}
Thus less than $0.5\%$ of the numerical density lies near the boundaries when
an event is recorded, so the observed loss of central mass precedes
appreciable interaction with the truncated domain. We count a threshold crossing only when it is sustained.  For a window $R$
and level $q$, $\Theta_{R,q}$ is the linearly interpolated first crossing for
which
\begin{equation}
S_R(\theta_j)\leq q
\quad\text{at every later stored time $\theta_j$ for which
\eqref{eq:longtime-boundary-criterion} holds.}
\label{eq:longtime-persistent-crossing}
\end{equation}

The $56$-case PDE screen already shows the separation.  With
$\alpha(\theta)$ and the capacity error $a(\theta)$ defined in
\eqref{eq:aggregate-observables}, at $\theta=200$ all $56$ values of
$\alpha(200)$ lie in the finite-game equilibrium interval $\mathcal I_M$ from
\eqref{eq:nash-interval}, and the median $|a(200)|$ is only
$5.628\times10^{-7}$.  The aggregate entry probability is therefore
effectively at capacity.  At the same time, $S_{100}(200)$ remains equal to
1 to stored numerical precision, far from the $0.10$ milestone: essentially
all of the density is still inside $[-100,100]$.  The complete values are
reported in the supplement. The direct boundary-safe test follows the eight Branch~A trajectories
\begin{equation}
\rho\in\{0.0025,0.02\},
\qquad
M\in\{30,300,3000,30000\}.
\label{eq:longtime-branchA-family}
\end{equation}
Whereas the aggregate moment is already settled by $\theta=200$, the first
direct sorting milestones occur only when the scaled time reaches the order of $10^5$--$10^6$.  Every trajectory reaches $S_{10}\leq0.10$ before the boundary
warning, and the six trajectories with $M\geq300$ reach
$S_{10}\leq0.05$:
\begin{align}
2.551\times10^5
&\leq \Theta_{10,0.10}\leq 2.704\times10^5,
\label{eq:longtime-S10-01}
\\
1.068\times10^6
&\leq \Theta_{10,0.05}\leq 1.079\times10^6.
\label{eq:longtime-S10-005}
\end{align}
Figure~\ref{fig:longtime-direct-sorting}(a) shows the evacuation of the
central window, while
\SectionSevenSuppTable{tab:supp-longtime-crossing-summary}{the boundary-safe
persistent-crossing summary} gives the case counts and ranges.  The first
range is the time required to place at least $90\%$ of the density outside
$[-10,10]$; the second is the later, stricter event at which this fraction
reaches at least $95\%$.  The quoted ranges are the baseline results.  Their
dependence on spatial resolution is examined separately in
Section~\ref{subsec:longtime-population-scaling} and
\SectionSevenSuppTable{tab:supp-longtime-spatial-summary}{the spatial-resolution
audit}. No boundary-safe $S_{50}\leq0.10$ or $S_{100}\leq0.10$ crossing is resolved
within the available domain and horizon.  This does not indicate an absence
of outward motion: it reflects the longer propagation required to evacuate
wider intervals and shows how slowly the later stages of sorting unfold.  The
nested-window trajectories in
\SectionSevenSuppFigure{fig:supp-longtime-observables}{the long-time observable
hierarchy} display this ordering without assigning post-warning crossing
times. The contrast with Section~\ref{sec:return-to-capacity} is therefore sharp.
The deterministic capacity error is strongly reduced by $\theta=20$
(Figure~\ref{fig:deterministic-return}), whereas the directly resolved
$S_{10}$ milestones occur only at scaled times of order $10^5$--$10^6$
(Figure~\ref{fig:longtime-direct-sorting} and
\SectionSevenSuppTable{tab:supp-longtime-crossing-summary}{the boundary-safe
persistent-crossing summary}).  Aggregate learning precedes bounded-window
sorting by several orders of magnitude; monitoring only the population mean
would hide most of the subsequent redistribution of individual propensities.

\makeatletter
\providecommand{\SectionSevenSuppTable}[2]{%
  \@ifundefined{r@#1}%
  {#2 in the Section~7 supplementary material}%
  {Supplementary Table~\ref{#1}}%
}
\makeatother

\subsection{A common late sorting scale across population sizes}
\label{subsec:longtime-population-scaling}

The computational clock is the scaled time
$\theta=(M-1)t$ defined in \eqref{eq:frozen-scaling}.  Let $t_{10,q}$ be the
physical time corresponding to the persistent $S_{10}=q$ crossing defined in
\eqref{eq:longtime-persistent-crossing}.  Its scaled crossing time is
\begin{equation}
\Theta_{10,q}
=
(M-1)t_{10,q}.
\label{eq:longtime-crossing-scale}
\end{equation}
If $\Theta_{10,q}$ is approximately independent of population size, then
\begin{equation}
t_{10,q}
=
\frac{\Theta_{10,q}}{M-1}
\propto
(M-1)^{-1},
\label{eq:longtime-physical-scaling}
\end{equation}
so a log--log regression of physical crossing time against $M-1$ should have
slope $-1$. Figure~\ref{fig:longtime-direct-sorting}(b) shows this scaled-time collapse.
At fixed $\rho$, the fitted physical-time slopes are
\begin{align}
\frac{{\rm d}\log t_{10,0.10}}
     {{\rm d}\log(M-1)}
&\simeq -0.9923,
\label{eq:longtime-slope-01}
\\
\frac{{\rm d}\log t_{10,0.05}}
     {{\rm d}\log(M-1)}
&\simeq -0.9977,
\label{eq:longtime-slope-005}
\end{align}
with $R^2\geq0.999996$.  The slopes change negligibly when $\rho$ increases
from $0.0025$ to $0.02$; the complete regressions are reported in
\SectionSevenSuppTable{tab:supp-longtime-clock}{the physical-time scaling
table}.  Thus the tested Branch~A sorting milestones occur at nearly common
values of the scaled time across $M$, and are also stable under the tested
eight-fold change in $\rho$. This statement concerns the late PDE clock, not an absence of population-size
effects.  Physical crossing times still decrease with $M$ according to
\eqref{eq:longtime-physical-scaling}, while the finite-population and closure
effects studied in Sections~\ref{sec:finite-time-validity}
and~\ref{sec:mechanism} remain $M$-dependent.  The analytical paper motivates
the characteristic scaling in its closing discussion of Section~5
\cite{BouDagherPerepelitsaZatorska2026}; the near-collapse of these finite
$S_{10}$ thresholds is an additional numerical result. The numerical value of the crossing time is more sensitive to spatial
resolution.  To measure this effect, the $\rho=0.0025$ cases with $M=3000$
and $M=30000$ were recomputed on the same domain with
$\Delta x\in\{4,2,1\}$.  Averaging the two population sizes, refinement from
$\Delta x=2$ to $\Delta x=1$ lowers the mean $S_{10}=0.10$ crossing time from
$2.6388\times10^5$ to $2.3221\times10^5$, and the mean $S_{10}=0.05$
crossing time from $1.0709\times10^6$ to $9.4199\times10^5$.  Relative to the
fine-grid values, these are shifts of $13.6\%$ and $13.7\%$, respectively
(Figure~\ref{fig:longtime-direct-sorting}(c) and
\SectionSevenSuppTable{tab:supp-longtime-spatial-summary}{the spatial-resolution
audit}). The population-size comparison is much more stable.  Holding $\Delta x$
fixed, the relative separation
$
\frac{
\left|\Theta_{10,q}^{(M=3000)}-\Theta_{10,q}^{(M=30000)}\right|
}{
\tfrac12\left(\Theta_{10,q}^{(M=3000)}+\Theta_{10,q}^{(M=30000)}\right)
}
$
lies between $0.0293\%$ and $0.0301\%$ across both thresholds and all three
grids
(\SectionSevenSuppTable{tab:supp-longtime-spatial-summary}{the spatial-resolution
audit}).  Refining the grid therefore moves the two crossing times together:
it changes the absolute clock appreciably, but leaves their near-collapse
across population sizes essentially unchanged.

\makeatletter
\providecommand{\SectionSevenSuppFigure}[2]{%
  \@ifundefined{r@#1}%
  {#2 in the Section~7 supplementary material}%
  {Supplementary Figure~\ref{#1}}%
}
\providecommand{\SectionSevenSuppSection}[2]{%
  \@ifundefined{r@#1}%
  {#2 in the Section~7 supplementary material}%
  {Supplementary Section~\ref{#1}}%
}
\makeatother

\subsection{Late sorting is fluctuation driven}
\label{subsec:longtime-sorting-mechanism}
\begin{figure}[!htbp]
\centering
\IfFileExists{figures/fig07_longtime_direct_sorting.pdf}{%
  \includegraphics[width=\textwidth]
  {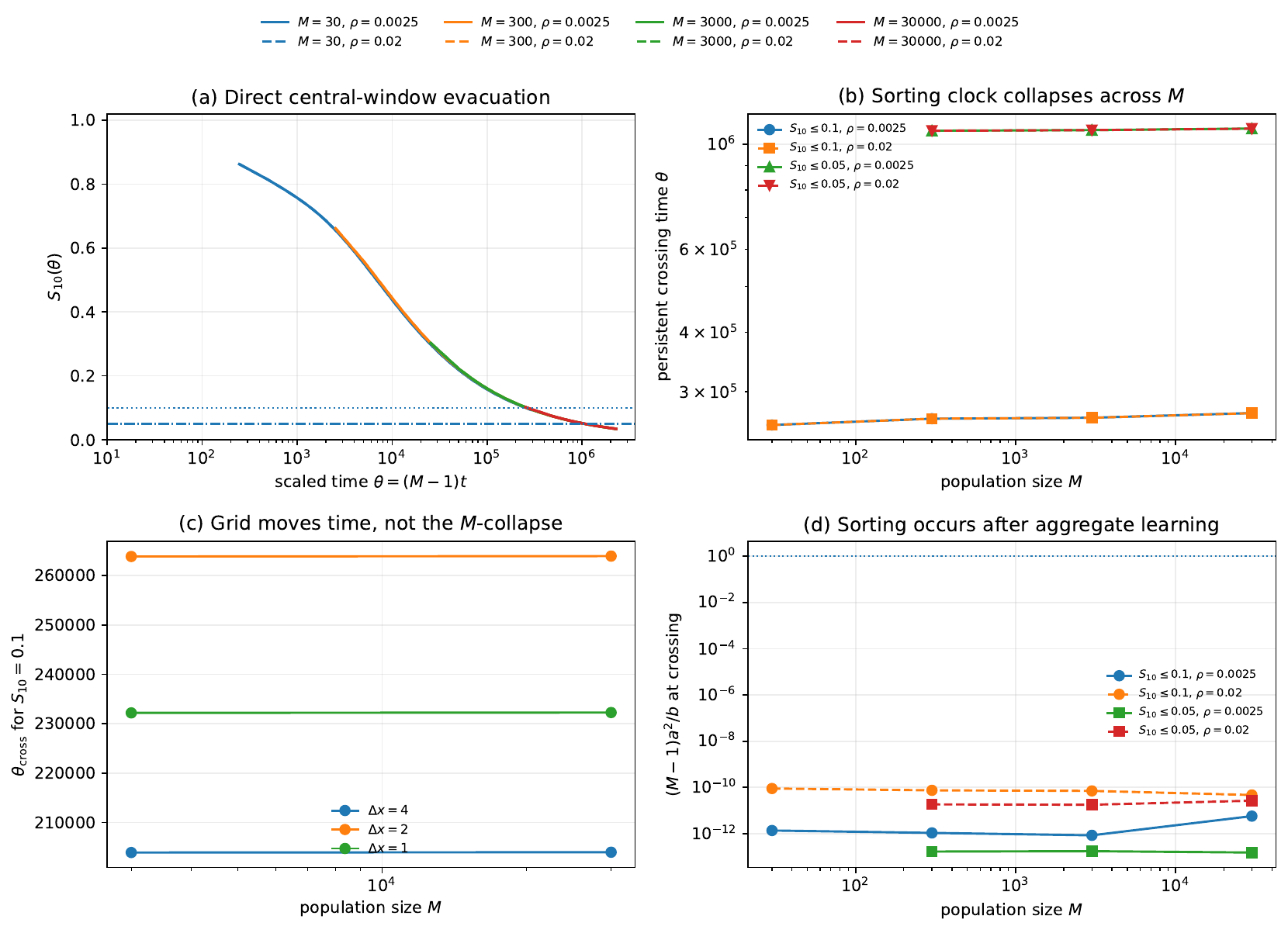}%
}{%
  \fbox{\parbox[c][0.50\textheight][c]{0.94\textwidth}{\centering
  Place \texttt{fig07\_longtime\_direct\_sorting.pdf} in
  \texttt{figures/}.}}%
}
\caption{
\textbf{(a)} Central-window mass $S_{10}$; the levels $0.10$ and $0.05$
correspond to $90\%$ and $95\%$ of the density outside $[-10,10]$.
\textbf{(b)} Persistent crossing times on the scaled clock, showing weak
residual dependence on $M$.
\textbf{(c)} Spatial-resolution audit: changing $\Delta x$ shifts the
absolute crossing time but leaves the two population sizes nearly
coincident.
\textbf{(d)} The mechanism ratio \eqref{eq:longtime-diffusion-ratio} at the
direct crossings.  Values far below one show that the surviving $b$-driven
diffusion, rather than the residual capacity error, governs the observed
redistribution.  All reported crossings precede the prescribed boundary
warning.}
\label{fig:longtime-direct-sorting}
\end{figure}
\FloatBarrier

Rewriting the closed one-particle PDE \eqref{eq:closed-pde} on the scaled
clock $\theta=(M-1)t$ from \eqref{eq:frozen-scaling} gives
\begin{equation}
\partial_\theta f
+
\frac{a}{\sqrt{\tau}}\,
\partial_x\!\bigl(pf\bigr)
-
\frac12\bigl[(M-1)a^2+b\bigr]
\partial_{xx}\!\bigl(pf\bigr)
=0,
\qquad
b=\alpha(1-\alpha).
\label{eq:longtime-scaled-pde}
\end{equation}
This is the same PDE used in the computations, expressed on the
common time scale. Equation~\eqref{eq:longtime-scaled-pde} separates the two stages of the
dynamics.  When the capacity error $a$ is appreciable, the transport term
$a/\sqrt{\tau}$ drives the aggregate correction studied in
Section~\ref{sec:return-to-capacity}; the diffusion also contains the
$a$-dependent contribution $(M-1)a^2$.  Both weaken as $a\to0$.  The second
diffusion contribution survives because, near capacity,
$b\simeq\kappa(M)(1-\kappa(M))>0$.  Thus correcting the mean entry probability
does not freeze the density: fluctuations in individual entry decisions
continue to redistribute propensities.  This transition from aggregate
restoration to slower diffusion is the mechanism predicted in the analytical
long-time analysis \cite{BouDagherPerepelitsaZatorska2026}. The direct $S_{10}$ crossings let us test which diffusion contribution is
active when sorting is observed.  Let
\begin{equation}
\mathcal R_{\rm diff}
=
\frac{(M-1)a^2}{b}.
\label{eq:longtime-diffusion-ratio}
\end{equation}
This is a mechanism diagnostic, not a second sorting criterion:
$\mathcal R_{\rm diff}\ll1$ means that diffusion caused by the residual
capacity error is negligible relative to the surviving $b$-term.  At the
$S_{10}=0.10$ crossings, its median and maximum are
$2.65\times10^{-11}$ and $8.99\times10^{-11}$; at the
$S_{10}=0.05$ crossings, they are $9.02\times10^{-12}$ and
$2.67\times10^{-11}$
(Figure~\ref{fig:longtime-direct-sorting}(d) and
\SectionSevenSuppSection{subsec:supp-longtime-mechanism}{the late-time
mechanism audit}).  Even the largest value is below $9\times10^{-11}$, so
the $a^2$ contribution is more than ten orders of magnitude smaller than the
$b$-contribution.  The maximum transport coefficient also falls from
$4.40\times10^{-4}$ at the $0.10$ milestone to $1.19\times10^{-4}$ at the
$0.05$ milestone, confirming that the $a$-driven motion continues to weaken
as sorting progresses
(\SectionSevenSuppSection{subsec:supp-longtime-mechanism}{the late-time
mechanism audit}). The leading late-time dynamics are therefore
\begin{equation}
\partial_\theta f
\simeq
\frac{b}{2}\,
\partial_{xx}\!\bigl(pf\bigr).
\label{eq:longtime-late-diffusion}
\end{equation}
Although $b$, $\kappa(M)$, the probability map, and the evolving density can
still depend on the model parameters, equation~\eqref{eq:longtime-late-diffusion}
contains no explicit factor of $M$ or $\rho$.  This explains why the Branch~A
sorting times can nearly collapse on the scaled clock.  The additional
numerical finding is that this fluctuation-dominated regime is already
established at the directly observed finite-time sorting events. As a proof-facing consistency check, we also monitor the diagnostic introduced
in Section~\ref{subsec:analytical-targets},
\begin{equation}
g_2(\theta)
=
\int_{\mathbb R}\bigl(p(x)f(x,\theta)\bigr)^2\,{\rm d}x,
\qquad
\phi(\theta)=\beta(\theta)g_2(\theta)^3.
\label{eq:longtime-phi}
\end{equation}
Under the hypotheses of Lemma~5.4 and Corollary~5.5 in
\cite{BouDagherPerepelitsaZatorska2026}, this quantity controls the mass in
any fixed bounded window through
\begin{equation}
S_R(\theta)
\leq
C_R\,\phi(\theta)^{1/7}.
\label{eq:longtime-proof-bound}
\end{equation}
In the Branch~A trajectories, $\phi$ continues to decrease while $S_{10}$
passes through both direct milestones
(\SectionSevenSuppFigure{fig:supp-longtime-observables}{the long-time
observable hierarchy}).  This is consistent with the analytical route to
sorting, but the reported crossing times are measured directly from $S_{10}$;
the bound \eqref{eq:longtime-proof-bound} is not used as a finite-time clock. The direct quantitative result is restricted to Branch~A.  For Branch~B,
$p_B(x)>0$ at every finite $x$ but $\inf_{\mathbb R}p_B=0$, as discussed in
Section~\ref{subsec:probability-maps}.  Because the PDE flux acts through
$p_Bf$, very small values of $p_B$ in the far-left tail make outward
propagation harder to resolve, and no comparable boundary-safe $S_{10}$
milestone is observed on the available horizon
(\SectionSevenSuppSection{subsec:supp-longtime-mechanism}{the late-time
mechanism audit}).  The Branch~B crossing time is therefore unresolved, not
evidence of failed sorting.  This remains compatible with Theorem~5.1: the
uniform positive lower bound on $p$ is an additional assumption for its
aggregate-learning conclusion, not for the sorting statement
\cite{BouDagherPerepelitsaZatorska2026}.

\section{Conclusion, limitations, and future directions}
\label{sec:conclusion}

This study assessed when the one-particle kinetic PDE provides a useful
finite-population surrogate for stochastic reinforcement learning in a
market-entry game. The answer is observable dependent. Across the tested
range \(30\leq M\leq30000\), the PDE reproduced the aggregate entry rate and
within-agent Bernoulli uncertainty more accurately than the complete
probability law. Branch~A satisfied all declared finite-time behavioural and
law-level criteria, whereas Branch~B retained a small but detectable
distributional discrepancy despite accurate aggregate moments. Thus the PDE
is especially well suited to questions about aggregate learning, while
law-level predictions require greater caution for probability maps with a
vanishing lower tail.

The mechanism diagnostics clarify this distinction. Corrected
finite-player dependence decreased approximately as \(M^{-1}\), while
realised probability jumps scaled almost linearly with \(\rho\) and showed
negligible residual dependence on \(M\). Supplying microscopic aggregate
coefficient paths did not systematically improve the PDE law, and the exact
one-step generator audit identified the replacement of focal leave-one-out
information by a single global mean as the leading local change in the
audited regime; the second-order Kramers--Moyal remainder was much smaller.
The off-capacity experiments further showed a robust restoring mechanism:
all tested deterministic cases removed more than \(99\%\) of their initial
capacity error, and the finite-player systems displayed the same restoring
direction once their intrinsic noise was taken into account. Finally,
Branch~A exhibited a separation of at least four orders of magnitude between
aggregate adjustment and directly resolved sorting. At the sorting
milestones, redistribution was governed by the surviving fluctuation-driven
diffusion rather than by residual capacity error.

\paragraph{Limitations}
These findings are numerical and apply to the specified probability maps,
parameter ranges, initial-law families, observables, and finite horizons;
they do not constitute a propagation-of-chaos theorem or a uniform error
bound. The corrected dependence statistic is bin based, and the generator
hierarchy is a local audit restricted to selected states and smooth observables. Moreover, the absolute long-time crossing times retain
visible spatial-resolution sensitivity. A boundary-safe sorting milestone
was obtained only for Branch~A, so the corresponding Branch~B time remains
unresolved rather than disproved.

\paragraph{Further directions}
The most direct next step is to develop a finite-(M) correction that retains
focal or two-particle information and to test whether it improves law-level
accuracy without sacrificing the efficiency of the one-dimensional PDE.
Analytical work could seek quantitative propagation-of-chaos or
finite-population error estimates adapted to the shared attendance and extend
the long-time theory to probability maps with vanishing lower tails. A
parameterised family of response maps that varies the probability floor,
slope, and curvature separately would help identify why Branch~B is harder
to reproduce. Adaptive-domain and higher-resolution methods could resolve
its long-time behaviour and sharpen the absolute Branch~A sorting times,
while fixed-horizon experiments could isolate jump-size effects from their
accumulation over time. The focal-to-global discrepancy also provides a
principled target for reduced-order or data-assisted corrections that retain
the closed PDE as their computational backbone. Taken together, the results position the kinetic PDE as an efficient,
observable-specific reduced model: its aggregate predictions are already
strong, and its principal finite-player limitation has been sufficiently
localised to guide the next analytical and computational refinements.

\bigskip

\noindent{\bf{Acknowledgements.}}  
The author is funded by the European Union's Horizon 2020 research and innovation programme under the Marie Sk{\l}odowska-Curie grant agreement n\textsuperscript{o}101034255. 

\vspace{4mm}

\noindent{\bf{Code and data availability.}}
The complete computational reproduction bundle is publicly available
online \cite{bou_dagher_kinetic_pde_2026}.

\vspace{4mm}

\noindent{\bf{Conflicts of interest.}} The author declares that there are no conflicts of interest for this work.

\setcounter{topnumber}{4}
\setcounter{bottomnumber}{3}
\setcounter{totalnumber}{7}
\renewcommand{\topfraction}{0.95}
\renewcommand{\bottomfraction}{0.90}
\renewcommand{\textfraction}{0.05}
\renewcommand{\floatpagefraction}{0.75}
\setlength{\textfloatsep}{10pt plus 2pt minus 2pt}
\setlength{\floatsep}{8pt plus 2pt minus 2pt}
\setlength{\intextsep}{8pt plus 2pt minus 2pt}

\section{Supplementary model and analytical details}
\label{sec:supp-model-details}

This section records the probability-map checks and analytical details
omitted from Section~\ref{sec:model} for brevity.

\subsection{Probability-map geometry and analytical assumptions}
\label{subsec:supp-probability-maps}

The analytical results require an increasing map
$p:\mathbb R\to(0,1]$ satisfying
\begin{equation}
p\in C^2(\mathbb R),\qquad
0\leq p'(x)\leq c_p\bigl(1-p(x)\bigr),\qquad
|p''(x)|\leq c_p\bigl(1-p(x)\bigr).
\label{eq:supp-probability-regularity}
\end{equation}
These are the probability-map assumptions used in the
well-posedness analysis of
\cite{BouDagherPerepelitsaZatorska2026}, used in the a priori estimates and
strong-solution theory leading to Theorem~4.4. The sorting result,
Theorem~5.1(i), additionally assumes
\begin{equation}
|p''(x)|\leq c_p p'(x),
\label{eq:supp-curvature-condition}
\end{equation}
which is the additional curvature condition used in the
long-time sorting analysis of
\cite{BouDagherPerepelitsaZatorska2026}  For Branch~A, \eqref{eq:branch-a-map},
\[
\inf_{x\in\mathbb R}p_A(x)=0.05,
\]
and direct differentiation gives
\begin{equation}
p_A'(x)\geq0,\qquad
p_A'(x)\leq\lambda\bigl(1-p_A(x)\bigr),\qquad
|p_A''(x)|\leq\lambda^2\bigl(1-p_A(x)\bigr),\qquad
|p_A''(x)|\leq\lambda p_A'(x).
\label{eq:supp-branchA-derivative-bounds}
\end{equation}
Thus $p_A(x)$ satisfies the probability-map regularity and curvature
conditions used in Theorems~4.4 and~5.1(i), motivating its role as the
\emph{theorem-facing} branch. For aggregate learning, Theorem~5.1(ii) further
assumes $0<p_{\min}<\kappa$ and the transport-dominance condition
\begin{equation}
\widehat c_p\sqrt{\tau}(M-1)<p_{\min}^4,
\label{eq:supp-transport-dominance}
\end{equation}
which is the transport-dominance condition used to control the
long-time capacity error in
\cite{BouDagherPerepelitsaZatorska2026}. These conditions bound the
long-time capacity error; a further smallness condition in the theorem then
places the limiting aggregate entry probability inside the Nash-equilibrium
interval. Branch~B, \eqref{eq:branch-b-map}, is smooth and increasing, but
\begin{equation}
\inf_{x\in\mathbb R}p_B(x)=0.
\label{eq:supp-branchB-infimum}
\end{equation}
It therefore falls outside the positive-floor assumption of
Theorem~5.1(ii), so the analytical guarantee of aggregate learning does not
apply directly. This does not exclude the sorting conclusion in
Theorem~5.1(i); Branch~B is retained to test numerically whether PDE
agreement, aggregate learning, and sorting persist when the positive-floor
assumption is relaxed.

\begin{figure}[!htbp]
\centering
\includegraphics[
  width=\textwidth,
  height=0.72\textheight,
  keepaspectratio
]{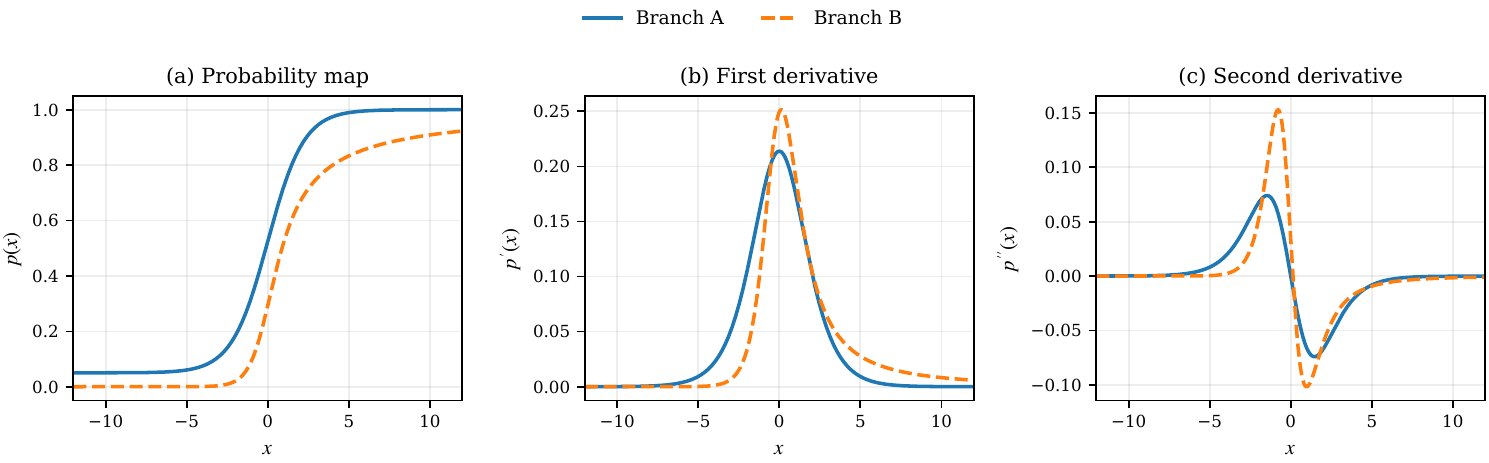}
\caption{Probability-map geometry for Branches A and B, showing
$p(x)$, $p'(x)$, and $p''(x)$. Branch A has a positive whole-line floor,
whereas Branch B approaches zero as $x\to-\infty$. The derivative panels
show how the two maps convert the same propensity change into different
local changes in entry probability.}
\label{fig:supp-probability-maps}
\end{figure}

\FloatBarrier
\section{Supplementary computational design and calibration}
\label{sec:supp-design-calibration}

This section records the design details omitted from
Section~\ref{subsec:frozen-design}. The main text keeps the capacity rule,
the baseline template, the moment-matching condition, and the
capacity-matched set because these objects are used throughout the paper.
Here we give the component interpretation, the pushforward calibration plot,
and the full computational design table.

\subsection{Initial-law component interpretation}
\label{subsec:supp-initial-law-components}

The baseline law in \eqref{eq:methods-three-bump} is a smooth, mildly
multimodal test density. The coefficients $0.80,0.10,0.10$ are relative
component amplitudes rather than exact probability masses, because the three
Gaussian components have different widths. The central component has width
$0.85$, while the two side components have width $0.45$ and centres displaced
by $\pm1.20$ from $c$. All of these quantities were frozen before
particle--PDE discrepancies were inspected.

The role of the template is to give a non-Gaussian but controlled initial
law. A single Gaussian would mainly test aggregate motion of one smooth
bump; the side components make the comparison sensitive to the internal
placement of probability mass. After normalisation, the centre $c=c_\star$
is calibrated separately for each branch and population size using
\eqref{eq:methods-moment-calibration}.

The calibration audit records total mass, $|a(0)|$, $\beta(0)$, and the
pushforward $\nu_0=p_\# f_0$. Across the $2\times100$ baseline cases, the
largest residual in the moment-matching condition was
\[
8.31\times10^{-14}.
\]
This is at floating-point/root-solver precision and is negligible relative
to the operational tolerances used later.

\begin{figure}[!htbp]
\centering
\includegraphics[
  width=0.90\textwidth,
  height=0.70\textheight,
  keepaspectratio
]{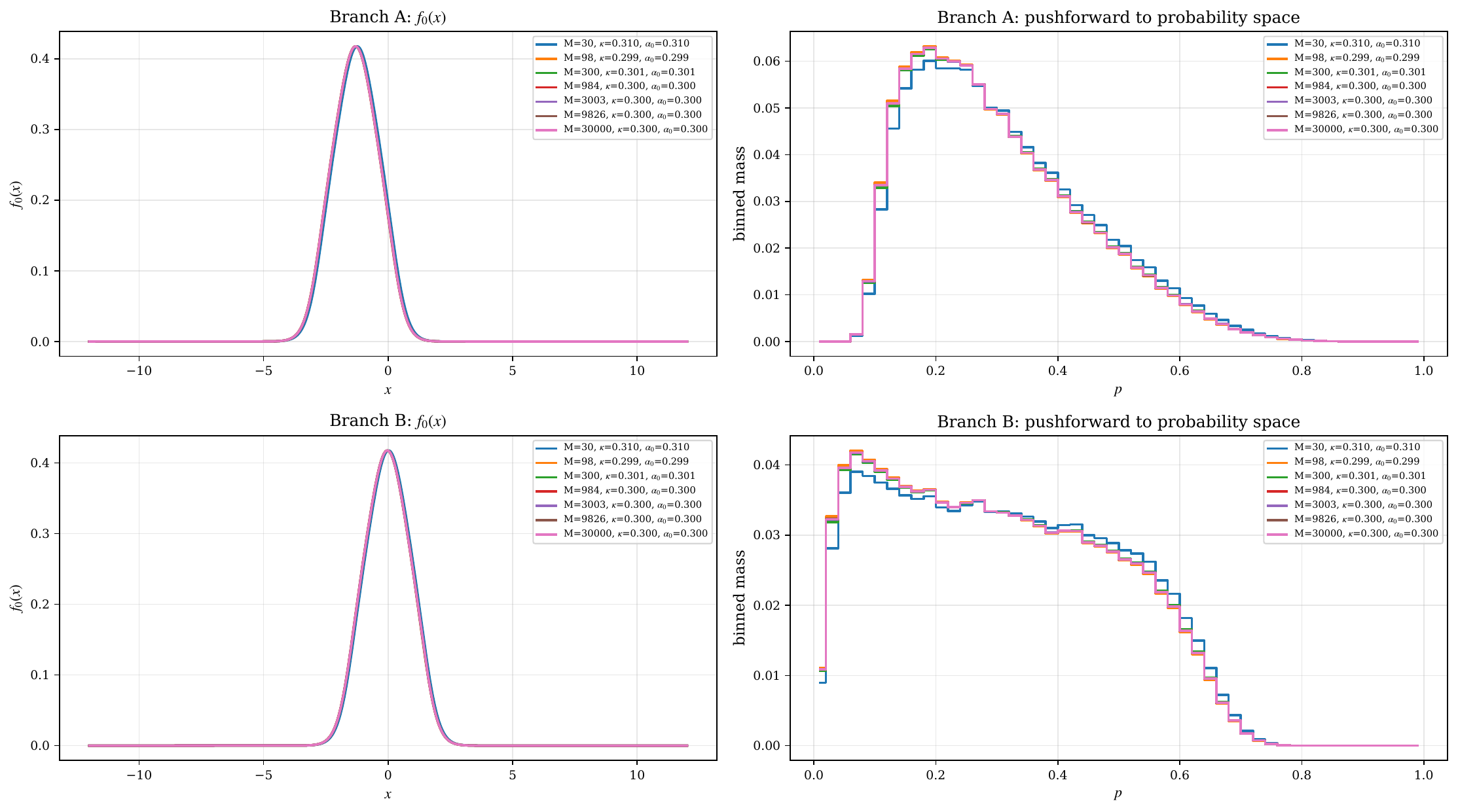}
\caption{Frozen initial-law calibration. The left panels show the translated
propensity densities and the right panels show their probability-space
pushforwards. Integer-capacity variation causes only small translations in
propensity space, whereas the two probability maps generate different
probability laws despite the common calibration
$\int p(x)f_0(x)\,dx=\kappa(M)$.}
\label{fig:initial-law-calibration}
\end{figure}

\subsection{Frozen computational design registry}
\label{subsec:supp-design-registry}

Table~\ref{tab:methods-design} summarises the principal computational layers.
A case is a distinct combination of the non-seed factors shown. Each reduced
design was fixed in its case registry before the corresponding diagnostic was
evaluated.

\begin{table}[!htbp]
\centering
\caption{Principal frozen computational designs.}
\label{tab:methods-design}
\small
\renewcommand{\arraystretch}{0.88}%
\resizebox{\textwidth}{!}{%
\begin{tabular}{lcccccl}
\toprule
Layer & Branches & $M$ values & $\rho$ values & Seeds & Reports & Purpose\\
\midrule
PDE verification & 2 & 7 & fixed & deterministic & 4
& four-level space--time refinement\\
Particle verification & 2 & 100 & 9 & 4 & 5
& $1800$ cases; $7200$ trajectories\\
Finite-time comparison & 2 & 21 & 9 & 2 & 31
& $378$-case observable atlas\\
Oracle and closure & 2 & 13 & 4 & 8 & 31
& $104$ paired mechanism cases\\
Direct jumps & 2 & 13 & 4 & 6 & 31
& $624$ case--seed simulations\\
Off-capacity bridge & 2 & selected & 4 & up to 20 & common
& attraction, noise, and censoring\\
Exact generator & 2 & $M\leq300$ & selected & exact $+$ MC & 4
& six weak observables; $384$ rows\\
\bottomrule
\end{tabular}%
}
\end{table}

\FloatBarrier
\section{Supplementary details for the deterministic implementation}
\label{sec:supp-independent-implementations}

\subsection{Finite-volume flux and refinement settings}
\label{subsec:supp-independent-implementation}

This subsection gives the implementation details behind
\eqref{eq:methods-fv-balance}. The advective flux uses MUSCL reconstruction
\cite{vanLeer1979} with the minmod limiter \cite{Sweby1984}. The limited
slope is
\[
\sigma_i
=
\operatorname{minmod}(g_i-g_{i-1},g_{i+1}-g_i).
\]
It uses neighbouring cell values to reconstruct the left and right states at
an interface,
\[
g_{i+1/2}^{-}=g_i+\frac12\sigma_i,
\qquad
g_{i+1/2}^{+}=g_{i+1}-\frac12\sigma_{i+1}.
\]
The upwind state is then chosen according to the sign of $c(t)$, so the
advective flux uses information from the side from which the flow arrives.
The limiter suppresses artificial oscillations near steep gradients while
retaining second-order behaviour in smooth regions. The diffusive flux is
centred,
\[
F_{i+1/2}^{\mathrm{diff}}
=
-d(t)\frac{g_{i+1}-g_i}{\Delta x},
\]
which is the symmetric interface approximation to $\partial_x g$. Since
diffusion has no preferred direction, no upwind choice is used. No positivity
projection is applied, so conservation error, negative mass, and boundary
mass remain visible diagnostics rather than quantities corrected after the
solve. The method-of-lines system is integrated with SciPy's variable-order
BDF method \cite{Virtanen2020}. The local error is controlled against
\[
\mathrm{atol}+\mathrm{rtol}|f_i|,
\]
where $\mathrm{atol}$ controls small values and $\mathrm{rtol}$ controls
error relative to the size of $f_i$. The fixed refinement settings are
listed in Table~\ref{tab:supp-pde-refinement-settings}. The maximum step is
restricted in scaled time over $\theta=2$; this is not an explicit-scheme
stability condition, but a safeguard so that time error is reduced together
with space error.

\begin{table}[!htbp]
\centering
\caption{Deterministic PDE refinement settings used in the independent
solver audit.}
\label{tab:supp-pde-refinement-settings}
\small
\begin{tabular}{ccccc}
\toprule
Grid level & $N_x$ & atol & rtol & $N_t$ in $\Delta\theta_{\max}=2/N_t$\\
\midrule
1 & $101$ & $10^{-5}$ & $10^{-7}$ & $80$\\
2 & $201$ & $2\times10^{-6}$ & $2\times10^{-8}$ & $120$\\
3 & $401$ & $5\times10^{-7}$ & $5\times10^{-9}$ & $160$\\
4 & $801$ & $10^{-7}$ & $10^{-9}$ & $240$\\
\bottomrule
\end{tabular}
\end{table}

The $801$-cell grid is the reference grid after the audit. Coarser
solutions are interpolated to its cell centres before common-grid $L^1$
comparisons, so that densities are compared at the same spatial locations.
Bounded-window masses are also computed on their native grids, keeping
threshold--cell alignment effects visible. For a diagnostic $Q$, let $U_h$
be the numerical PDE solution computed with mesh width $h$. Define
\[
E_h=\|U_h-U_{h/2}\|_Q,
\qquad
E_{h/2}=\|U_{h/2}-U_{h/4}\|_Q,
\qquad
q=\frac{\log(E_h/E_{h/2})}{\log 2}.
\]
The value $q\simeq2$ means that halving the mesh width reduces the observed
difference by about a factor of four. The finest adjacent-grid differences
are used as deterministic resolution scales in the operational thresholds
\eqref{eq:methods-operational-threshold}.

\subsection{Supplementary details for the weak-generator audit}
\label{subsec:supp-weak-generator-methods}

This subsection gives the construction behind the weak-generator hierarchy in
\eqref{eq:methods-generator-hierarchy}. The audit is local: it freezes one
stored microscopic state and measures how each approximation changes the
expected next-round evolution of a smooth observable. This is different from
$D_{W_1,p}$, which is a trajectory-level law discrepancy accumulated over
many updates. Let
$
\mathbf X_n=(X_n^1,\ldots,X_n^M)
$
be fixed. Conditional on this state, the probabilities
$p(X_n^1),\ldots,p(X_n^M)$ are fixed and only the next Bernoulli actions are
random. For focal agent $i$, the one-step weak generator is the conditional
expectation of the increment of $\psi(X_n^i)$, divided by $\tau$. The
implementation evaluates this for every focal agent and averages uniformly
over $i=1,\ldots,M$. For the focal agent,
$
K_{-i}
=
\sum_{j\neq i}\delta_n^j,
\qquad
\overline p_{-i}
=
\frac{1}{M-1}\sum_{j\neq i}p(X_n^j).
$
Here LOO means ``leave one out'': the focal agent is removed from the
attendance count because its own action is handled separately. Since the
other agents usually have unequal entry probabilities, $K_{-i}$ is
Poisson--binomial. This exact distribution is computed by dynamic
programming for $M\leq300$, so the primary generator values contain no
Monte Carlo sampling noise. The five operators are
\[
\begin{array}{ll}
G_{\mathrm{micro}}:
& \text{exact finite-player conditional update},\\[0.2em]
G_{\mathrm{LOO}}:
& \text{replace }K_{-i}\text{ by }
\operatorname{Binomial}(M-1,\overline p_{-i}),\\[0.2em]
G_{\mathrm{nonlocal}}:
& \text{replace }\overline p_{-i}\text{ by the global mean }
\alpha=\frac1M\sum_jp(X_n^j),\\[0.2em]
G_{\mathrm{KM2}}:
& \text{replace the exact finite shift by its second-order Taylor form},\\[0.2em]
G_{\mathrm{PDE}}:
& \text{evaluate the coded PDE weak form}.
\end{array}
\]
Thus $G_{\mathrm{micro}}-G_{\mathrm{LOO}}$ measures the effect of unequal
other-agent probabilities beyond their leave-one-out mean. The next
difference, $G_{\mathrm{LOO}}-G_{\mathrm{nonlocal}}$, measures the local
effect of replacing focal leave-one-out information by the global
closed-model moment. Indeed,
$
\overline p_{-i}
=
\frac{M\alpha-p(X_n^i)}{M-1},
$
so different focal agents can see slightly different environments before
this replacement. The term ``nonlocal'' means that the exact finite shift
$
\psi(x+\Delta x)-\psi(x)
$
is still retained. The Kramers--Moyal step is introduced only in
$G_{\mathrm{KM2}}$, where this finite shift is replaced by
$
\psi'(x)\Delta x+\frac12\psi''(x)(\Delta x)^2.
$
Therefore $G_{\mathrm{nonlocal}}-G_{\mathrm{KM2}}$ is the local finite-jump
truncation component. Finally, $G_{\mathrm{KM2}}-G_{\mathrm{PDE}}$ checks
that the second-order weak form and the coded PDE operator agree up to
floating-point error. Independent one-step Monte Carlo simulations are used
only as validation of the exact quadrature: they redraw the next Bernoulli
actions from the same frozen state and estimate the same conditional
expectation. The telescoping identity
\eqref{eq:methods-generator-decomposition} is exact for the signed local
generator components, but these components should not be interpreted as
additive percentages of the global Wasserstein error.

\subsection{Independent numerical verification}
\label{subsec:supp-independent-verification}

The deterministic and microscopic implementations were audited before any
matched particle--PDE discrepancy was interpreted.
Table~\ref{tab:supp-pde-verification} reports the branchwise deterministic
audit, while Table~\ref{tab:supp-micro-verification} reports the microscopic
implementation and Bernoulli-calibration checks. In
Table~\ref{tab:supp-micro-verification}, the overall entries are sums for the
case and trajectory counts and maxima for the numerical residuals. The zero
negative-mass result in Table~\ref{tab:supp-pde-verification} is not produced
by clipping, because no positivity projection is applied.

\begin{table}[!htbp]
\centering
\caption{Independent deterministic PDE verification by probability branch.
The audit used $N_x\in\{101,201,401,801\}$ over seven population cases per
branch.}
\label{tab:supp-pde-verification}
\small
\renewcommand{\arraystretch}{1.08}
\begin{tabular}{lcc}
\toprule
Diagnostic & Branch A & Branch B \\
\midrule
Cases passed
& $7/7$
& $7/7$ \\
Observed $q$ range
& $1.985658$--$2.000602$
& $1.978483$--$2.013186$ \\
Maximum mass defect
& $1.887379\times10^{-15}$
& $1.998401\times10^{-15}$ \\
Maximum negative mass
& $0$
& $0$ \\
Maximum outer-domain mass
& $7.038239\times10^{-28}$
& $5.684786\times10^{-26}$ \\
\bottomrule
\end{tabular}
\end{table}

\begin{table}[!htbp]
\centering
\caption{Independent microscopic-simulator verification. Each branch contains
nine $\rho$ levels, $100$ population sizes, and four seeds per case. The
predeclared Bernoulli screen is $|Z_{\mathrm{global}}|\leq4$.}
\label{tab:supp-micro-verification}
\small
\renewcommand{\arraystretch}{1.08}
\begin{tabular}{lccc}
\toprule
Diagnostic & Branch A & Branch B & Overall \\
\midrule
Cases passed
& $900/900$
& $900/900$
& $1800/1800$ \\
Seeded trajectories
& $3600$
& $3600$
& $7200$ \\
Maximum update residual
& $4.440892\times10^{-16}$
& $2.220446\times10^{-16}$
& $4.440892\times10^{-16}$ \\
Maximum attendance residual
& $0$
& $0$
& $0$ \\
Maximum $|Z_{\mathrm{global}}|$
& $2.672861$
& $3.059714$
& $3.059714<4$ \\
\bottomrule
\end{tabular}
\end{table}

\FloatBarrier
\subsection{Complete finite-time diagnostics}
\label{subsec:supp-finite-time-diagnostics}

\begin{figure}[!htbp]
    \centering
    \includegraphics[
      width=\textwidth,
      height=0.72\textheight,
      keepaspectratio
    ]{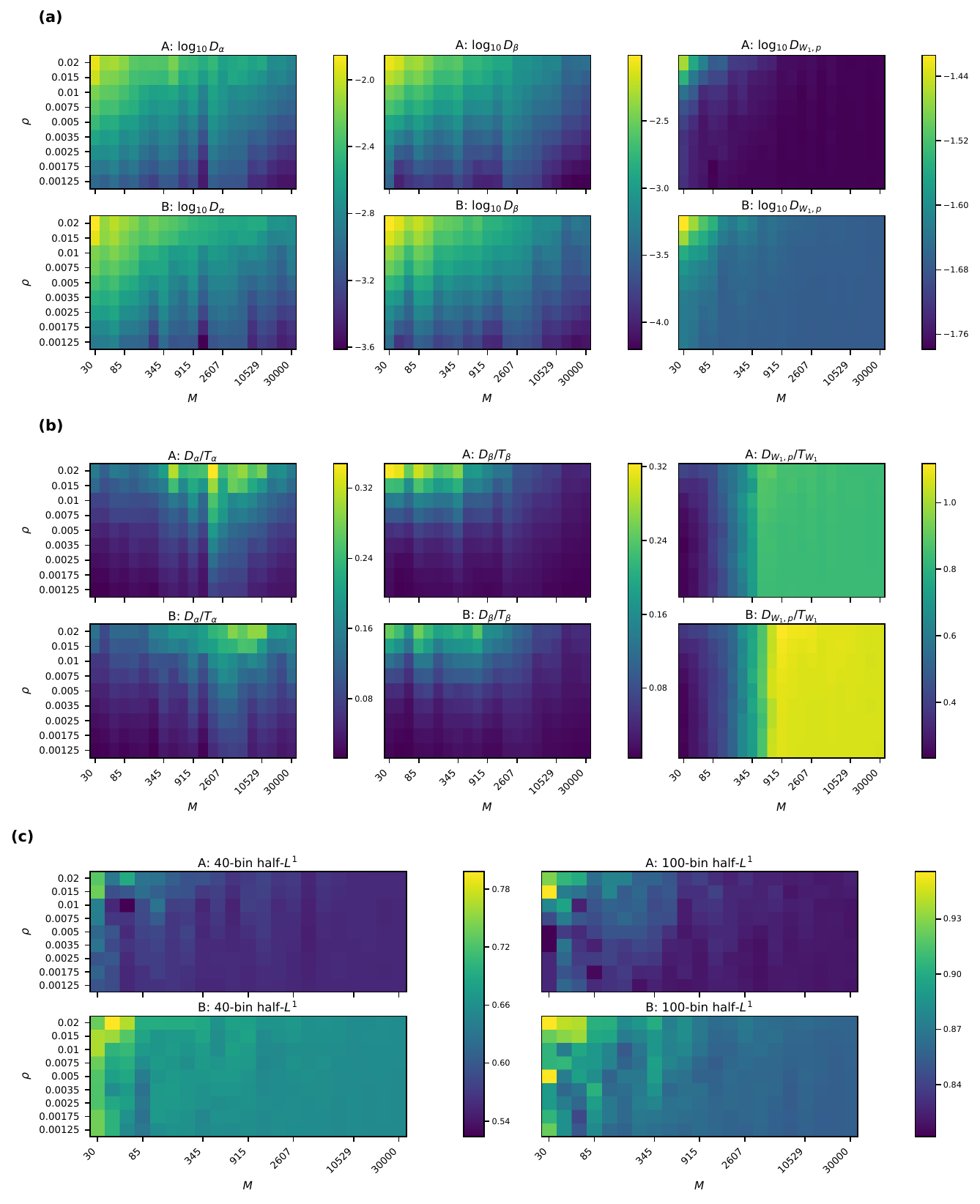}
    \caption{Complete finite-time diagnostics.
    Panel~(a) shows the raw discrepancy atlases for Branches A and B.
    Aggregate errors are concentrated at small $M$ and large $\rho$ and
    broadly decrease with population size. The Wasserstein discrepancy also
    exhibits a small-population excess and a branch-dependent level at large
    $M$. Panel~(b) shows discrepancies divided by their operational
    thresholds; values below one pass the declared criterion. The $\alpha$
    and $\beta$ errors pass throughout, as does the Branch~A $W_1$ error,
    whereas the Branch~B $W_1$ discrepancy becomes resolvable as the
    finite-sampling allowance contracts. Panel~(c) shows the 40- and
    100-bin half-$L^1$ diagnostics. These bin-dependent quantities provide
    stringent shape checks but are not interpreted as invariant continuum
    total-variation distances.}
    \label{fig:supp-compact-finite-time-diagnostics}
\end{figure}

\begin{figure}[!htbp]
    \centering
    \includegraphics[
      width=\textwidth,
      height=0.72\textheight,
      keepaspectratio
    ]{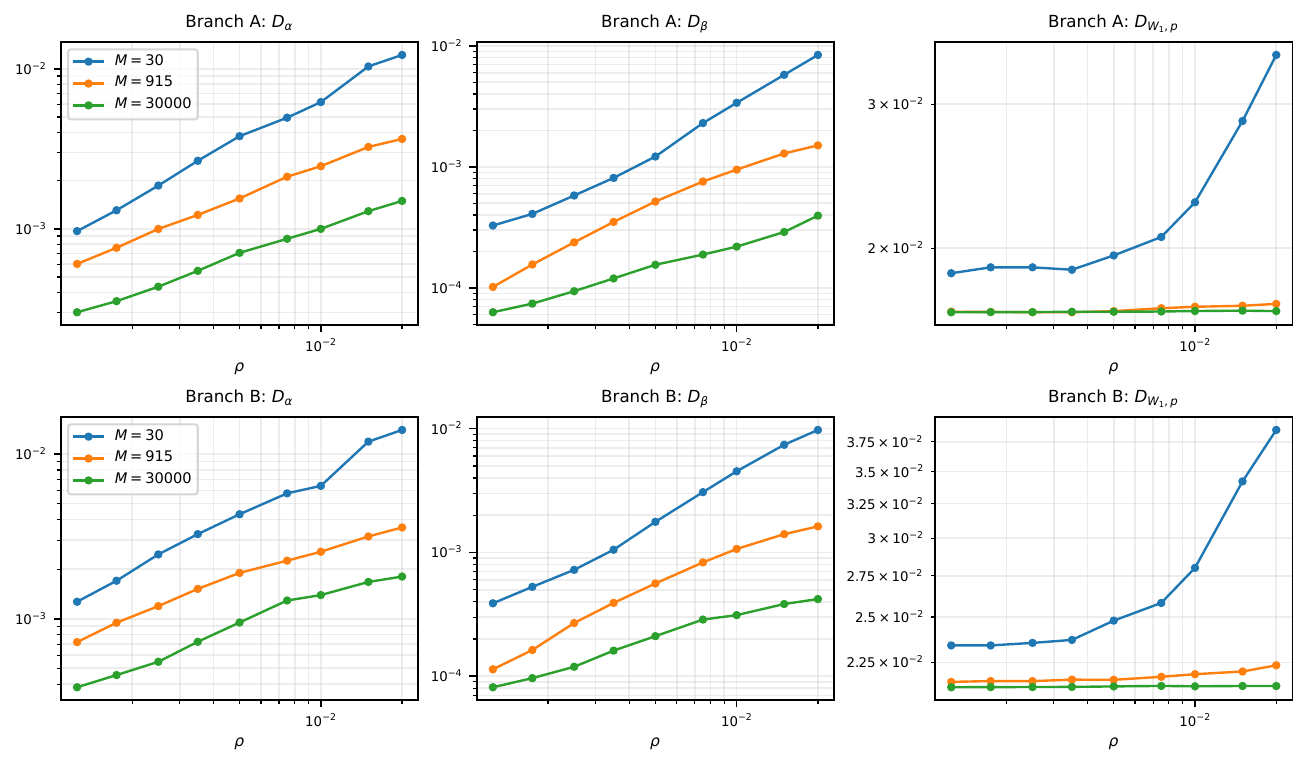}
    \caption{Dependence on $\rho$ at representative population sizes
    $M=30$, $915$, and $30000$. Rows correspond to Branches A and B, and
    columns to $D_\alpha$, $D_\beta$, and $D_{W_1,p}$. The aggregate errors
    increase with $\rho$ but remain markedly smaller at larger $M$. The
    Wasserstein discrepancy is strongly $\rho$-dependent at $M=30$ and
    nearly flat at $M=30000$. Because
    $\theta_{\max}=1000\rho^2$, varying $\rho$ changes both jump stress and
    observation time; the curves therefore describe their combined effect,
    not a fixed-horizon jump-size intervention.}
    \label{fig:supp-rho-sensitivity-selected-M}
\end{figure}

The verification tables above support the independent audits reported in
Section~\ref{subsec:finite-time-certification}. The following figures
supplement the matched particle--PDE comparisons in
Sections~\ref{subsec:finite-time-aggregate}--\ref{subsec:finite-time-law}.
Figure~\ref{fig:supp-compact-finite-time-diagnostics} shows the complete
$(\rho,M)$ atlas, while
Figure~\ref{fig:supp-rho-sensitivity-selected-M} isolates the dependence on
$\rho$ at three representative population sizes.

\FloatBarrier
\section{Supplementary mechanism diagnostics}
\label{sec:supplement-mechanism}

This supplement expands the robustness and scope checks supporting
Section~\ref{sec:mechanism}. The corrected covariance statistic is
finite-dimensional and resolution-dependent; the aggregate-path calculation
is an in-sample diagnostic intervention; unconditional and
conditional-positive jump quantiles answer different questions; and the
exact generator components are local one-step differences rather than
additive shares of the trajectory-level Wasserstein distance.

\IfFileExists{tables/supplement/tabS10_closure_oracle.tex}{%
    \begin{table}[H]
\centering
\caption{Corrected closure regression and finite-time oracle
calibration. HC3 uncertainty is reported for the regression.}
\label{tab:supp-closure-oracle}
\footnotesize
\setlength{\tabcolsep}{3.5pt}
\begin{tabular}{llrrrrr}
\toprule
Response & Term & Coef. & HC3 SE & 95\% low & 95\% high & $p$\\
\midrule
$\log\chi_{\rm ex}^{+}$ & $\log M$ & $-1.001017$ & $0.003876$ & $-1.008708$ & $-0.993326$ & $4.65\times10^{-143}$\\
$\log\chi_{\rm ex}^{+}$ & $\log\rho$ & $0.129224$ & $0.010808$ & $0.107782$ & $0.150667$ & $5.45\times10^{-21}$\\
$\log\chi_{\rm ex}^{+}$ & Branch B & $0.049603$ & $0.015826$ & $0.018205$ & $0.081002$ & $0.00226$\\
\midrule
\multicolumn{2}{l}{Oracle relative improvement: $q_{0.10}$} & \multicolumn{5}{l}{$-0.043261$}\\
\multicolumn{2}{l}{Oracle relative improvement: median} & \multicolumn{5}{l}{$-0.002314$}\\
\multicolumn{2}{l}{Oracle relative improvement: $q_{0.75}$} & \multicolumn{5}{l}{$-0.000195$}\\
\multicolumn{2}{l}{Oracle relative improvement: $q_{0.90}$} & \multicolumn{5}{l}{$0.000252$}\\
\bottomrule
\end{tabular}
\end{table}
}{%
    \PackageWarning{supplement-mechanism}
    {Table file tabS10_closure_oracle.tex not found}%
}

\IfFileExists{tables/supplement/tabS11_jump_regressions.tex}{%
    \begin{table}[t]
\centering
\caption{Primary unconditional and conditional-positive jump regressions.
}
\label{tab:supp-jump-regressions}
\footnotesize
\setlength{\tabcolsep}{3.5pt}
\begin{tabular}{llrrrrr}
\toprule
Response & Term & Coef. & HC3 SE & 95\% low & 95\% high & $p$\\
\midrule
unconditional $\log J_{90}$ & $\log\rho$ & $0.992954$ & $0.004304$ & $0.984416$ & $1.001493$ & $3.57\times10^{-138}$\\
unconditional $\log J_{90}$ & $\log M$ & $0.000604$ & $0.001853$ & $-0.003072$ & $0.004280$ & $0.745$\\
unconditional $\log J_{90}$ & Branch B & $0.133054$ & $0.005964$ & $0.121222$ & $0.144886$ & $1.30\times10^{-40}$\\
\midrule
conditional-positive $\log J_{90}$ & $\log\rho$ & $0.994065$ & $0.003271$ & $0.987576$ & $1.000554$ & $<10^{-100}$\\
conditional-positive $\log J_{90}$ & $\log M$ & $-0.004653$ & $0.001395$ & $-0.007420$ & $-0.001887$ & $0.00119$\\
conditional-positive $\log J_{90}$ & Branch B & $0.119307$ & $0.004537$ & $0.110307$ & $0.128308$ & $<10^{-40}$\\
\bottomrule
\end{tabular}
\end{table}
}{%
    \PackageWarning{supplement-mechanism}
    {Table file tabS11_jump_regressions.tex not found}%
}

\IfFileExists{tables/supplement/tabS12_law_error_diagnostics.tex}{%

\begin{table}[t]
\centering
\caption{Associative law-error regression and accompanying diagnostic checks.}
\label{tab:supp-law-error-diagnostics}

\begingroup
\renewcommand{\arraystretch}{1.08}

\small
\textit{(a) Primary associative regression}
\par\vspace{0.35em}
\begin{tabular*}{\textwidth}{@{\extracolsep{\fill}}lrrrrr@{}}
\toprule
Predictor
& Coef.
& HC3 SE
& \multicolumn{2}{c}{95\% CI}
& $p$ \\
\cmidrule(lr){4-5}
& & & Lower & Upper & \\
\midrule
$J_{90}$
& $1.221759$ & $0.884402$ & $-0.533307$ & $2.976825$ & $0.170$ \\
$\chi_{\mathrm{ex}}^{+}$
& $0.236905$ & $0.053209$ & $0.131313$ & $0.342496$
& $2.25\times10^{-5}$ \\
$\log M$
& $0.000089$ & $0.000113$ & $-0.000135$ & $0.000313$ & $0.436$ \\
$\log\rho$
& $0.000128$ & $0.000520$ & $-0.000904$ & $0.001160$ & $0.806$ \\
Branch~B indicator
& $0.004413$ & $0.000309$ & $0.003800$ & $0.005027$
& $1.14\times10^{-25}$ \\
\bottomrule
\end{tabular*}

\vspace{0.9em}
\begin{minipage}[t]{0.46\textwidth}
\vspace{0pt}
\centering
\footnotesize
\textit{(b) Nested explanatory power}
\par\vspace{0.35em}
\begin{tabular*}{\linewidth}{@{\extracolsep{\fill}}lrr@{}}
\toprule
Model & $R^2$ & $\Delta R^2$ \\
\midrule
Branch + scales             & $0.697708$ & -- \\
$+\ \chi_{\mathrm{ex}}^{+}$ & $0.885224$ & $0.187516$ \\
$+\ J_{90}$                 & $0.887941$ & $0.002717$ \\
$+\ J_{90}^{+}$             & $0.888873$ & $0.000932$ \\
\bottomrule
\end{tabular*}
\end{minipage}
\hfill
\begin{minipage}[t]{0.50\textwidth}
\vspace{0pt}
\centering
\footnotesize
\textit{(c) Two-jump collinearity audit}
\par\vspace{0.35em}
\begin{tabular*}{\linewidth}{@{\extracolsep{\fill}}lrr@{}}
\toprule
Predictor & $R_j^2$ & VIF \\
\midrule
$J_{90}$                    & $0.998981$ & $981.063$ \\
$J_{90}^{+}$                & $0.998998$ & $997.965$ \\
$\chi_{\mathrm{ex}}^{+}$    & $0.582435$ & $2.395$ \\
$\log M$                    & $0.625613$ & $2.671$ \\
$\log\rho$                  & $0.915821$ & $11.879$ \\
Branch~B indicator          & $0.135393$ & $1.157$ \\
\bottomrule
\end{tabular*}
\end{minipage}

\vspace{0.65em}
\begin{minipage}{\textwidth}
\footnotesize
\emph{Notes.}
Panel~(a) reports the primary HC3 regression.  Panel~(b) adds predictor
blocks sequentially.  Panel~(c) deliberately includes both $J_{90}$ and
$J_{90}^{+}$ to diagnose their near-redundancy; this two-jump specification
is not used as the primary model.  Here $R_j^2$ is obtained by regressing
predictor $j$ on the remaining predictors, and
$\mathrm{VIF}_j=(1-R_j^2)^{-1}$.
\end{minipage}

\endgroup
\end{table}
}{%
    \PackageWarning{supplement-mechanism}
    {Table file tabS12_law_error_diagnostics.tex not found}%
}

\IfFileExists{tables/supplement/tabS13_generator_audit.tex}{%
    \begin{table}[t]
\centering
\caption{Restricted exact weak-generator and Monte-Carlo audit. Dominance is
defined row-wise across the 384 generator rows by the largest absolute
telescoping component; local-magnitude medians are taken across the 60
observable-by-observable grouped summaries.}
\label{tab:supp-generator-audit}
\small
\begin{tabular}{lrrl}
\toprule
Audit item & Numerator & Denominator & Result\\
\midrule
LOO/global replacement dominant & 378 & 384 & $98.44\%$\\
Attendance heterogeneity dominant & 4 & 384 & $1.04\%$\\
Finite-jump truncation dominant & 2 & 384 & $0.52\%$\\
Median $|\mathrm{LOO/global}|$ & \multicolumn{2}{c}{$1.494\times10^{-2}$} & local magnitude\\
Median $|\mathrm{heterogeneity}|$ & \multicolumn{2}{c}{$1.039\times10^{-4}$} & local magnitude\\
Median $|\mathrm{finite\ jump}|$ & \multicolumn{2}{c}{$3.209\times10^{-8}$} & local magnitude\\
Independent exact--MC rows & 64 & 64 & completed\\
Maximum absolute standardised residual & \multicolumn{2}{c}{$\approx2.38$} & cross-check\\
Maximum Monte-Carlo standard error & \multicolumn{2}{c}{$0.0357$} & precision audit\\
\bottomrule
\end{tabular}
\end{table}
}{%
    \PackageWarning{supplement-mechanism}
    {Table file tabS13_generator_audit.tex not found}%
}

\FloatBarrier
\section{Supplementary return-to-capacity diagnostics}
\label{sec:supp-return-to-capacity}

\label{sec:supp-capacity-bridge}

This supplement expands the robustness and scope checks supporting
Section~\ref{sec:return-to-capacity}. It reports the time-resolved
deterministic return paths and initial-shape sensitivity, the
finite-population particle--PDE bridge, and censoring-aware persistent-entry
diagnostics. These analyses distinguish endpoint contraction of the
systematic capacity error from ordinary finite-$M$ fluctuations and from
agreement of the complete propensity law.

\IfFileExists{tables/supplement/tabS16_shape_sensitivity.tex}{%
    \begin{table}[t]
\centering
\caption{Initial-shape sensitivity of the final-to-initial aggregate capacity-error ratio. The PDE and microscopic rows use the fixed designs described in the text and are not pooled into one fit.}
\label{tab:supp-return-shapes}
\scriptsize
\renewcommand{\arraystretch}{1.05}
\resizebox{\textwidth}{!}{%
\begin{tabular}{llrrlr}
\toprule
System & Branch & $\rho$ & $M$ & Initial shape & $C_a$ \\
\midrule
PDE & A & 0.02 & 30 & bimodal & 0.000625 \\
PDE & A & 0.02 & 30 & tilt & 0.000391 \\
PDE & A & 0.02 & 30 & translated & 0.000308 \\
PDE & A & 0.02 & 300 & bimodal & 0.000035 \\
PDE & A & 0.02 & 300 & tilt & 0.000031 \\
PDE & A & 0.02 & 300 & translated & 0.00003 \\
PDE & B & 0.02 & 30 & bimodal & 0.001233 \\
PDE & B & 0.02 & 30 & tilt & 0.001091 \\
PDE & B & 0.02 & 30 & translated & 0.001026 \\
PDE & B & 0.02 & 300 & bimodal & 0.000169 \\
PDE & B & 0.02 & 300 & tilt & 0.000155 \\
PDE & B & 0.02 & 300 & translated & 0.00015 \\
Microscopic seed mean & A & 0.1 & 30 & bimodal & 0.1831 \\
Microscopic seed mean & A & 0.1 & 30 & tilt & 0.1806 \\
Microscopic seed mean & A & 0.1 & 30 & translated & 0.1456 \\
Microscopic seed mean & B & 0.1 & 30 & bimodal & 0.7191 \\
Microscopic seed mean & B & 0.1 & 30 & tilt & 0.2832 \\
Microscopic seed mean & B & 0.1 & 30 & translated & 0.1384 \\
\bottomrule
\end{tabular}
}
\par\vspace{0.3em}\footnotesize\emph{The Branch B microscopic bimodal value is a single finite-design observation, not a general shape theorem.}
\end{table}
}{%
    \PackageWarning{supplement6}{tabS16_shape_sensitivity.tex not found}%
}

\IfFileExists{tables/supplement/tabS17_finiteM_case_summary.tex}{%
    \begin{table}[H]
\centering
\caption{Principal finite-population bridge at $\rho=0.1$, $\delta_\alpha=0.05$, and tilted initial law.  Aggregate, local-window, and law-level metrics are shown separately.}
\label{tab:supp-return-finiteM-summary}
\small
\renewcommand{\arraystretch}{1.05}
\resizebox{\textwidth}{!}{%
\begin{tabular}{lrrrrrr}
\toprule
Branch & $M$ & $C_a$ & Centred $\alpha$ RMSE & Window $S_R$ RMSE & Law $W_1$ RMSE & Late RMS of $a$ \\
\midrule
A & 30 & 0.1806 & 0.0371 & 0.4519 & 0.0678 & 0.0066 \\
A & 100 & 0.0558 & 0.0275 & 0.3685 & 0.0509 & 0.0035 \\
A & 300 & 0.0152 & 0.0172 & 0.3209 & 0.038 & 0.0007 \\
B & 30 & 0.2832 & 0.0435 & 0.2253 & 0.079 & 0.0184 \\
B & 100 & 0.1434 & 0.0377 & 0.1637 & 0.0564 & 0.0056 \\
B & 300 & 0.0382 & 0.0167 & 0.098 & 0.0361 & 0.002 \\
\bottomrule
\end{tabular}
}
\end{table}
}{%
    \PackageWarning{supplement6}{tabS17_finiteM_case_summary.tex not found}%
}

\IfFileExists{tables/supplement/tabS18_noise_entry_summary.tex}{%
    \begin{table}[t]
\centering
\caption{Independent finite-$M$ fluctuation calibration and censoring-aware persistent entry for the principal displaced cases. A missing median means that fewer than half of the seeds entered before the displayed horizon.}
\label{tab:supp-return-noise-entry}
\small
\renewcommand{\arraystretch}{1.05}
\resizebox{\textwidth}{!}{%
\begin{tabular}{lrrrrrrrr}
\toprule
Branch & $M$ & Late RMS & Noise threshold & Horizon & Fixed entry & Fixed median & Noise entry & Noise median \\
\midrule
A & 30 & 0.002419 & 0.005185 & 20 & 0\% & not reached & 0\% & not reached \\
A & 100 & 0.001834 & 0.003555 & 20 & 0\% & not reached & 100\% & 6.208 \\
A & 300 & 0.000517 & 0.000855 & 2.9 & 100\% & 0.55 & 100\% & 1.7 \\
B & 30 & 0.012256 & 0.015296 & 20 & 0\% & not reached & 20\% & not reached \\
B & 100 & 0.005119 & 0.006316 & 20 & 0\% & not reached & 100\% & 0.05 \\
B & 300 & 0.002002 & 0.00227 & 20 & 35\% & not reached & 55\% & 19.378 \\
\bottomrule
\end{tabular}
}
\end{table}
}{%
    \PackageWarning{supplement6}{tabS18_noise_entry_summary.tex not found}%
}

\IfFileExists{tables/supplement/tabS19_pde_numerical_audit.tex}{%
    \begin{table}[t]
\centering
\caption{Targeted grid and domain repetitions.  Rate differences are interpreted only for retained finite-window fits; entry differences are evaluated at the stored temporal resolution.}
\label{tab:supp-return-pde-audit}
\small
\renewcommand{\arraystretch}{1.05}
\resizebox{\textwidth}{!}{%
\begin{tabular}{lrrlrrrcl}
\toprule
Branch & $\rho$ & $M$ & Variant & $|\Delta a_{\mathrm{final}}|$ & Rate rel. diff. & Entry diff. & Domain safe & Status \\
\midrule
A & 0.0025 & 30 & dx\_factor\_0.5 & $3.03\times10^{-9}$ & 0.01333 & 0 & yes & success \\
A & 0.0025 & 30 & domain\_factor\_1.25 & $6.29\times10^{-13}$ & 0 & 0 & yes & success \\
A & 0.0025 & 300 & dx\_factor\_0.5 & $6.88\times10^{-11}$ & 0.00261 & 0 & yes & success \\
A & 0.0025 & 300 & domain\_factor\_1.25 & $1.31\times10^{-10}$ & 0.00022 & 0 & yes & success \\
A & 0.0025 & 3000 & dx\_factor\_0.5 & $2.59\times10^{-12}$ & 0.00081 & 0 & no & success \\
A & 0.0025 & 3000 & domain\_factor\_1.25 & $7.18\times10^{-10}$ & 0.00916 & 0 & no & success \\
A & 0.02 & 30 & dx\_factor\_0.5 & $2.43\times10^{-8}$ & 0.01334 & 0 & yes & success \\
A & 0.02 & 30 & domain\_factor\_1.25 & $9.87\times10^{-12}$ & 0.00001 & 0 & yes & success \\
A & 0.02 & 300 & dx\_factor\_0.5 & $3.08\times10^{-12}$ & 0.00258 & 0 & yes & success \\
A & 0.02 & 300 & domain\_factor\_1.25 & $2.65\times10^{-10}$ & 0.00009 & 0 & yes & success \\
A & 0.02 & 3000 & dx\_factor\_0.5 & $2.60\times10^{-11}$ & 0.00002 & 0 & no & success \\
A & 0.02 & 3000 & domain\_factor\_1.25 & $5.99\times10^{-9}$ & 0.00788 & 0 & no & success \\
\bottomrule
\end{tabular}
}
\end{table}
}{%
    \PackageWarning{supplement6}{tabS19_pde_numerical_audit.tex not found}%
}

\FloatBarrier
\section{Supplementary long-time sorting diagnostics}
\label{sec:supp-longtime-sorting}

This supplement expands the robustness and scope checks supporting
Section~\ref{sec:long-time}. It reports the boundary-safe bounded-window
crossings and nested-window trajectories, the population-size scaling and
spatial-resolution sensitivity of their timing, and the associated late-time
mechanism and analytical diagnostics. These analyses distinguish rapid
aggregate learning from slower outward redistribution while monitoring
finite-domain effects.

\begin{table}[!htbp]
\centering
\caption{Boundary-safe persistent-crossing summary for the eight Branch~A
long-time trajectories, $\rho\in\{0.0025,0.02\}$ and
$M\in\{30,300,3000,30000\}$. A clean case crosses the threshold
persistently while $B_L(\theta)<5\times10^{-3}$.}
\label{tab:supp-longtime-crossing-summary}
\small
\begin{tabular}{cccc}
\toprule
Window & Threshold & Clean cases & Scaled crossing-time range \\
\midrule
$S_{10}$  & $0.10$ & $8/8$ & $2.551\times10^5$--$2.704\times10^5$ \\
$S_{10}$  & $0.05$ & $6/8$ & $1.068\times10^6$--$1.079\times10^6$ \\
$S_{50}$  & $0.10$ & $0/8$ & -- \\
$S_{100}$ & $0.10$ & $0/8$ & -- \\
\bottomrule
\end{tabular}
\end{table}

\begin{figure}[!htbp]
\centering
\IfFileExists{figures/supplement/figS30_longtime_observable_hierarchy.pdf}{%
\includegraphics[
  width=\textwidth,
  height=0.72\textheight,
  keepaspectratio
]{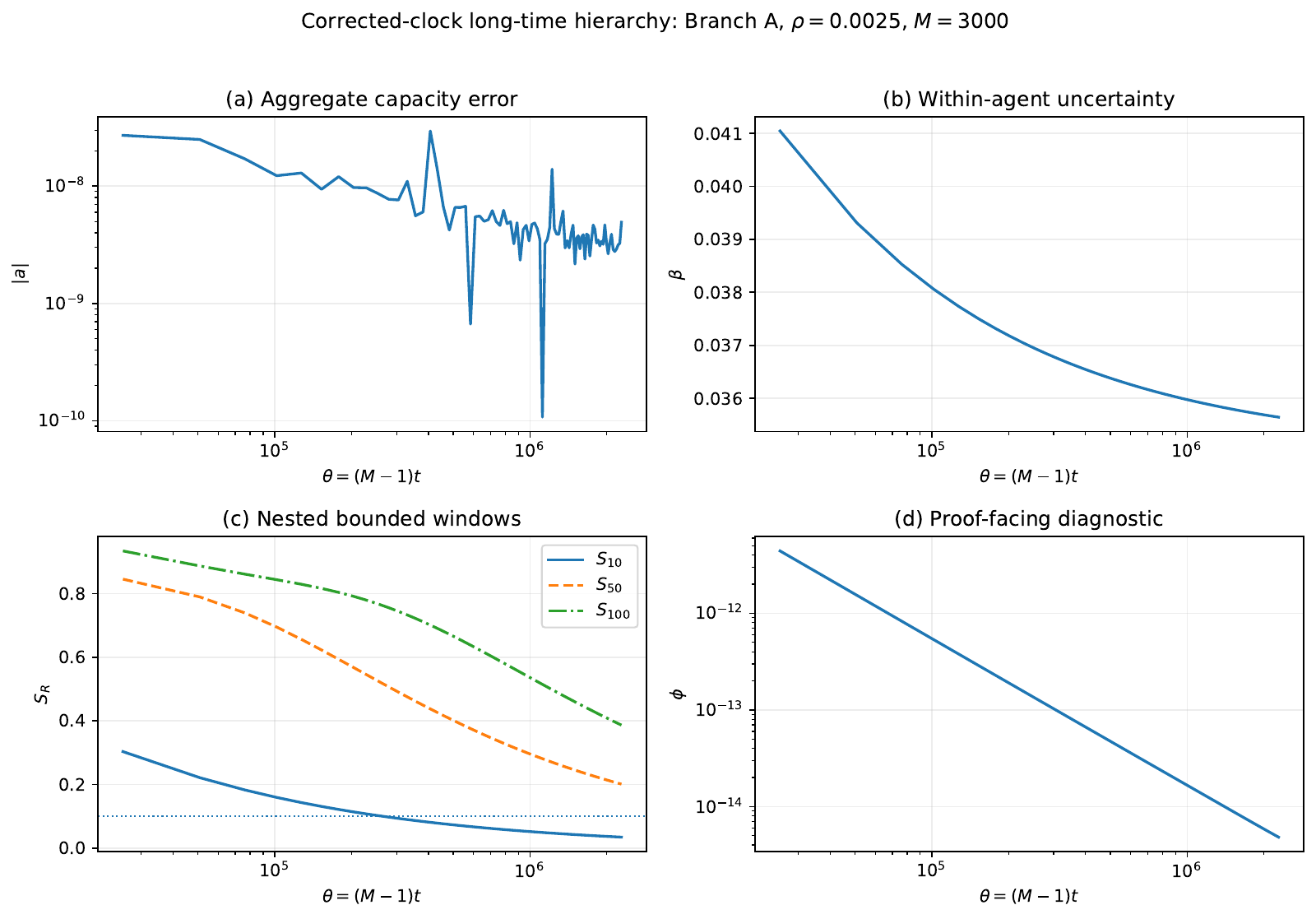}%
}{%
\fbox{\parbox[c][0.48\textheight][c]{0.94\textwidth}{\centering
Place \texttt{figS30\_longtime\_observable\_hierarchy.pdf} in
\texttt{figures/supplement/}.}}%
}
\caption{Long-time observable hierarchy for the representative Branch~A
trajectory $\rho=0.0025$, $M=3000$, restricted to the boundary-safe part
of the calculation. \textbf{(a)} Aggregate capacity error $|a|$.
\textbf{(b)} Within-agent uncertainty $\beta$.
\textbf{(c)} Nested bounded-window masses $S_{10}$, $S_{50}$, and $S_{100}$.
The smaller interval responds first because less outward propagation is
required for the density to leave it. \textbf{(d)} Analytical proof
diagnostic $\phi=\beta g_2^3$, appearing in Lemma~5.4 and Corollary~5.5 of
\cite{BouDagherPerepelitsaZatorska2026}. The panels use the scaled time
$\theta=(M-1)t$ and illustrate the ordering of the observables; no
post-boundary crossing time is assigned to the wider windows.}
\label{fig:supp-longtime-observables}
\end{figure}

\begin{table}[!htbp]
\centering
\caption{Physical-time scaling of the direct Branch~A $S_{10}$ crossings.
A slope of $-1$ corresponds to an approximately population-independent
crossing time on the scaled variable $\theta=(M-1)t$.}
\label{tab:supp-longtime-clock}
\small
\begin{tabular}{ccccc}
\toprule
Threshold & $\rho$ & $n$ &
Slope of $\log t$ on $\log(M-1)$ & $R^2$ \\
\midrule
$0.10$ & $0.0025$ & $4$ & $-0.992274$ & $0.999996$ \\
$0.10$ & $0.02$   & $4$ & $-0.992339$ & $0.999996$ \\
$0.05$ & $0.0025$ & $3$ & $-0.997719$ & $1.000000$ \\
$0.05$ & $0.02$   & $3$ & $-0.997781$ & $1.000000$ \\
\bottomrule
\end{tabular}
\end{table}

\begin{table}[!htbp]
\centering
\caption{Spatial-resolution audit for the direct Branch~A $S_{10}$ events at
$\rho=0.0025$. The mean crossing time averages the $M=3000$ and
$M=30000$ values. The population spread is their absolute difference divided
by their mean.}
\label{tab:supp-longtime-spatial-summary}
\small
\begin{tabular}{ccccc}
\toprule
Threshold & $\Delta x$ &
Mean $\Theta_{10,q}$ &
$M$-spread & Maximum boundary mass \\
\midrule
$0.10$ & $1$ & $2.3221\times10^5$ & $0.0301\%$ & $1.017\times10^{-3}$ \\
$0.10$ & $2$ & $2.6388\times10^5$ & $0.0298\%$ & $1.018\times10^{-3}$ \\
$0.10$ & $4$ & $2.0394\times10^5$ & $0.0301\%$ & $1.020\times10^{-3}$ \\
$0.05$ & $1$ & $9.4199\times10^5$ & $0.0293\%$ & $1.017\times10^{-3}$ \\
$0.05$ & $2$ & $1.0709\times10^6$ & $0.0296\%$ & $1.018\times10^{-3}$ \\
$0.05$ & $4$ & $8.2905\times10^5$ & $0.0295\%$ & $1.020\times10^{-3}$ \\
\bottomrule
\end{tabular}
\end{table}

\subsection{Late-time mechanism and analytical diagnostic}
\label{subsec:supp-longtime-mechanism}

The scaled PDE \eqref{eq:longtime-scaled-pde} contains the diffusion
contributions $(M-1)a^2$ and $b$. Their ratio
\begin{equation}
\mathcal R_{\rm diff}=\frac{(M-1)a^2}{b}
\label{eq:supp-longtime-rdiff}
\end{equation}
shows which contribution is active at a direct $S_{10}$ crossing. At
$S_{10}=0.10$, its median and maximum are $2.65\times10^{-11}$ and
$8.99\times10^{-11}$; at $S_{10}=0.05$, they are
$9.02\times10^{-12}$ and $2.67\times10^{-11}$. The corresponding maxima
of the transport coefficient $|a|/\sqrt{\tau}$ are
$4.40\times10^{-4}$ and $1.19\times10^{-4}$. Thus the observed late
redistribution is governed by the surviving $b$-driven diffusion, not by
the residual capacity error.

For comparison with the analytical argument, we also record
\begin{equation}
g_2(\theta)=\int_{\mathbb R}\bigl(p(x)f(x,\theta)\bigr)^2\,{\rm d}x,
\qquad
\phi(\theta)=\beta(\theta)g_2(\theta)^3.
\label{eq:supp-longtime-phi}
\end{equation}
Under the hypotheses of Lemma~5.4 and Corollary~5.5 of
\cite{BouDagherPerepelitsaZatorska2026},
\begin{equation}
S_R(\theta)\leq C_R\,\phi(\theta)^{1/7}.
\label{eq:supp-longtime-proof-bound}
\end{equation}
In Branch~A, $\phi$ decreases while $S_{10}$ passes through both direct
milestones (Figure~\ref{fig:supp-longtime-observables}). The reported
crossing times are nevertheless measured from $S_{10}$ itself, not inferred
from \eqref{eq:supp-longtime-proof-bound}.

For Branch~B, $p_B(x)>0$ at every finite $x$ but
$\inf_{\mathbb R}p_B=0$. No comparable boundary-safe $S_{10}$ crossing is
resolved on the available horizon. Its direct sorting time is therefore
unresolved; this is not evidence that Branch~B fails to sort.

\FloatBarrier

\bibliographystyle{siamplain}
\bibliography{references}

\end{document}